\documentclass[11pt,a4paper]{article}

\usepackage[hmargin=.6in, vmargin=.8in]{geometry}
\usepackage[utf8]{inputenc}
\usepackage[T1]{fontenc}
\usepackage{authblk}
\usepackage{graphicx}
\usepackage{amsmath, amssymb}
\usepackage[numbers,sort&compress,square]{natbib}
\usepackage{xcolor}
\usepackage{booktabs}
\usepackage{multirow}
\usepackage{tikz}
\usetikzlibrary{positioning, shapes.geometric, arrows.meta, fit, backgrounds, calc}
\usepackage{subcaption}
\usepackage{listings}
\usepackage{array}
\usepackage{microtype}
\usepackage{algorithm}
\usepackage{algpseudocode}
\usepackage{enumitem}
\usepackage[percent]{overpic} 

\usepackage[raggedright]{titlesec}
\usepackage{hyphenat}
\makeatletter
\DeclareRobustCommand\texttt[1]{%
  \begingroup
  \ttfamily
  \begingroup\lccode`\~=`\/\lowercase{\endgroup\def~}{/\discretionary{}{}{}}%
  \begingroup\lccode`\~=`\.\lowercase{\endgroup\def~}{.\discretionary{}{}{}}%
  \begingroup\lccode`\~=`\_\lowercase{\endgroup\def~}{\_\discretionary{}{}{}}%
  \catcode`\/=\active\catcode`\.=\active\catcode`\_=\active
  \scantokens{#1\noexpand}%
  \endgroup
}
\makeatother

\lstdefinestyle{bashstyle}{
    language=bash,
    basicstyle=\ttfamily\footnotesize,
    keywordstyle=\color{blue},
    stringstyle=\color{red},
    commentstyle=\color{darkgray}\itshape,
    numbers=left,
    numberstyle=\tiny\color{gray},
    breaklines=true,
    frame=single,
    captionpos=b,
    showstringspaces=false
}

\usepackage[colorlinks=true, linkcolor=blue, citecolor=blue, urlcolor=blue]{hyperref}
\usepackage{orcidlink}
\usepackage{cleveref}
\Crefname{appendix}{Appendix}{Appendices} 

\DeclareMathAlphabet\mathbfcal{OMS}{cmsy}{b}{n}

\newcommand{\bwh}{\boldsymbol{w}_{\rm h}}
\newcommand{\bhh}{\boldsymbol{h}_{\rm h}}
\newcommand{\bph}{\boldsymbol{p}_{\rm h}}
\newcommand{\Ch}{\boldsymbol{\mathcal C}_{\rm h}}
\newcommand{\bRh}{\boldsymbol{\mathcal R}_{\rm h}}
\newcommand{\bMh}{\boldsymbol{\mathcal{M}}_{\rm h}}
\newcommand{\elEh}{\mathcal{E}_{\rm el, h}}

\newcommand{\Dh}{D_{\rm h}}
\newcommand{\Vh}{V_{\rm h}}

\newcommand{\pushright}[1]{\ifmeasuring@#1\else\omit\hfill$\displaystyle{#1}$\fi\ignorespaces}

\definecolor{darkgreen}{RGB}{0, 100, 0}
\definecolor{darkred}{RGB}{139, 0, 0}

\title{\textbf{
A matrix-free differentiable framework for soft elastohydrodynamic lubrication
}}

\author[1,*]{Jacopo Bilotto \orcidlink{0009-0009-6302-9111}}
\author[1]{Joaquin Garcia-Suarez \orcidlink{0000-0001-8830-4348}}
\author[1]{Jean-Fran\c{c}ois Molinari \orcidlink{0000-0002-1728-1844}}

\affil[1]{\small Institute of Civil Engineering, Institute of Materials, \'{E}cole Polytechnique F\'{e}d\'{e}rale de Lausanne (EPFL), CH 1015 Lausanne, Switzerland}
\affil[*]{\small Corresponding author: \texttt{jacopo.bilotto@epfl.ch}}

\date{December 7, 2026}

\begin{document}

\maketitle
\begin{abstract}
    When lubricated soft solid interfaces approach contact, a strong coupling between fluid flow and elastic deformation emerges.
    These phenomena, referred to as soft elastohydrodynamic interactions, arise in
    many natural and industrial systems of interest in soft matter, bio-physics,
    and robotics. Here we present a framework combining the Fast-Fourier-Transform
    boundary element method for elasticity with a finite volume implementation for
    the lubrication, to unify 3D EHL transient impact, load-controlled sliding, and
    elastic Leidenfrost regimes.
    Motivated by discrete energy stability analysis
    we introduce an implicit kinematic scheme with pressure splitting that
    guarantees positive energy dissipation in normal impacts. The solution is
    accelerated by an adaptive geometric multigrid preconditioner with Haar detail
    splitting.
    Leveraging GPU acceleration and automatic differentiation, our solver scales up
    to 268 million degrees of freedom on a single NVIDIA B200 and
    enables tackling inverse problems such as gradient-based optimization and
    parameter identification.
    We validate the framework across several benchmarks and demonstrate forward
    simulations and shape optimization of rough and patterned interfaces.
\end{abstract}
\vspace{0.5cm}

\section{Introduction}
\label{sec:intro}

There are a plethora of phenomena where soft materials interact at low Reynolds
number spanning natural and engineering systems
\cite{rallabandi_fluidelastic_2024, pramanik_computational_2024}. The
cushioning fluid might deform the surfaces delaying or preventing contact in a
variety of scenarios from impact \cite{davis_elastohydrodynamic_1986,
	zheng_air_2021, bertin_similarity_2024}, to sliding
\cite{marx_elastohydrodynamic_2016, saintyves_selfsustained_2016,
	wu_lubricated_2020, peng_elastohydrodynamic_2021, liu_lubricated_2022,
	dong_transition_2023, kargar-estahbanati_nonmonotonic_2025}, adhesion \cite{bertin_sticking_2025} and Leidenfrost
effects \cite{binysh_modeling_2023, coombs_leidenfrost_2026}. While there have
been attempts at surface patterning for friction control for stiff bodies
\cite{touche_friction_2016, moyle_increased_2021},
functional patterning of soft interfaces is still in its early
phases\cite{kargar-estahbanati_nonmonotonic_2025}.

Problems relating solid interfaces near contact while fully immersed in a fluid
are generally referred to as \textit{elasto-hydrodynamic lubrication} (EHL).
Numerical modeling of soft EHL has historically relied on staggered or
iterative schemes between the Reynolds lubrication equation and solid
mechanics\cite{hamrock_isothermal_1976, davis_elastohydrodynamic_1986,
	wu_lubricated_2020},
which generally resulted in slow convergence rates. While simple to implement,
partitioned iterations, or one-way coupling \cite{yastrebov_simulation_2026} often
suffer from slow convergence or divergence under severe loads due to
ill-conditioned systems and strong nonlocal couplings.
Full-system finite element approaches provide stable, monolithic coupling with
nonlinear kinematics\cite{stupkiewicz_finite_2009, habchi_stabilized_2012,
	shvarts_computational_2021, bilotto_fluidmediated_2024}, yet volumetric meshing
of 3D solids incurs high computational overhead when resolving rough
topographies. Recently, multiscale models have been proposed to resolve
microscale roughness without full meshing \cite{furze_transient_2027}, yet the
solution with coupled microscale cells still requires tens of minutes per time
step even on parallel computing systems.

Alternatively, boundary element formulations evaluate surface elastic
deflections directly via half-space integral kernels which generally restrict
them to line or axisymmetric contacts \cite{davis_elastohydrodynamic_1986,
	wu_lubricated_2020, bertin_similarity_2024,
	kargar-estahbanati_nonmonotonic_2025, garcia-suarez_matter_2026,
	bertin_transition_2026a}.
To mitigate dense kernel evaluations,
multilevel multi-integration (MLMI) techniques combined with multigrid
relaxation accelerate EHL solution \cite{brandt_multilevel_1990,
	venner_chapter_2000},
but, to the best of our knowledge, no implementation of transient EHL
exploiting both MLMI and GPU acceleration has been attempted yet.
The advent of GPU accelerators and compilers \cite{jax_2018} has spurred the
porting of physical problems from CPU to this new hardware,
but this process demands a rethinking of the algorithms in order to leverage
the highly parallel and high memory bandwidth of GPUs.
While soft EHL GPU particle methods have been developed for steady-state cases
\cite{yamada_soft_2025}, here we propose a continuum description based on
Reynolds lubrication equations and half-space elasticity.

Extending \cite{wu_solving_2023}, we make the non-linear viscous conductivity
term explicit in order to bypass costly iterations, and use the
Fast-Fourier-Transform (FFT) for the solid elasticity and Finite Volumes (FV) for the
lubrication flow.
We propose a matrix-free GPU differentiable solver for fully coupled soft EHL
that combines general interfaces with transient impact,
sliding, load control and evaporation. We formulate the problem as a symmetric
positive definite (SPD) linear system amenable to the conjugate gradient (CG) method to solve large-scale problems.
Matrix-free formulations avoid explicitly forming dense matrices, but
require careful preconditioning during solution to overcome high condition
numbers \cite{pereira_fast_2006}. Thus, we implement a custom geometric multigrid preconditioner, with Haar detail subspace
split~\cite{mallat_theory_1989, xu_1992}, to speed-up convergence.
The linearity of the operator allows us to achieve near unconditional energy dissipation
for normal impact due to superposition of different sources of pressure.
We prove the stability bounds of our scheme for the normal case and demonstrate
good solver scaling to hundreds of millions of degrees of freedom.
The resulting computational capabilities enable forward simulations with
realistic surface roughness as well as tackling inverse-design problems
inaccessible to existing approaches.

In this paper, we start by introducing the physical model and its nondimensionalization. We
then proceed by detailing the numerical method including discretization,
preconditioning and stability.
We give a brief overview of
its implementation, JEHLS (JAX-accelerated EHL Solver) and of the gradient flows in JAX, before moving on to the
physical validation and computational performance. Finally we showcase a few
examples of novel simulations and optimizations, we define the limitations of
the current solver and outline future steps.
\section{Physical model}

\begin{figure}
	\centering
	\includegraphics[width=.5\linewidth]{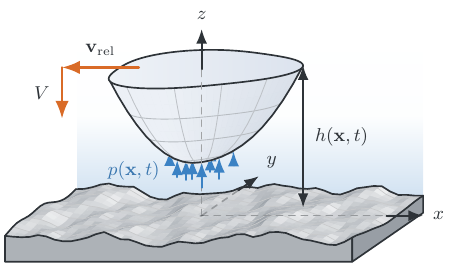}
	\caption{
		Schematic of soft elastohydrodynamic lubrication over a rough rigid substrate.
		A deformable surface translates with relative velocity $\mathbf{v}_{\rm rel}$
		above a patterned two-dimensional substrate, generating a spatially varying
		lubrication gap $h(\mathbf{x},t)$ and viscous pressure $p(\mathbf{x},t)$.
	}
	\label{fig:schematic}
\end{figure}

We start from a generic setting where a macroscopically-flat solid plane spans
the $x$-$y$ plane at coordinate $z=0$, see \Cref{fig:schematic}. Another
solid body, the indenter, is close to the plane, at a certain distance from it. A
fluid layer separates the body and the plane, so that no direct solid-solid
contact is made. Denoting $h(\mathbf{x}, t)$ the height of fluid gap, where $t$ is the time, we assume
that the generic Navier-Stokes equations reduce to the thin film or lubrication
equation. If there is a spatially homogeneous relative velocity in the
tangential ($x-y$) plane, \emph{i.e.} due to one body rigidly sliding with respect to
the other at velocity $\mathbf{v}_{rel}$, the equation in the incompressible
limit reads:
\begin{align}
	\frac{1}{12 \eta}
	\nabla_p
	\cdot
	(h^3(\mathbf{x}, t) \nabla_p p(\mathbf{x}, t))
	=
	\frac{\partial h(\mathbf{x}, t)}{\partial t}
	+
	\frac{1}{2}
	\mathbf{v}_{rel}
	\cdot
	\nabla_p h(\mathbf{x}, t)
	-
	\frac{Q}{h(\mathbf{x}, t)}
	\label{eq:lubrication_dimensional}
\end{align}
where $\eta$ and $p$ are respectively the fluid viscosity and pressure, $\nabla_p$ is the gradient operator in the $x$-$y$ plane and $Q$ is a source term, relevant for example in the case of Leidenfrost effects \cite{binysh_modeling_2023}.
\Cref{eq:lubrication_dimensional} also assumes isoviscous flow and is only valid for smooth enough variations of the gap, $h$, which we will specify in the next section.
Cavitation \cite{hamrock_fundamentals_1991} is generally a secondary effect for
soft materials,
where the pressures required to deform them can be lower than the vapor
pressure,
so here we do not account for phase change.
We will discuss this point in more detail in \Cref{sec:limitations}.

Denoting as $D(t)$ the distance between the plane and the center of the profile
of the indenter in the undeformed configuration, with $f(\mathbf{x})$ the shape of
such profile, and with $s(\mathbf{x})$ the topography of the plane, the
equation for the gap reads:
\begin{equation}
	h(\mathbf{x}, t) = D(t) + f(\mathbf{x}) + s(\mathbf{x} - \mathbf{v}_{rel} t) + w(\mathbf{x}, t) \, ,
	\label{eq:profile_dimensional}
\end{equation}
where $w$ is the total deformation of the two solids in the $z$ direction.

Assuming both solids respond in a quasi-static\cite{bilotto_fluidmediated_2024} linear-elastic
fashion, the normal elastic deformation can be
computed using the Boussinesq\cite{boussinesq_application_1885} integral for
the half-space:
\begin{equation}
	w(\mathbf{x}, t) = \frac{1}{\pi E^*} \int_\Omega \frac{p(\mathbf{x}', t)}{|\mathbf{x}-\mathbf{x}'|} d \mathbf{x}' \, ,
	\label{eq:dimensional_elastic_convolution}
\end{equation}
where $E^*$ is the effective elastic modulus, and $\Omega$ is the domain where the pressure field is significantly different from ambient pressure.
The tangential displacements are considered small compared to the vertical
deflection, see \Cref{sec:limitations} for more details.
The total force acting on the body is decomposed into its vertical ($F_z$) and
in-plane ($F_p$) component:
\begin{align}
	\mathbf{F}
	=
	\begin{bmatrix}
		F_p \\
		F_z
	\end{bmatrix}
	=
	 & \int_{\Omega} p
	\begin{bmatrix}
		-\nabla_p h \\ 1
	\end{bmatrix} dx dy
	+ \int_{\Omega}
	\begin{bmatrix}
		 & \frac{\eta \mathbf{v}_{rel}}{h} - \frac{h}{2} \nabla_p p
		\\ &0
	\end{bmatrix} dx dy \, ,
	\label{eq:dimensional_force}
\end{align}
where the first integral accounts for the vertical normal force and horizontal form drag,
and the second captures the tangential viscous shear,
which we assume is solely in the $x$ direction (any other direction can be
achieved by simply rotating the body and wall direction, without any loss of
generality for purely linear motion).

The vertical motion of the indenter follows Newton's second law:
\begin{equation}
	m \frac{d V(t)}{dt} = F_z - F_{ext} \, ,
	\label{eq:dimensional_vertical_motion}
\end{equation}
where $F_z = \int_{\Omega} p \, dx dy$ is the vertical component of the fluid force, $F_{ext}$ is an applied external vertical force (e.g., gravity or a prescribed load), and $V(t) = d D(t)/dt$ the rigid body vertical velocity.
In quasi-static regimes inertia is neglected ($m=0$), reducing the motion to an instantaneous force balance: $F_z - F_{ext} = 0$.

\subsection{Non dimensionalization}
\label{sec:dimensionless}

Here we introduce characteristic scales to render the above equations dimensionless.
Assuming a defined macroscopic shape (e.g., a generalized axisymmetric profile
as in \cite{popov_handbook_2019, garcia-suarez_matter_2026}), we scale the
system using its corresponding dry contact mechanics solution.
Denoting $\delta$ the characteristic normal deformation,
$a$ the contact radius proposed by dry contact mechanics \cite{popov_handbook_2019},
$p_H=2 E^* \delta / (\pi a)$ its characteristic pressure,
$V_c$ a characteristic vertical velocity,
$U$ a characteristic in-plane velocity,
and $t_c$ a characteristic timescale,
we can express the generic scaling as:
\begin{subequations}
	\begin{align}
		\tilde{\mathbf{x}} = \mathbf{x} / a &  &
		\tilde{h} = h / \delta              &  &
		\tilde{w} = w / \delta              &  &
		\tilde{t} = t / t_c                      \\
		\tilde{p} = p / p_H                 &  &
		\tilde{V} = V / V_c                 &  &
		\tilde{U} = v_{\mathrm{rel}} / U       \\
		\tilde{F}_z = F_z / (p_H a^2)       &  &
		\tilde{F}_x = F_x / (p_H a \delta)  &  &
		\tilde{F}_y = F_y / (p_H a \delta)
	\end{align}
\end{subequations}
$v_{\mathrm{rel}}$ representing the actual magnitude of the tangential velocity.
For a smooth interface, the thin film approximation requires  $\delta/a \ll 1$.
Additional conditions for a rough surface are given in \Cref{app:roughness}.

Applying this to \Cref{eq:lubrication_dimensional} yields a single, unified
balance. Dropping the tildes henceforth for readability, the generalized
Reynolds equation becomes:
\begin{equation}
	\nabla_p \cdot (h^3 \nabla_p p) =
	\underbrace{ \frac{1}{St} \frac{\partial h}{\partial t} }_{\text{Squeeze}} +
	\underbrace{ \lambda_{lub} \frac{\partial h}{\partial x} }_{\text{Sliding}} -
	\underbrace{ \frac{\Lambda_{LF}}{h} }_{\text{Evaporation}}
	\label{eq:lubrication_dimensionless_unified}
\end{equation}
for $\mathbf{\hat{v}}_{rel}$ aligned along the $x$-axis.
The dimensionless groups governing are:
\begin{align}
	 &  & \mathrm{St} = \frac{\delta^2 p_H t_c}{12 \eta a^2}\, ,
	 &  & \lambda_{lub} = \frac{6 \eta U a}{\delta^2 p_H}\, ,
	 &  & \Lambda_{LF} = \frac{12 \eta a^2 Q}{\delta^4 p_H}\, ,
\end{align}
which are the Stokes, shear and the elastic Leidenfrost numbers respectively.

The kinematic sliding ratio $\beta$, useful for oblique impact, naturally
emerges as the ratio of sliding to squeeze: $\beta = St \cdot \lambda_{lub} = U
	t_c / 2 a$.
The dimensionless depth-integrated volumetric flux (scaled by $a\delta/t_c$) is defined as $\mathbf{q} = -St\,h^3\nabla_p p + \beta\,h\,\hat{\mathbf{e}}_{x},$so that \Cref{eq:lubrication_dimensionless_unified} reads $\frac{\partial h}{\partial t} + \nabla_p \cdot \mathbf{q} = St\,\Lambda_{LF}/h$.

The same non-dimensionalization divides by $\delta$ all the terms in
\Cref{eq:profile_dimensional}, while \Cref{eq:dimensional_elastic_convolution}
becomes
\begin{equation}
	w(\mathbf{x}, t) = \frac{2}{\pi^2} \int_\Omega \frac{p(\mathbf{x}', t)}{|\mathbf{x}-\mathbf{x}'|} d \mathbf{x}' \, .
	\label{eq:dimensionless_deformation}
\end{equation}
Concerning the force, \Cref{eq:dimensional_force} becomes:
\begin{align}
	\mathbf{F}
	=
	\begin{bmatrix}
		\mathbf{F}_p \\
		F_z
	\end{bmatrix}
	=
	\int_{\Omega} p
	\begin{bmatrix}
		-\nabla_p h \\ 1
	\end{bmatrix} dx dy
	+ \int_{\Omega}
	\begin{bmatrix}
		\frac{\lambda_{lub}}{6 h}\mathbf{e}_x - \frac{h}{2} \nabla_p p
		\\ 0
	\end{bmatrix} dx dy \, ,
	\label{eq:dimensionless_force}
\end{align}
since sliding is always aligned to the $x$-direction.

Finally \Cref{eq:dimensional_vertical_motion} becomes:
\begin{equation}
	M\frac{d V(t)}{dt} = F_z - F_{ext} \, ,
	\label{eq:newton_law_dimensionless}
\end{equation}
where $M = m \delta / (p_H a^2 t_c^2) $.
In pure inertial impact, the mass $m$ dictates the characteristic scales, reducing $M$ to a geometric constant.
Conversely, in load-controlled sliding, the scales are defined by the applied load $F_{ext}$, rendering $M$ an independent dimensionless inertia parameter that governs the transient dynamics of the slider.
All the dimensionless parameters are summarized in
\Cref{tab:dimensionless_groups}.

We are interested in three physical regimes, obtained by varying the fluid
source terms and coupling them to the solid's vertical kinematics:

\begin{itemize}[leftmargin=*]
	\item \textbf{Inertial:} $M \neq 0$. The macroscopic gap $D(t)$ is advanced via Newton's second law.
	\item \textbf{Load-Control:} $M = 0$. The approach velocity $V(t)$ is computed using algebraic pressure superposition to instantaneously satisfy $F_z - F_{ext} = 0$.
	      Steady states are found asymptotically if $V \to 0$ as $t \to \infty$.
	\item \textbf{Prescribed Kinematics:} $M = 0$. The gap $D(t)$ or velocity $V(t)$ is enforced bypassing the force balance.
\end{itemize}

The framework's modularity allows arbitrary mixing, such as elastic Leidenfrost
solids undergoing inertial impact ($M \neq 0, \Lambda_{LF} > 0$), or forced
tangential sliding of an evaporating hydrogel under constant normal load
($\lambda_{lub} > 0, \Lambda_{LF} > 0, M = 0$).

\begin{table*}[t]
	\centering
	\setlength{\tabcolsep}{3.5pt}
	\caption{Summary of dimensionless groups, their relation to characteristic scales
		($\delta, a, p_H, t_c$), and their role across physical regimes.}
	\label{tab:dimensionless_groups}
	\begin{tabular}{lll >{\raggedright\arraybackslash}p{4.2cm} l}
		\hline
		\textbf{Parameter}       & \textbf{Symbol}   & \textbf{Definition}                          & \textbf{Physical Meaning}                         & \textbf{Active Regime(s)} \\
		\hline
		Stokes Number            & $St$              & $\dfrac{\delta^2 p_H t_c}{12 \eta a^2}$      & Ratio of elastic to viscous forces                & All transient / squeeze   \\
		\addlinespace[3pt]
		Shear Parameter          & $\lambda_{lub}$   & $\dfrac{6 \eta U a}{\delta^2 p_H}$           & Ratio of viscous shear to elastic pressure        & Oblique Impact / Sliding  \\
		\addlinespace[3pt]
		Kinematic Sliding Ratio  & $\beta$           & $St \cdot \lambda_{lub} = \dfrac{U t_c}{2a}$ & Ratio of advection to normal squeeze              & Oblique Impact / Sliding  \\
		\addlinespace[3pt]
		Elastic Leidenfrost Num. & $\Lambda_{LF}$    & $\dfrac{12 \eta a^2 Q}{\delta^4 p_H}$        & Ratio of vapor source flux to Poiseuille drainage & Leidenfrost Levitation    \\
		\addlinespace[3pt]
		Dimensionless Mass       & $M$               & $\dfrac{m \delta}{p_H a^2 t_c^2}$            & Ratio of solid inertia to elastic contact force   & Inertial ($M \neq 0$)     \\
		\addlinespace[3pt]
		Dimensionless Load       & $\tilde{F}_{ext}$ & $\dfrac{F_{ext}}{p_H a^2}$                   & Ratio of applied load to reference elastic force  & Load-Control ($M = 0$)    \\
		\hline
	\end{tabular}
\end{table*}

\section{Numerical Method}
\label{sec:numerical_method}

We aim to extend previous axisymmetric
\cite{liu_lubricated_2022,bertin_similarity_2024,garcia-suarez_matter_2026}
frameworks to generic 3D surface profiles, enabling the study of asymmetric
shapes, rough and patterned surfaces, as well as lubricated soft tribology and
oblique impacts.

To achieve 3D capabilities while retaining computational efficiency, we employ
an FFT-based boundary element method for elasticity, a conservative FV scheme
for lubrication, and recast the semi-implicit time integration as a matrix-free
linear operator amenable to iterative CG solvers. In this section, we detail
the temporal and spatial discretization, the matrix-free approach, the pressure
splitting for kinematic coupling, the preconditioning and its stability and
convergence.

\subsection{Semi-Implicit Temporal Discretization}
\label{sec:temporal_discretization}

Solving a fully coupled, non-linear Newton-Raphson system at each time step is
computationally expensive for high-resolution 2D grids. Following Liu et al.
\cite{liu_lubricated_2022}, we employ a semi-implicit backward Euler
discretization. The rigid-body kinematics and elastic deformation are evaluated
implicitly to maintain numerical stability, while the non-linear fluid
conductance term, $h^3$ in \Cref{eq:lubrication_dimensionless_unified}, is
frozen at the previous time step, $t^n$.
In the following, we let superscript denote timestep index and subscripts will
be used for spatial cells.

Similarly, the explicit gap $h^n$ is used to evaluate the spatial gradients for
advective flow and the non-linear Leidenfrost evaporation source term, so that
the symmetry of the linear operator is preserved (see
\Cref{sec:matrix_free_operator}). Discretizing the simulation interval $[0, T]$ with a constant time step $\Delta t$, the
time derivative of the film thickness is approximated to first order as:
\begin{equation}
	\frac{h^{n+1} - h^n}{\Delta t}
	=
	V^{n+1}
	+
	\frac{w^{n+1} - w^n}{\Delta t}
	+ \frac{s^{n+1} - s^{n}}{\Delta t} \, .
	\label{eq:discrete_h_rate}
\end{equation}
Substituting this into the unified dimensionless Reynolds equation (\ref{eq:lubrication_dimensionless_unified}) and multiplying by $St\,\Delta t$ isolates the unknown future pressure $p^{n+1}$ and deformation $w^{n+1}$ on the left-hand side:
\begin{equation}
	w^{n+1} - \Delta t \, St \, \nabla_p \cdot \!\left( (h^n)^3 \nabla_p p^{n+1} \right)
	= \underbrace{w^n - (s^{n+1} - s^n) - \Delta t \, St \left( \lambda_{\mathrm{lub}} \hat{\mathbf{v}}_{\mathrm{rel}} \cdot \nabla_p h^n - \frac{\Lambda_{\mathrm{LF}}}{h^n} \right)}_{b_{\mathrm{base}}} - V^{n+1} \Delta t \, ,
	\label{eq:semi_implicit_reynolds}
\end{equation}
where $b_{\mathrm{base}}$ groups all the known source terms.

\subsection{Spatial Discretization}
\label{sec:spatial_discretization}

The spatial domain,$L \times L$ ($L$ is made dimensionless by $a$) is
discretized using a uniform grid with $N \times N$ cells and spacing $\Delta x
	= \Delta y = L / N$, \emph{i.e.},
uniform square cells all over $\Omega$.
The Reynolds diffusion operator is evaluated using a finite volume approach.
Pressure and film thickness are defined at cell centers, while fluid fluxes are
evaluated at the cell faces (east, west, north, and south) using staggered grid
interpolation. For a given cell $(i, j)$, the discrete divergence is formulated
as:
\begin{equation}
	\nabla_p \cdot \left( (h^n)^3 \nabla_p p \right)
	\approx
	\frac{F_e - F_w}{\Delta x} + \frac{F_n - F_s}{\Delta y}
	\label{eq:discrete_Reynolds_1}
	\, ,
\end{equation}
where $F_k$ ($k \in \{e, w, n, s\}$) is the flux through the $k$-th face.
To model fluid resistance through restrictions, \emph{e.g.}, across sharp spatial gradients, each face flux is weighted by the discrete face mobility $m_{F,i,j}^n$, defined as the harmonic average of the adjacent cell-centered conductivities $(h^n)^3$ at time step $n$:
\begin{equation}
	m_{e,i,j}^n = \frac{2 (h_{i,j}^n)^3 (h_{i+1,j}^n)^3}{(h_{i,j}^n)^3 + (h_{i+1,j}^n)^3} \, ,
	\label{eq:face_mobility}
\end{equation}
and analogously for the west ($m_{w,i,j}^n$), north ($m_{n,i,j}^n$), and south ($m_{s,i,j}^n$) faces. The four face fluxes then read:
\begin{subequations}
	\label{eq:discrete_fluxes}
	\begin{align}
		 &  & F_e = m_{e,i,j}^n \frac{p_{i+1,j} - p_{i,j}}{\Delta x} \, ,
		 &  & F_w = m_{w,i,j}^n \frac{p_{i,j} - p_{i-1,j}}{\Delta x} \, , \\
		 &  & F_n = m_{n,i,j}^n \frac{p_{i,j+1} - p_{i,j}}{\Delta y} \, ,
		 &  & F_s = m_{s,i,j}^n \frac{p_{i,j} - p_{i,j-1}}{\Delta y} \, .
	\end{align}
\end{subequations}
A zero pressure Dirichlet boundary condition, $p=0$, is enforced at the edges of the computational domain.
To maintain second-order spatial accuracy, this is implemented using anti-symmetric ghost cells ($p_{ghost} = -p_{interior}$) to position the zero pressure boundary exactly at the cell faces.
Similarly, the fluid gap is linearly extrapolated into the ghost cells with a positive floor,
\begin{equation}
	h_{\mathrm{ghost}} = \max\!\left(2 h_{\mathrm{int},1} - h_{\mathrm{int},2},\; \tfrac{1}{2} h_{\mathrm{int},1}\right),
\end{equation}
where $h_{\mathrm{int},1}$ and $h_{\mathrm{int},2}$ denote the first and second interior cells normal to the boundary, keeping both $\mathcal{O}(\Delta x^2)$ accuracy and positive mobilities.

The advective Couette source term and the tangential viscous shear stresses are
discretized using a second-order scheme. Assuming the sliding kinematics are
aligned with the $x$-axis, the spatial gradient of the film thickness at the
interior cell centers is evaluated using central differences:
\begin{equation}
	\left( \frac{\partial h^n}{\partial x} \right)_{i,j} \approx \frac{h_{i+1,j}^n - h_{i-1,j}^n}{2\Delta x} \, ,
\end{equation}
while second-order asymmetric three-point differences are applied at the domain boundaries to preserve $\mathcal{O}(\Delta x^2)$, see \Cref{sec:stability_convergence_checks}.

The elastic deformation, \Cref{eq:dimensionless_deformation}, can be compactly
written as a spatial convolution. Using $*$ to denote convolution of the
pressure $p$ with the elastic Boussinesq kernel $\mathcal{K}$:
\begin{equation}
	w = \frac{2}{\pi^2} \mathcal{K} * p \, ,
	\label{eq:convolution}
\end{equation}
this integral can be discretized using the real FFT (RFFT) to reduce complex-numbers arithmetic.
To eliminate point-load singularities at the origin, we will assume constant
pressures over each cell, thus the integrands contain only the spatial kernel
$\mathcal{K}$,
which can be integrated over every uniform square cell of size $\Delta x \times
	\Delta y$ using Love's uniform pressure solution \cite{love_ix_1929}:
defining the auxiliary function
\begin{equation}
	f_L(x, y) = x \ln(y + R) + y \ln(x + R) \, ,
\end{equation}
where $R = \sqrt{x^2 + y^2}$, the exact spatial influence coefficient for a cell centered at $(x_i, y_j)$ evaluated from the origin is given in terms of $f_L$ as
\begin{align}
	K(x_i, y_j) =
	 & f_L(x_i + c, y_j + c)
	- f_L(x_i - c, y_j + c)
	- f_L(x_i + c, y_j - c)
	+ f_L(x_i - c, y_j - c) \, ,
\end{align}
with $c = \Delta x / 2$.
The integration yields a finite local elastic self-influence for the central
cell $(0,0)$:
\begin{equation}
	K_{0,0} = 4 \Delta x \ln(1+\sqrt{2}) \, .
	\label{eq:self_influence}
\end{equation}
To prevent the nonphysical circular wrap-around artifacts inherent to discrete Fourier transforms, the discrete-convolution FFT (DC-FFT) method \cite{liu_versatile_2000} is employed.
The physical $N \times N$ pressure field is zero-padded to a $2N \times 2N$
grid and the spatial influence kernel is evaluated on a $2N \times 2N$ grid,
where indices beyond $N$ are mapped to negative relative distances, enforcing a
cyclic wrap-around order.
The deformation is computed in the frequency domain by multiplying the 2D RFFT
of the padded pressure with the precomputed RFFT of the spatial kernel.
An inverse 2D RFFT is then applied, and the result is truncated back to the
physical $N \times N$ domain and multiplied by the $2/\pi^2$ scaling factor
from \Cref{eq:dimensionless_deformation} to yield the final discrete
deformation field.

\subsection{Matrix-Free Linear Operator}
\label{sec:matrix_free_operator}

For high-resolution grids, assembling the dense analytical Jacobian for the
elastic deformation matrix $w(p)$ requires $\mathcal{O}(N^4)$ memory. For
instance, for $N=512$ in double precision, the memory footprint of a single
full-influence array would be 512 GiB, which vastly exceeds the memory of a
single high-end GPU. Thus, we recast Eq. \ref{eq:semi_implicit_reynolds} as a
matrix-free linear system
\begin{equation}
	\mathcal{L}(p^{n+1}) = b \, ,
	\label{eq:linear_sys}
\end{equation}
where the linear operator is defined as:
\begin{equation}
	\mathcal{L}(p^{n+1}) =  \frac{2}{\pi^2} \mathcal{K} * p^{n+1} - \Delta t \, St \, \nabla_d \cdot \left( (h^n)^3 \nabla_d p^{n+1} \right) \, .
	\label{eq:linear_operator}
\end{equation}

The right-hand side vector $b = b_{\mathrm{base}} - V^{n+1}\Delta t$ is the
discrete evaluation of the right-hand side of \Cref{eq:semi_implicit_reynolds},
with spatial gradients of $h^n$ discretized via central differences. Once
$p^{n+1}$ is obtained, the deformation $w^{n+1}$ is recovered via the DC-FFT
\Cref{eq:convolution}.

\subsection{Kinematics and Pressure Splitting}
\label{sec:kinematics_presure_split}

To couple the fluid squeeze term to the rigid body kinematics, the position is
advanced implicitly via $D^{n+1} = D^n + V^{n+1} \Delta t$. Differently from
previous implementations \cite{bertin_similarity_2024}, this allows for an
unconditionally stable scheme in the pure normal impact case, see
\Cref{sec:stability_convergence_checks}. The future velocity $V^{n+1}$ in
\Cref{eq:discrete_h_rate} is unknown, whether dictated by the solid inertia ($M
	\neq 0$) or the instantaneous load equilibrium ($M=0$).

We can exploit the linearity of $\mathcal{L}$ to evaluate this coupling without
wrapping the solver inside a Newton-Raphson loop. By decomposing the pressure
field as $p = p_{base} + V^{n+1} p_{sq}$ (recall everything is dimensionless),
we split the solution into two independent linear systems:
\begin{equation}
	\mathcal{L}(p_{base}) = b_{base} \quad \text{and} \quad \mathcal{L}(p_{sq}) = -\Delta t \, .
	\label{eq:pressure_split}
\end{equation}
Here, $p_{base}$ represents the hydrodynamic pressure generated by all explicitly known terms (Couette sliding, evaporation, gap shape), while $p_{sq}$ isolates the normal squeeze pressure generated by a unit vertical approach.

The future velocity $V^{n+1}$ is then computed by substituting the pressure
decomposition into Newton's second law, $V^{n+1} = V^n + \frac{\Delta t}{M}
	\left( \int_\Omega p^{n+1} dx dy - F_{ext} \right)$ and isolating $V^{n+1}$
yields:
\begin{equation}
	V^{n+1} =
	\frac{V^n + \frac{\Delta t}{M}
		\left( \int_\Omega p_{base}^{n+1} \, dx dy - F_{ext} \right)}
	{1 - \frac{\Delta t}{M} \int_\Omega p_{sq}^{n+1} \, dx dy} \, ,
	\label{eq:pressure_split_update}
\end{equation}
where the denominator modifies the update as if it was a numerical ``damping''
term.
For the load controlled case, $M = 0$, the scheme naturally yields:
\begin{equation}
	V^{n+1} = -\frac{\int p_{base}^{n+1} \, dx dy - F_{ext}}{\int p_{sq}^{n+1} \, dx dy} \, .
	\label{eq:pressure_split_update_M=0}
\end{equation}
The pressure field is then assembled as $p^{n+1} = p_{base} + V^{n+1} p_{sq}$.
The pressures at the previous state $p^n_{base}$ and $p^n_{sq}$ are used as initial guess (``warm start'') for the iterative solution of \Cref{eq:pressure_split}.

\subsection{Krylov Solver and Geometric Multigrid Preconditioner}
\label{sec:solver}

The global linear system is solved using the CG method \cite{hestenes_methods_1952}
due to the SPD nature of the linear operator, $\mathcal{L}(p)$, recall
\Cref{eq:linear_operator}. Standard Krylov solvers suffer from performance
degradation as the grid resolution increases, as the spectrum spreads densely
over a wide range. To accelerate convergence and maintain good scaling on the
GPU, we apply a custom geometric multigrid (GMG) preconditioner
\cite{briggs_multigrid_2000} which adapts to the regimes encountered. While Venner and
Lubrecht \cite{venner_chapter_2000} established multilevel methods for EHL by
solving the fully coupled non-linear system directly using full approximation
schemes and distributive relaxation, our framework employs GMG solely as a
linear preconditioner for the outer Krylov solver. This architecture allows the
preconditioner to isolate local high-frequency fluid and elastic long-range
smoothing.

\subsubsection{Spatial influences of  the fluid and solid operators}

The fluid and solid contributions exhibit the aforementioned opposing spectral
behavior.
For a locally uniform film, the Reynolds diffusion operator has Fourier
eigenvalues scaling as
\begin{equation}
	\lambda_f(\mathbf k)\propto h^3|\mathbf k|^2.
\end{equation}
Consequently, short-wavelength modes are stiff, while long-wavelength errors are soft and require coarse-grid correction.
Weighted Jacobi and scheduled-relaxation Jacobi (SRJ) methods are therefore effective for damping high-frequency fluid errors \cite{yang_efficient_2017}.
In contrast, the Boussinesq operator has a Fourier scaling proportional to $|\mathbf k|^{-1}$.
Its long-wavelength modes are stiff and retain long range elastic coupling, whereas its high-frequency response decreases with increasing wavenumber.

The relative balance of these two operators defines the solver regimes. In the
fluid-dominated case, characteristic of thick films, early approach or regions
outside the contact zone, a pressure perturbation mainly drives Poiseuille flow
rather than solid deformation; $\mathcal{L}$ behaves like an elliptic operator.
Conversely, in the elastic-dominated regime, present in deep indentation the
pressure perturbations are primarily accommodated by (nonlocal) elastic
deformation.

On a fixed physical domain, the highest resolved elastic modes scale as
$\mathcal O(\Delta x_l)$ under grid coarsening, where $\Delta x_l = 2^l \Delta
	x$ refers to the cell size at level $l$.
A pointwise elastic approximation assigns the same local stiffness to all
pressure modes, even those whose elastic response is governed by long-range
interactions.
This can misrepresent the coarse elastic component during intermediate-level
smoothing and restrict its residual contribution.
Here we employ the Haar detail-space approximation \cite{mallat_theory_1989},
which conveniently separates the local oscillatory response, whose elastic
response decays quickly in the far-field, from the global block-mean component,
allowing the latter to be treated on coarser levels, see
\Cref{app:oscillatory_smoother} for more details.

\subsubsection{The scales hierarchy: V-cycle. }

Each GMG V-cycle applies pre-smoothing to damp high frequency errors on fine
grids, restricts the residual down the grid hierarchy to an exact direct solve
on the coarsest level, and prolongates the correction back up with symmetric
post-smoothing. At every level $l$, the grid spacing is $\Delta x_{l}$, up to
level $L_{mg} = \log_2(N/N_c)$, where $N_c$ is the number of cells on the
coarsest grid. The restriction, $R_l$, and prolongation, $P_l$, operators are
respectively the 4-to-1 block average and the piece-wise constant injection,
full details are given in \Cref{app:mg_operators}.

The FV operator, $\mathcal{L}_{f,l}$, is retained, including the exact diagonal
fluid stiffness. The Boussinesq operator is replaced by a local elastic
surrogate whose form depends on the dominant physical regime, in order to avoid
$\mathcal{O}(N_l^2 \log N_l)$ convolutions during intermediate-level smoothing.

In the fluid-dominated regime, the intermediate operator employs a pointwise
elastic self-influence approximation,
\begin{equation}
	\widetilde{\mathcal{L}}_l^{\mathrm{fluid}} = K_{00,\mathrm{eff}}^{(l)} I + \mathcal{L}_{f,l} \, ,
	\label{eq:intermediate_op_fluid}
\end{equation}
where $K_{00,\mathrm{eff}}^{(l)} = 2 K_{0,0}^{(l)} / \pi^2$, recall \Cref{eq:self_influence},
and $\mathcal{L}_{f,l}$ denotes the scaled FV Reynolds operator
$-\Delta t\,\mathrm{St}\,\nabla_d \cdot ((h_l^n)^3 \nabla_d \cdot)$ assembled on
level $l$ using the harmonic face mobilities of \Cref{eq:face_mobility} (see \Cref{app:mg_operators}).
This surrogate is paired with the diagonal smoother $S_l$ and employs a three-step scheduled-relaxation Jacobi (SRJ)\cite{yang_efficient_2017}.

In the elasticity-dominated regime, this pointwise approximation is replaced by
a Haar detail-space surrogate that restricts the local elastic stiffness to
zero-mean $2\times 2$ block oscillations, whose far-field elastic response
decays as a dipole, $\mathcal{O}(1/r^2)$ (see \Cref{app:oscillatory_smoother}).
Relaxation is performed with the three-step Chebyshev schedule whose spectral
derivation is given in \Cref{app:smoother_error}.

\begin{figure}[t]
	\centering
	\definecolor{gmgBlue}{RGB}{31, 119, 180}
	\definecolor{gmgBlueDark}{RGB}{24, 95, 145}
	\definecolor{gmgGreen}{RGB}{44, 160, 44}
	\definecolor{gmgGreenDark}{RGB}{30, 120, 30}
	\definecolor{gmgOrange}{RGB}{230, 126, 34}
	\definecolor{gmgDark}{RGB}{45, 55, 72}

	\resizebox{\textwidth}{!}{%
		\begin{tikzpicture}[
				font=\sffamily,
				>=Stealth,
				fluidBlue/.style={draw=gmgBlue, fill=gmgBlue},
				fluidFill/.style={fill=gmgBlue, fill opacity=0.18},
				elastGreen/.style={draw=gmgGreen, fill=gmgGreen},
				elastFill/.style={fill=gmgGreen, fill opacity=0.22},
				coarseDark/.style={draw=gmgDark, fill=gmgDark, text=white},
				vnodeBlue/.style={circle, fluidBlue, inner sep=2.6pt, line width=0.8pt},
				vnodeGreen/.style={circle, elastGreen, inner sep=2.6pt, line width=0.8pt},
				arrowDown/.style={->, line width=0.85pt, draw=black!75},
				arrowUp/.style={->, line width=0.85pt, draw=black!75},
				panelTitle/.style={font=\sffamily\bfseries\small, anchor=west},
				card/.style={rounded corners=3pt, line width=0.6pt}
			]

			\node[panelTitle] at (0.0, 8.6) {(a) Regime-adaptive truncated V-cycle};

			\node[font=\sffamily\scriptsize\bfseries, text=black!70] at (6.50, 8.10) {Per-level V-cycle hierarchy};

			\def\drawGapPlot#1#2#3#4#5#6{%
				\begin{scope}[shift={(0.30, #1 - 0.45)}]
					\begin{scope}
						\clip (0, 0) rectangle (2.1, #2);
						\fill[#3]
						plot[domain=-1:1, samples=41] ({1.05 + 1.05*\x}, {0.12 + 0.72*(\x)^4})
						-- (2.1, 0) -- (0, 0) -- cycle;
					\end{scope}
					\draw[black!45, line width=0.5pt] (0, 0) -- (2.1, 0);
					\draw[black!45, line width=0.5pt] (0, 0) -- (0, 0.95);
					\draw[black!85, line width=0.95pt]
					plot[domain=-1:1, samples=41] ({1.05 + 1.05*\x}, {0.12 + 0.72*(\x)^4});
					\draw[densely dashed, line width=0.8pt, draw=#6] (0, #2) -- (2.1, #2);
					\node[font=\sffamily\scriptsize\bfseries, anchor=south west, inner sep=1pt] at (0.04, 0.96) {#4};
					\node[font=\sffamily\scriptsize, text=#6, anchor=north, inner sep=2pt] at (1.05, -0.04) {#5};
					\node[font=\scriptsize, text=#6, anchor=west, inner sep=1.5pt] at (2.12, #2) {$\gamma h_l^*$};
				\end{scope}
			}

			\drawGapPlot{6.80}{0.08}{fill=none}{$l=0$ ($N$)}{$A_0 = 0 \le \pi r_c^2$}{gmgBlue}
			\drawGapPlot{4.65}{0.16}{elastFill}{$l=1$ ($N/2$)}{$A_1 > \pi r_c^2$}{gmgGreen}
			\drawGapPlot{2.50}{0.32}{elastFill}{$l=2$ ($N/4$)}{$A_2 > \pi r_c^2$}{gmgGreen}

			\node[vnodeBlue]  (L0pre)  at (3.50, 6.80) {};
			\node[vnodeBlue]  (L0post) at (9.50, 6.80) {};

			\node[vnodeGreen] (L1pre)  at (4.20, 4.65) {};
			\node[vnodeGreen] (L1post) at (8.80, 4.65) {};

			\node[vnodeGreen] (L2pre)  at (4.90, 2.5) {};
			\node[vnodeGreen] (L2post) at (8.10, 2.5) {};

			\node[coarseDark, rounded corners=3pt, minimum width=2.8cm, minimum height=0.72cm, align=center, font=\sffamily\scriptsize\bfseries] (Lc) at (6.50, 0.55) {%
				Exact Dense Solve\\[-1pt]
			};

			\draw[arrowDown] (L0pre) -- (L1pre) node[midway, left=3pt, font=\scriptsize] {$R_0$};
			\draw[arrowDown] (L1pre) -- (L2pre) node[midway, left=3pt, font=\scriptsize] {$R_1$};
			\draw[arrowDown, densely dashed] (L2pre) -- (Lc.north west) node[midway, left=3pt, font=\scriptsize] {$R_{L_{\mathrm{mg}}-1}$};

			\draw[arrowUp, densely dashed] (Lc.north east) -- (L2post) node[midway, right=3pt, font=\scriptsize] {$P_{L_{\mathrm{mg}}-1}$};
			\draw[arrowUp] (L2post) -- (L1post) node[midway, right=3pt, font=\scriptsize] {$P_1$};
			\draw[arrowUp] (L1post) -- (L0post) node[midway, right=3pt, font=\scriptsize] {$P_0$};

			\node[font=\sffamily\tiny, text=black!65, above=3pt of L0pre]  {Pre-smooth};
			\node[font=\sffamily\tiny, text=black!65, above=3pt of L0post] {Post-smooth};

			\node[align=center, font=\sffamily\scriptsize, text=gmgBlueDark] at (6.50, 6.80) {%
				\textbf{Fluid-dominated}\\
				point-wise surrogate\\
				SRJ smoother
			};

			\node[align=center, font=\sffamily\scriptsize, text=gmgGreenDark] at (6.50, 4.65) {%
				\textbf{Elasticity-dominated}\\
				Haar detail surrogate\\
				Detail smoother
			};

			\node[align=center, font=\sffamily\scriptsize, text=gmgGreenDark] at (6.50, 2.5) {%
				\textbf{Elasticity-dominated}\\
				Haar detail surrogate\\
				Detail smoother
			};

			\draw[black!25, densely dashed, line width=0.6pt] (10.15, -0.10) -- (10.15, 8.65);

			\node[panelTitle] at (10.45, 8.6) {(b) $2 \times 2$ Haar detail split};
			\node[panelTitle] at (12.0, 8.25) {(green levels)};

			\begin{scope}[shift={(10.85, 6.20)}]
				\fill[gmgGreen, fill opacity=0.85] (0, 0.45) rectangle (0.45, 0.90);
				\fill[gmgGreen, fill opacity=0.35] (0.45, 0.45) rectangle (0.90, 0.90);
				\fill[gmgGreen, fill opacity=0.20] (0, 0) rectangle (0.45, 0.45);
				\fill[gmgGreen, fill opacity=0.60] (0.45, 0) rectangle (0.90, 0.45);
				\draw[black!75, line width=0.6pt] (0, 0) grid[step=0.45] (0.90, 0.90);
				\node[font=\sffamily\scriptsize, anchor=west, align=left] at (1.15, 0.45) {%
					\textbf{Fine $2 \times 2$ block error $e_l$}\\
					Orthogonal decomposition:\\
					Block mean + Zero-mean detail \;
				};
			\end{scope}

			\draw[->, line width=0.8pt, black!65] (11.30, 6.08) -- (11.30, 5.45);

			\draw[card, draw=gmgDark!50, fill=gmgDark, fill opacity=0.04]
			(10.50, 3.20) rectangle (16.3, 5.35);

			\begin{scope}[shift={(10.85, 3.70)}]
				\fill[gmgGreen, fill opacity=0.50] (0, 0) rectangle (0.90, 0.90);
				\draw[black!75, line width=0.6pt] (0, 0) grid[step=0.45] (0.90, 0.90);
				\node[font=\tiny, text=black!75] at (0.45, -0.22) {Block mean};
			\end{scope}

			\node[font=\sffamily\scriptsize, anchor=west, align=left] at (12.10, 4.28) {%
				\textbf{\textcolor{gmgDark}{Block Mode (monopole)}}\\[2pt]
				$\bullet$ Decay: $\mathcal{O}(1/r)$ (long-range)\\
				$\bullet$ Passed to coarser level $l+1$
			};

			\node[font=\sffamily\bfseries\normalsize, text=black!65] at (13.52, 2.88) {$+$};

			\draw[card, draw=gmgDark!50, fill=gmgDark, fill opacity=0.04]
			(10.50, 0.35) rectangle (16.3, 2.55);

			\begin{scope}[shift={(10.85, 0.90)}]
				\fill[gmgGreen, fill opacity=0.55] (0, 0.45) rectangle (0.45, 0.90);
				\fill[white] (0.45, 0.45) rectangle (0.90, 0.90);
				\fill[white] (0, 0) rectangle (0.45, 0.45);
				\fill[gmgGreen, fill opacity=0.55] (0.45, 0) rectangle (0.90, 0.45);
				\draw[black!75, line width=0.6pt] (0, 0) grid[step=0.45] (0.90, 0.90);
				\node[font=\scriptsize\bfseries] at (0.225, 0.675) {$+$};
				\node[font=\scriptsize\bfseries] at (0.675, 0.675) {$-$};
				\node[font=\scriptsize\bfseries] at (0.225, 0.225) {$-$};
				\node[font=\scriptsize\bfseries] at (0.675, 0.225) {$+$};
				\node[font=\tiny, text=black!75] at (0.45, -0.22) {Zero-mean};
			\end{scope}

			\node[font=\sffamily\scriptsize, anchor=west, align=left] at (12.10, 1.45) {%
				\textbf{\textcolor{gmgGreenDark}{Detail Mode (dipole)}}\\[2pt]
				$\bullet$ Decay: $\mathcal{O}(1/r^2)$ (short-range)\\
				$\bullet$ Damped on level $l$
			};

		\end{tikzpicture}%
	}
	\caption{Regime-adaptive geometric multigrid preconditioner.
	(a) Truncated V-cycle hierarchy from the fine grid ($l=0$) to the base $l=L_{\mathrm{mg}}$, where a direct solve is performed.
	At each intermediate level, the crossover thickness $h_l^* \propto \Delta x_l$ doubles under coarsening, expanding the elasticity-dominated contact patch $A_l$ (shaded).
	Levels with $A_l \le \pi r_c^2$ use the $K_{00,\mathrm{eff}}^{(l)}$ surrogate and SRJ smoothing (blue);
	levels with $A_l > \pi r_c^2$ switch to the Haar detail-space surrogate and Chebyshev smoothing (green).
	(b) On elasticity-dominated levels, each $2\times 2$ block mode $e_l$ splits orthogonally into a block-mean monopole, passed untouched to the coarser level, and a zero-mean dipole detail damped locally.}
	\label{fig:gmg_haar}
\end{figure}
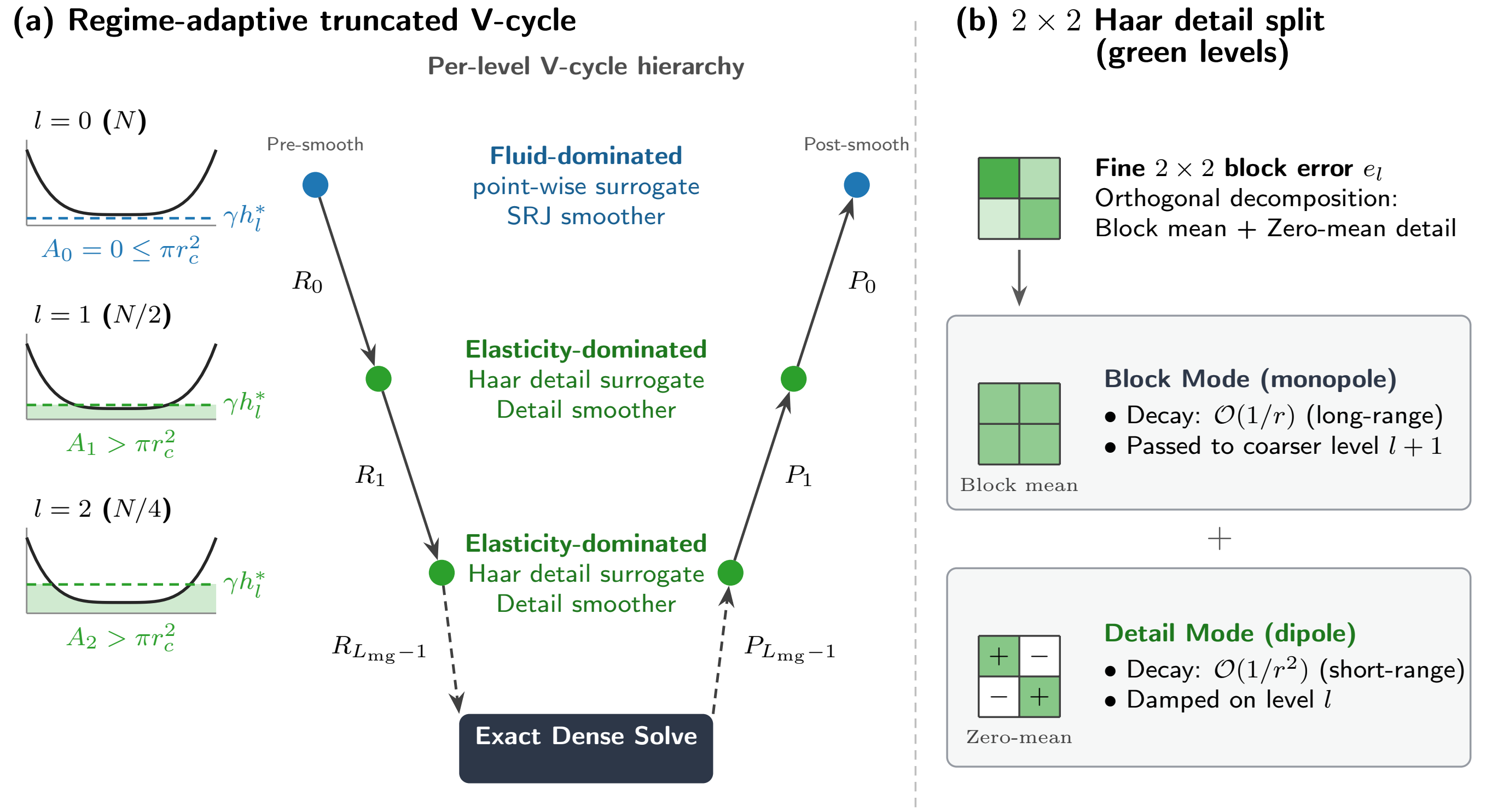

To achieve fast convergence in both regimes, the smoother is selected per level
within the V-cycle. This is because the physical character of the intermediate
operator itself changes with the grid spacing: on level $l$ the fluid stiffness
scales as $\Delta t\,\mathrm{St}\,h^3/\Delta x_l^2$ while the elastic
self-influence scales as $K_{0,0}^{(l)} \propto \Delta x_l$, so the two
contributions balance at the level-dependent crossover thickness
\begin{equation}
	h_l^* = \left( \frac{K_{00, \mathrm{eff}}^{(l)} \Delta x_l^2}{\Delta t\,\mathrm{St}} \right)^{1/3}
	\propto
	\Delta x_l \, .
	\label{eq:h_star_level}
\end{equation}
On each intermediate level we measure the area of the elasticity-dominated region,
\begin{equation}
	A_l = \sum_{i,j} \left[ h_{l}^{n}(i,j) < \gamma h_l^* \right] \Delta x_l^2 \, ,
	\label{eq:haar_area}
\end{equation}
and select the Haar surrogate whenever $A_l > \pi r_c^2$, where $r_c$ is an order-one patch radius in contact units, hence independent of the domain size $L$, and $\gamma = 2$ scales the mask depth.
We found that setting $r_c = 0.32$ yields the best results for impacts.
Since $h_l^*$ doubles on every coarser level while each cell covers four times the area, coarser levels satisfy the criterion for larger values of film thickness.
The V-cycle thus mixes both surrogates.
This mixed preconditioning remains valid:
the zero-block-mean property of the Haar post-smoother holds for any upstream coarse correction (the prolongation is piecewise constant), and each level's pre- and post-smoothing pair is self-adjoint within its mode, so the composite preconditioner stays symmetric positive definite for any assignment of smoothers across levels. See \Cref{fig:gmg_haar} for a schematic of the mixed smoother V-cycle.

The grid hierarchy is coarsened to a target base resolution $N_c \times N_c$,
bounded between a floor of $32$ and a ceiling of $128$, targeting five
intermediate levels where hardware permit:
\begin{equation}
	N_c = \min\!\left(\max\!\left(
		\left\lfloor \frac{N}{32} \right\rfloor, \, 32\right), \, 128\right) \, .
	\label{eq:coarse_cap}
\end{equation}
At this coarsest level, the local approximation is discarded.
The exact, fully coupled dense linear system, comprising both the global elastic influence matrix and the restricted fluid stencil, is explicitly assembled and factorized once per time step via Cholesky decomposition.
Capping $N_c \le 128$ limits the dense Cholesky factor to $2.0\text{ GiB}$ in double precision, trading fast GPU tensor-core FLOPs once per step to eliminate fine-grid FFT iterations.

The outer CG solver terminates when the residual falls below a prescribed
relative tolerance ($\Vert{}\varrho\Vert{} < \text{tol} \times
	\Vert{}b\Vert{}$). A static maximum iteration bound is additionally imposed to
guarantee deterministic memory allocation and tracing by the XLA compiler on
the GPU. See the pseudo-code of the adaptive preconditioner in
\Cref{alg:gmg_preconditioner}.

\begin{algorithm}[ht]
	\caption{Regime-Adaptive Geometric Multigrid Preconditioner}
	\label{alg:gmg_preconditioner}
	\begin{algorithmic}[1]
		\Require Residual $\varrho_0$, gap $h_0^n$, grid sizes $N, N_c$
		\Ensure Preconditioned residual $z_0 = M_{\mathrm{GMG}}^{-1} \varrho_0$
		\Statex \textbf{Phase 1: Per-timestep setup} \hfill ($L_{\mathrm{mg}} \gets \log_2(N / N_c)$)
		\For{$l = 0$ \textbf{to} $L_{\mathrm{mg}} - 1$}
		\State Restrict $h_{l+1}^n$ harmonically (\Cref{app:multigrid_details}); evaluate $h_l^*$ (\Cref{eq:h_star_level}) and $A_l$ (\Cref{eq:haar_area})
		\If{$A_l > \pi r_c^2$}
		\State Set $(\widetilde{\mathcal{L}}_l, S_l, \text{relaxation weights})$ to Haar detail surrogate \& Chebyshev schedule
		\Else
		\State Set $(\widetilde{\mathcal{L}}_l, S_l, \text{relaxation weights})$ to pointwise elastic surrogate \& SRJ schedule
		\EndIf
		\EndFor
		\State Update fluid block of dense $\mathcal{L}_{L_{\mathrm{mg}}}$ on $N_c \times N_c$ and compute its Cholesky factor
		\Statex \textbf{Phase 2: V-cycle (per CG iteration)}
		\For{$l = 0$ \textbf{to} $L_{\mathrm{mg}} - 1$}
		\State Pre-smooth error and restrict residual
		\EndFor
		\State Solve $\mathcal{L}_{L_{\mathrm{mg}}} e_{L_{\mathrm{mg}}} = \varrho_{L_{\mathrm{mg}}}$ via Cholesky back-substitution
		\For{$l = L_{\mathrm{mg}} - 1$ \textbf{downto} $0$}
		\State Prolongate coarse correction and post-smooth error
		\EndFor
		\State \Return $z_0 \gets e_0$
	\end{algorithmic}
\end{algorithm}
\subsection{Stability analysis and numerical convergence
}
\label{sec:stability_convergence_checks}

In the normal-impact configuration,
the implicit velocity pairing of
\Cref{sec:temporal_discretization,sec:kinematics_presure_split}, ensures that
fluid-solid work cancels exactly at the discrete level.
Because the same unknown velocity $V^{n+1}$ drives both the pressure solve,
\Cref{eq:semi_implicit_reynolds},
and the position update,
the coupled scheme is unconditionally energy-dissipative, for any positive film
thickness and timestep $\Delta t$.
The result is established in \Cref{app:convergence_proof} for the inertial
regime, $M \neq 0$,
in the pure normal-impact configuration:
no sliding,
no evaporation source.
%
%
The load-controlled closure is recovered exactly in the limit $M \to 0$,
\Cref{eq:pressure_split_update_M=0}.
%
The proof requires
a smooth exact solution,
a strictly positive gap,
consistent initial data,
and far-field pressure decay at the boundary of the domain.

\begin{figure}[tbp]
	\centering
	\begin{overpic}[width=.8\linewidth]{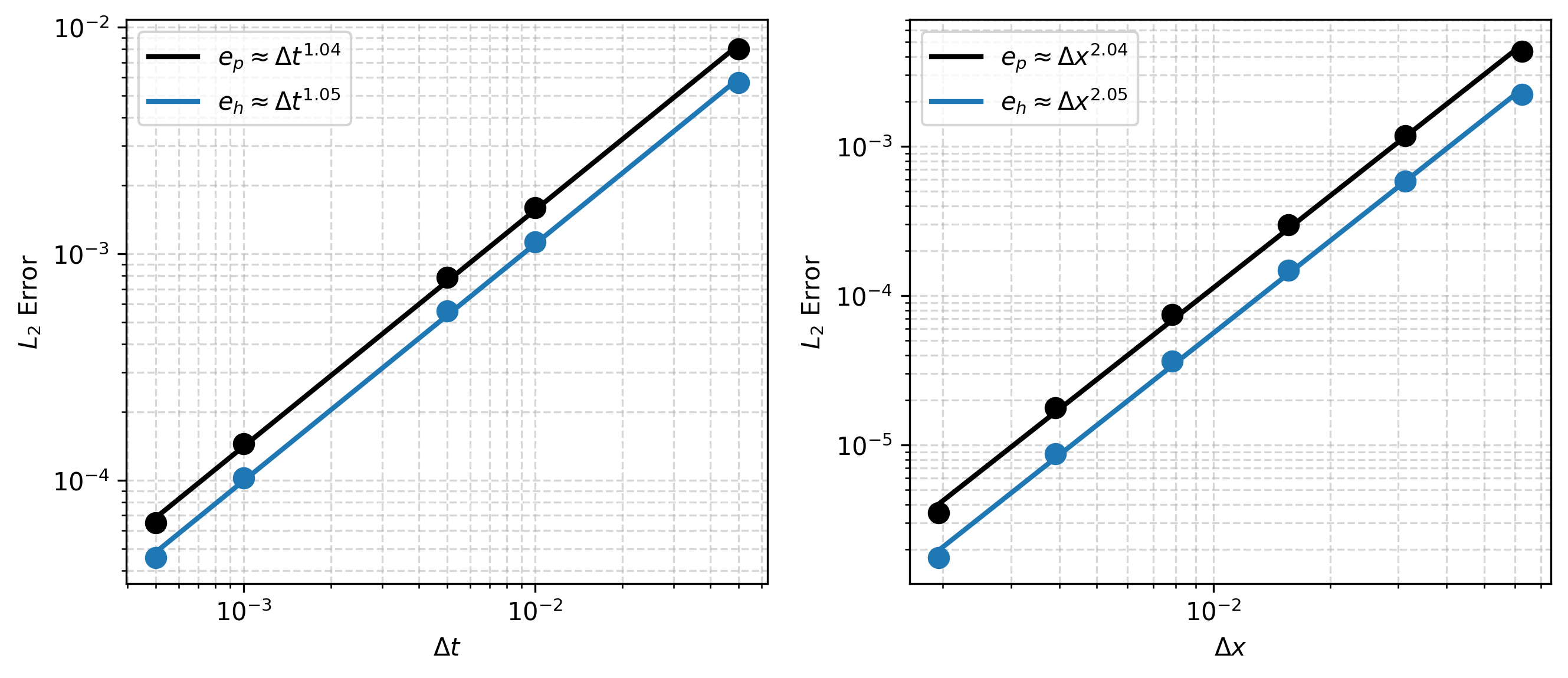}
		\put(0, 46){\textbf{(a)}}
		\put(51, 46){\textbf{(b)}}
	\end{overpic}
	\caption{\textbf{(a)} Temporal and \textbf{(b)} spatial convergence of pressure and film thickness at a fixed time, $t=2.0$, during purely normal impact of a parabolic profile.}
	\label{fig:spatial_temporal_conv}
\end{figure}

We analyze the error convergence rates numerically on a smooth parabolic normal
impact, ($f(x, y) = (x^2 + y^2)/2$, $\mathrm{St}=100$) evaluated at $t=2.0$ in
the elastic rebound phase. For spatial convergence ($\Delta t = 5 \times
	10^{-4}$), coarser grids are compared against a high-resolution reference grid
($N=4096$), mapped to the coarse ones via block averaging. For temporal
convergence ($N=512$) runs are compared against a reference time step of
$\Delta t = 10^{-4}$.
As shown in \Cref{fig:spatial_temporal_conv} the discrete $L^2$ errors of both
pressure ($e_p$) and film thickness ($e_h$) exhibit second order spatial
convergence and first order temporal convergence.

\section{Software implementation}
\label{eq:software implementation}

The numerical framework is implemented in Python using JAX \cite{jax_2018},
enabling hardware-accelerated Just-In-Time (JIT) compilation and native
automatic differentiation. The software architecture is modular and relies on
JAX's PyTrees to pass the simulation state throughout the computational graph.
Configuration objects are likewise frozen dataclasses registered as PyTrees,
with an explicit static/dynamic field split that fixes array shapes and traced
parameters at compile time.

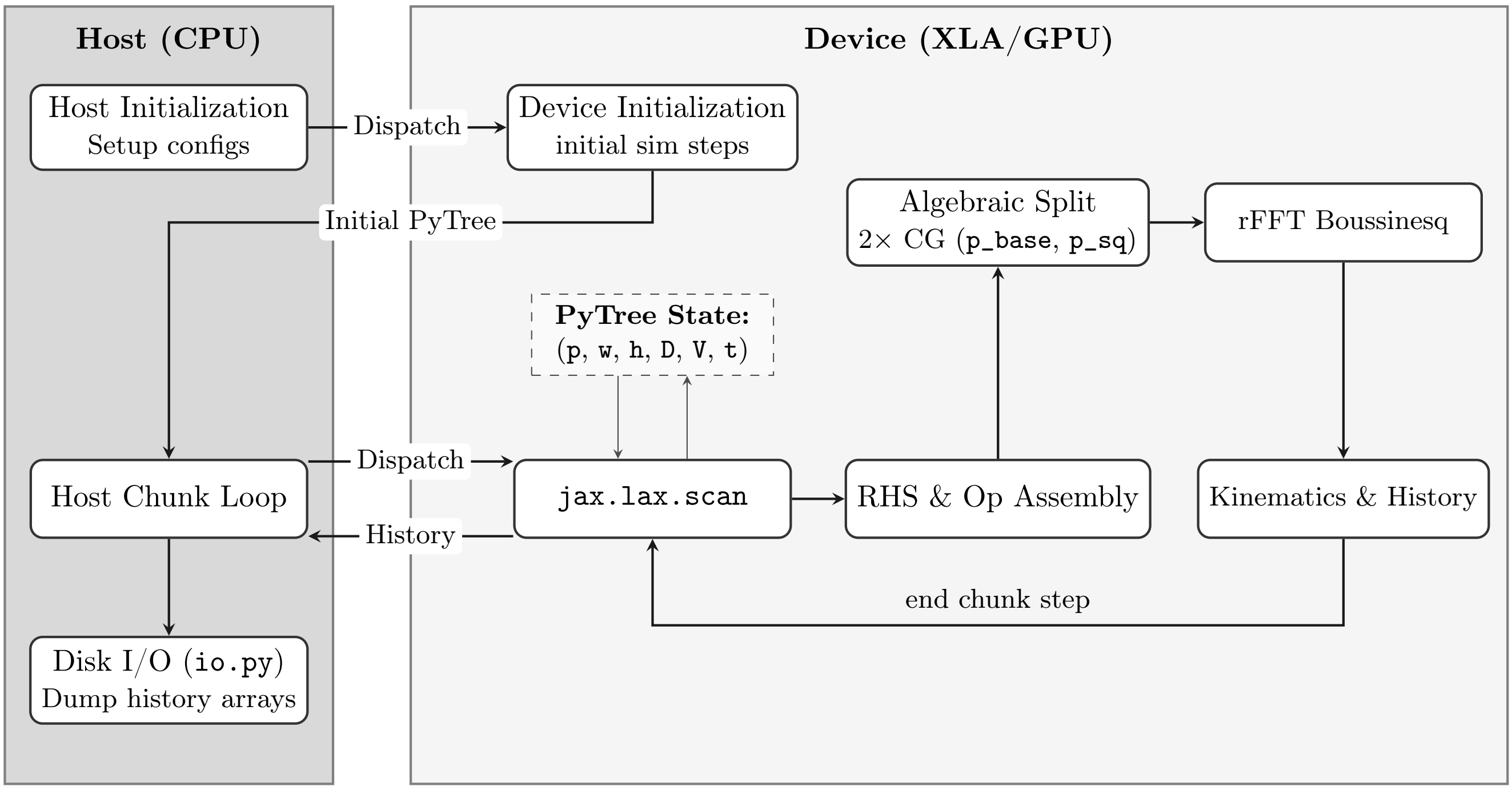
\begin{figure*}
	\centering
	\begin{tikzpicture}[
		box/.style={rectangle, draw=black!80, rounded corners, align=center, minimum width=3.2cm, minimum height=0.9cm, font=\small, fill=white, thick},
		state_box/.style={rectangle, draw=black!70, dashed, align=center, fill=black!2, minimum width=2.8cm, minimum height=0.8cm, font=\footnotesize},
		arrow/.style={-stealth, thick, draw=black!90},
		dashed_arrow/.style={-stealth, draw=black!70},
		cross_label/.style={fill=white, inner sep=2pt, rounded corners=2pt, font=\footnotesize, text=black}
	]

	\begin{scope}[on background layer]
		\draw[fill=black!15, draw=black!50, thick] (-1.9, -3.8) rectangle (1.9, 5.2);
		\node[font=\bfseries\small] at (0, 4.8) {Host (CPU)};

		\draw[fill=black!4, draw=black!50, thick] (2.8, -3.8) rectangle (15.5, 5.2);
		\node[font=\bfseries\small] at (9.15, 4.8) {Device (XLA/GPU)};
	\end{scope}

	\node[box] (init)       at (0, 3.8) {Host Initialization\\{\footnotesize Setup configs}};
	\node[box] (hostloop)   at (0, -0.5){Host Chunk Loop};
	\node[box] (io)         at (0, -2.6){Disk I/O (\texttt{io.py})\\{\footnotesize Dump history arrays}};

	\node[box] (dev_init)   at (5.6, 3.8) {Device Initialization\\{\footnotesize initial sim steps}};
	\node[box]       (scan)   at (5.6, -0.5) {\texttt{jax.lax.scan}};
	\node[state_box] (pytree) at (5.6, 1.4)  {\textbf{PyTree State:}\\(\texttt{p}, \texttt{w}, \texttt{h}, \texttt{D}, \texttt{V}, \texttt{t})};

	\node[box]      (rhs)            at (9.6, -0.5) {RHS \& Op Assembly};
	\node[box]      (implicit_solve) at (9.6, 2.7)  {Algebraic Split\\{\footnotesize $2\times$ CG (\texttt{p\_base}, \texttt{p\_sq})}};

	\node[box]      (elastic)        at (13.6, 2.7) {{\footnotesize rFFT Boussinesq}};
	\node[box]      (step)           at (13.6, -0.5){{\footnotesize Kinematics \& History}};

	\draw[arrow] (init) -- node[cross_label, midway] {Dispatch} (dev_init);

	\draw[arrow] (dev_init.south) -- (5.6, 2.7) -- node[cross_label, midway] {Initial PyTree} (0, 2.7) -- (hostloop.north);

	\draw[arrow] (hostloop) -- (io);

	\draw[arrow] (hostloop.15) -- node[cross_label, midway] {Dispatch} (scan.165);
	\draw[arrow] (scan.195)    -- node[cross_label, midway] {History}  (hostloop.345);

	\draw[dashed_arrow] ([xshift=-0.4cm]pytree.south) -- ([xshift=-0.4cm]scan.north);
	\draw[dashed_arrow] ([xshift=0.4cm]scan.north)    -- ([xshift=0.4cm]pytree.south);

	\draw[arrow] (scan) -- (rhs);
	\draw[arrow] (rhs) -- (implicit_solve);
	\draw[arrow] (implicit_solve) -- (elastic);
	\draw[arrow] (elastic) -- (step);
	\draw[arrow] (step.south) -- ++(0,-1.0) -| node[above, near start, font=\footnotesize] {end chunk step} (scan.south);

\end{tikzpicture}
	\caption{Software architecture and data flow of the JEHLS solver.
		The simulation state is encapsulated in a PyTree and passed across the CPU-GPU boundary at chunk intervals.}
	\label{fig:software_architecture}
\end{figure*}

The codebase is structured into four primary layers: the physical
discretization, the linear solvers, the differentiable execution engine, and an
I/O and reproducibility layer. All simulations are run in double precision. An
overview of the computational flow is shown in
\Cref{fig:software_architecture}.

\subsection{Execution}
\label{sec:execuction}

The simulation is advanced in chunks of $N_{\mathrm{chunk}}$ time steps
($n_{\mathrm{chunks}} = N_{\mathrm{tot}}/N_{\mathrm{chunk}}$, see
\Cref{fig:software_architecture}). At start-up, after a short
initialization phase, the host assembles the static domain and kernel data and
compiles the chunk integrator into a single XLA program containing one
\texttt{jax.lax.scan} loop. Because the scan body is compiled once, the device
working set is that of a single time step and is independent of both the chunk
length and the total simulated time; only the per-step diagnostic scalars are
stacked across the chunk. Step-invariant grid and kernel arrays are passed as
runtime arguments so they are not duplicated into the
executable. The host regains control after each chunk, at a single synchronization
point, for streaming I/O, NaN/rebound monitoring, and profiling. An
HDF5 recorder streams scalar diagnostics and grid snapshots
together with provenance. Reproducibility is further enforced through pinned dependencies,
fixed random seeds, and a CI pipeline running linting and the unit-test suite.


\subsection{Automatic differentiation}
\label{sec:ad}

Concerning the inverse design, because transient elastohydrodynamic simulations
are computationally expensive, storing the full unrolled computational graph of
the time-stepping loop for backpropagation is prohibitive. We mitigate this
using a combination of gradient checkpointing and vector-Jacobian products for
the linear solver, enabled by JAX built-in functions. We evaluate the gradient
across the full simulation trajectory using backpropagation through time. A
hierarchical gradient checkpointing \cite{griewank_algorithm_2000}
(\texttt{@jax.checkpoint}) selectively discards intermediate time-step states
during the forward pass and recomputes them sequentially during the backward
pass. This keeps memory consumption low, as we will show in
\Cref{sec:computational_performance}.

For our optimization cases, we define an objective function to minimize (or
maximize) $\mathcal{J}(p(\mathbf{\theta}), \mathbf{\theta})$ which depends on a
set of tunable parameters, $\mathbf{\theta}$. At each time step $n$, the
forward pass solves the two independent linear systems, which can be cast as
root-finding residuals: $R_{base} = \mathcal{L}(h^n)p_{base}^{n+1} - b_{base}^n(h^n)
	= 0$ and $R_{sq} = \mathcal{L}(h^n)p_{sq}^{n+1} - (-\Delta t) = 0$. Tracing the
internal Krylov iterations of the CG solver to find these roots is both
prohibitive for the memory and numerically unstable. Instead, JAX's CG
implementation uses \texttt{jax.lax.custom\_linear\_solve} to bypass the
forward solvers' internal computational graph. By applying the implicit
function theorem~\cite{blondel_efficient_2022} at each time step, the backward
pass directly evaluates the sensitivities. Because the unified algebraic split
is used across all physical regimes, this custom adjoint rule is dispatched
across both branches, solving two associated adjoint linear systems for the
vectors $\bar{b}_{base}^n = (\partial \mathcal{J} / \partial b^n_{base})^T$ and
$\bar{b}_{sq}^n = (\partial \mathcal{J} / \partial b^n_{sq})^T$:
\begin{align}
	\mathcal{L}(h^n)^T \bar{b}_{base}^n = \bar{p}_{base} \, , &  &
	\mathcal{L}(h^n)^T \bar{b}_{sq}^n = \bar{p}_{sq} \, ,
	\label{eq:adjoint_solve}
\end{align}
where $\bar{p}_{base}$ and $\bar{p}_{sq}$ are the incoming adjoints backpropagated from the exact state assembly ($p^{n+1} = p_{base} + V^{n+1} p_{sq}$).
Because both the Boussinesq convolution kernel $\mathcal{K}$ and the harmonic-averaged FV diffusion stencil are self-adjoint ($\mathcal{L}^T = \mathcal{L}$), \Cref{eq:adjoint_solve} is solved using the exact same matrix-free CG routine and GMG preconditioner as the forward pass.

While $\mathcal{L}(h^n)$ is linear with respect to the pressure fields,
propagating gradients across time steps requires accounting for the explicit
dependence of both the operator conductivity $(h^n)^3$ and the right-hand side
$b_{base}^n$ on the previous film thickness $h^n$. Once $\bar{b}_{base}^n$ and
$\bar{b}_{sq}^n$ are obtained from \Cref{eq:adjoint_solve}, differentiating the
implicit constraints yields the total adjoint contribution to the film
thickness at step $n$:
\begin{equation}
	\bar{h}^n = \left(\frac{\partial b_{base}^n}{\partial h^n}\right)^T \bar{b}_{base}^n
	- \left(\frac{\partial \left[\mathcal{L}(h^n) p_{base}\right]}{\partial h^n}\right)^T \bar{b}_{base}^n - \left(\frac{\partial \left[\mathcal{L}(h^n) p_{sq}\right]}{\partial h^n}\right)^T \bar{b}_{sq}^n
	+ \bar{h}_{\text{obs}}^n,
	\label{eq:adjoint_h}
\end{equation}
where $\bar{h}_{\text{obs}}^n$ denotes any direct sensitivity of the loss function (such as tangential shear forces $F_x, F_y$) to $h^n$. Note that the squeeze right-hand side ($-\Delta t$) has no dependence on $h^n$, so its derivative vanishes.

In JAX, defining $\mathcal{L}$ and $b_{base}^n$ to capture $h^n$ from the
time-step scope automates these vector-Jacobian products (VJPs) outside the
iterative loop: the first term differentiates the explicit geometric and source
terms in $b_{base}^n$, while the subsequent terms differentiate single
matrix-free evaluations of the linear operators (with the converged forward
solutions $p_{base}$ and $p_{sq}$ held fixed) with respect to the face-centered
$(h^n)^3$ conductivities. Finally, through the kinematic gap relation $h^n =
	D^n + f(x) + s(x,t^n) + (2/\pi^2) \mathcal{K}*p^n$, the adjoint $\bar{h}^n$ is
convolved with the self-adjoint elastic kernel to seed the pressure adjoint for
the preceding time step ($\bar{p}^n \mathrel{+}= (2/\pi^2)
	\mathcal{K}*\bar{h}^n$), while simultaneously accumulating gradients into the
rigid-body kinematics ($\bar{D}^n$) and static or dynamic surface topographies
($\bar{f}, \bar{s}$).

This approach decouples the memory and automatic differentiation cost of the backward pass from the
iteration count of the forward solvers. The exactness of the end-to-end
analytical gradients across multi-step trajectories was verified against
second-order central finite differences using
\texttt{jax.test\_utils.check\_grads} for a simulation consisting of four time
steps and two chunks.




\section{Physical Validation}
\label{sec:physical_validation}

Having presented the numerical methods and software implementation, we now validate our
solver against prior results from the literature, for various scenarios.
The exact initialization protocol for each simulation depends on the physical
scenario we are simulating, see \Cref{app:initialization} for further details.

\subsection{Normal Impact}

A misleadingly simple problem in EHL literature is the cushioned normal impact
of solid bodies \cite{davis_elastohydrodynamic_1986, zheng_air_2021}, which
resembles that of droplets \cite{hicks_air_2010}. Here, we validate our solver
against the simulations for spherical \cite{bertin_similarity_2024} and
axisymmetric shapes \cite{garcia-suarez_matter_2026}. We test profiles of the
kind $f(x, y) = 0.5 (x^2 + y^2)^{n/2}$, where $n$ is the shape exponent and
dictates the sharpness of the indenter, \emph{i.e.} $n=2$ is a paraboloid while
$n \gg 2$ approaches a cylinder.

\begin{figure}[tbp]
	\centering
	\begin{overpic}[trim={0 0.5cm 0 3.25cm},clip,width=0.25\linewidth]{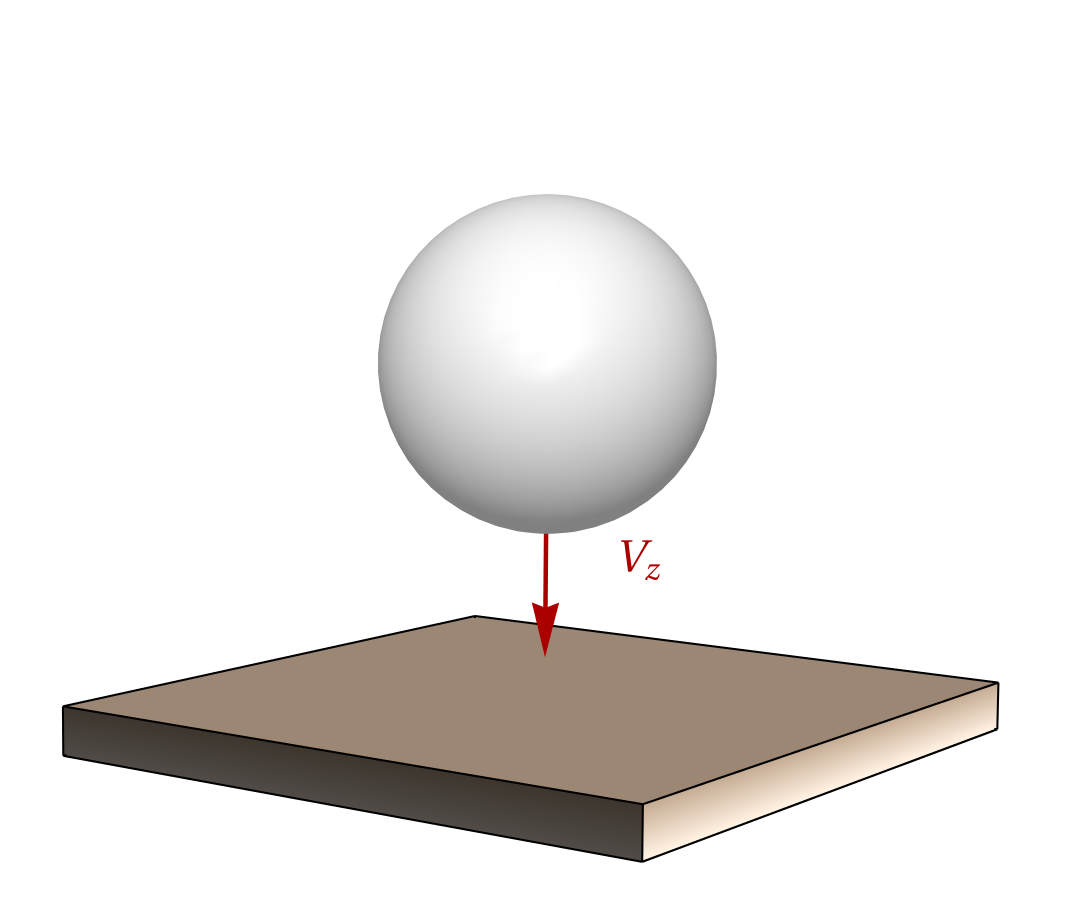}
		\put(45, 80){\textbf{(a)}}
	\end{overpic}\hfill
	\begin{overpic}[width=.73\linewidth]{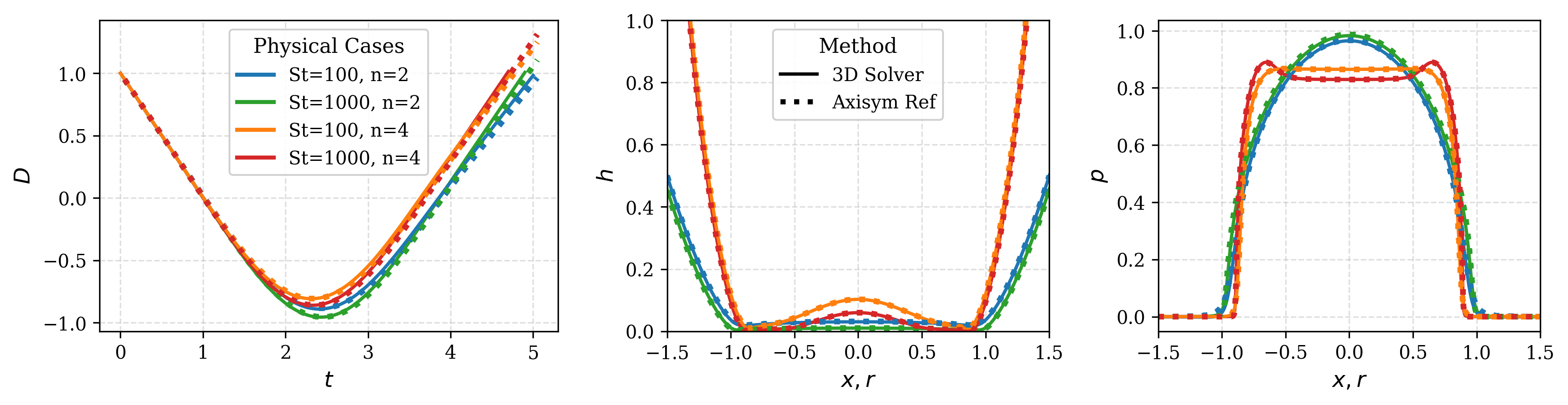}
		\put(17, 27){\textbf{(b)}}
		\put(51, 27){\textbf{(c)}}
		\put(85, 27){\textbf{(d)}}
	\end{overpic}
	\caption{
		\textbf{(a)} Scheme of a soft sphere approaching a rigid substrate at velocity $V_z$.
		Validation of purely normal impact of axisymmetric shapes against the axisymmetric results of \cite{garcia-suarez_dataset_2026} for $\mathrm{St}= 100, \, 1000$:
		the undeformed gap thickness $D(t)$ \textbf{(b)}, and 1D slices along $y=0$ of the thickness \textbf{(c)} and pressure profiles \textbf{(d)} at maximum indentation.
	}
	\label{fig:validation_impact}
\end{figure}

Over the course of the simulation, we track scalar values such as the undeformed
gap thickness $D$.
We set $\mathrm{St}=100, \, 1000$, $\lambda_{lub}=0$ and $\Lambda_{LF}=0$ and
the exponent $n=2, \, 4$.
Results are reported in \Cref{fig:validation_impact} across the four different
parameters, for both scalars over time and for the $y=0$ slice at maximum
deformation.

The agreement between our 3D solver and the simpler axisymmetric one
proves that JEHLS is capable of handling normal impact correctly.
In \Cref{sec:novel_shape} we will show cases that axisymmetric solvers cannot
tackle.

\subsection{Sliding (Tribology)}

We test our framework for the sliding of soft surfaces with full fluid
lubrication. While two dimensional systems have been studied in detail,
\cite{kargar-estahbanati_nonmonotonic_2025, bertin_transition_2026a} they
usually rely on different formulations for the elastic kernels in line
contacts.
Here we keep the full 3D elastic kernel for point load and compare it
against the results from \cite{wu_solving_2023, wu_lubricated_2020} who solve
the equations in cylindrical coordinates for a smooth rigid sphere sliding
against a soft interface, without cavitation.

\begin{figure}
	\centering
	\begin{overpic}[trim={0 0.5cm 0 3cm},clip,width=0.4\linewidth]{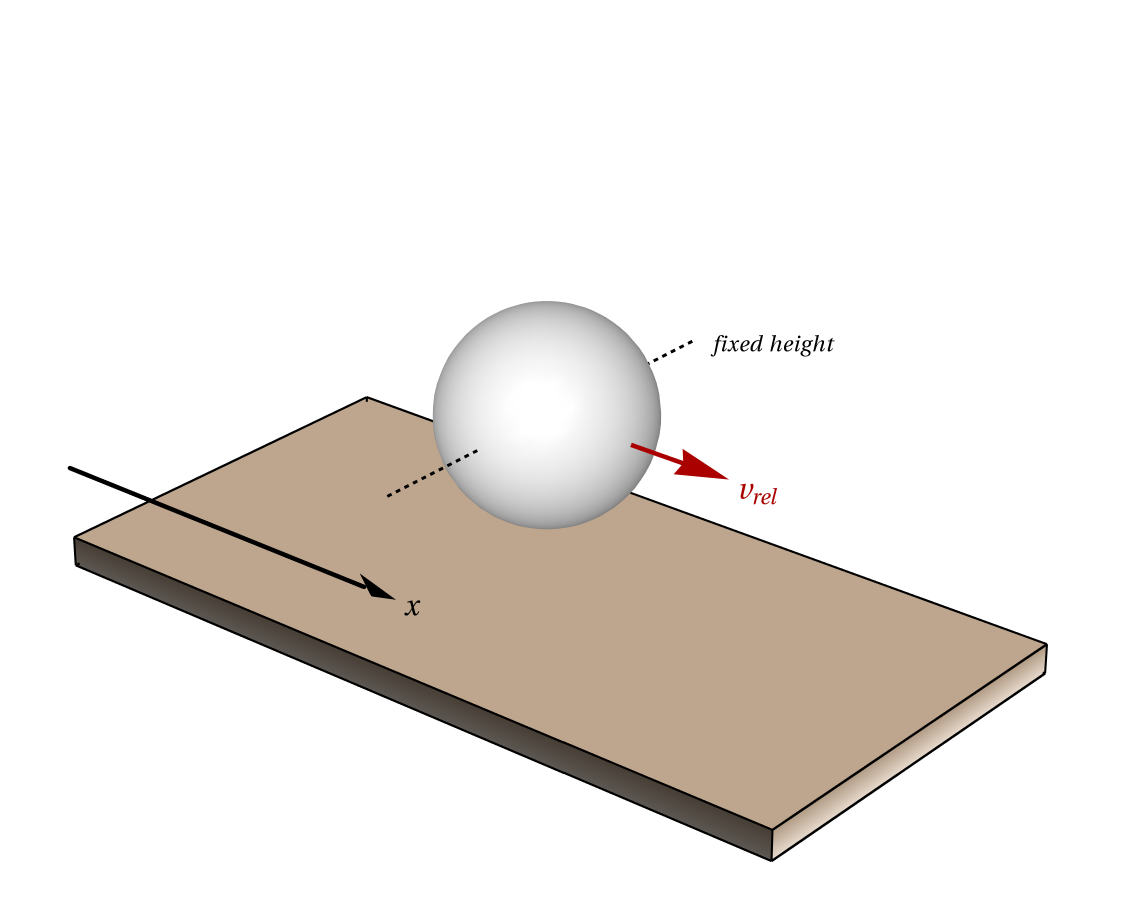}
		\put(10, 60){\textbf{(a)}}
	\end{overpic}\hfill
	\begin{overpic}[width=.57\linewidth]{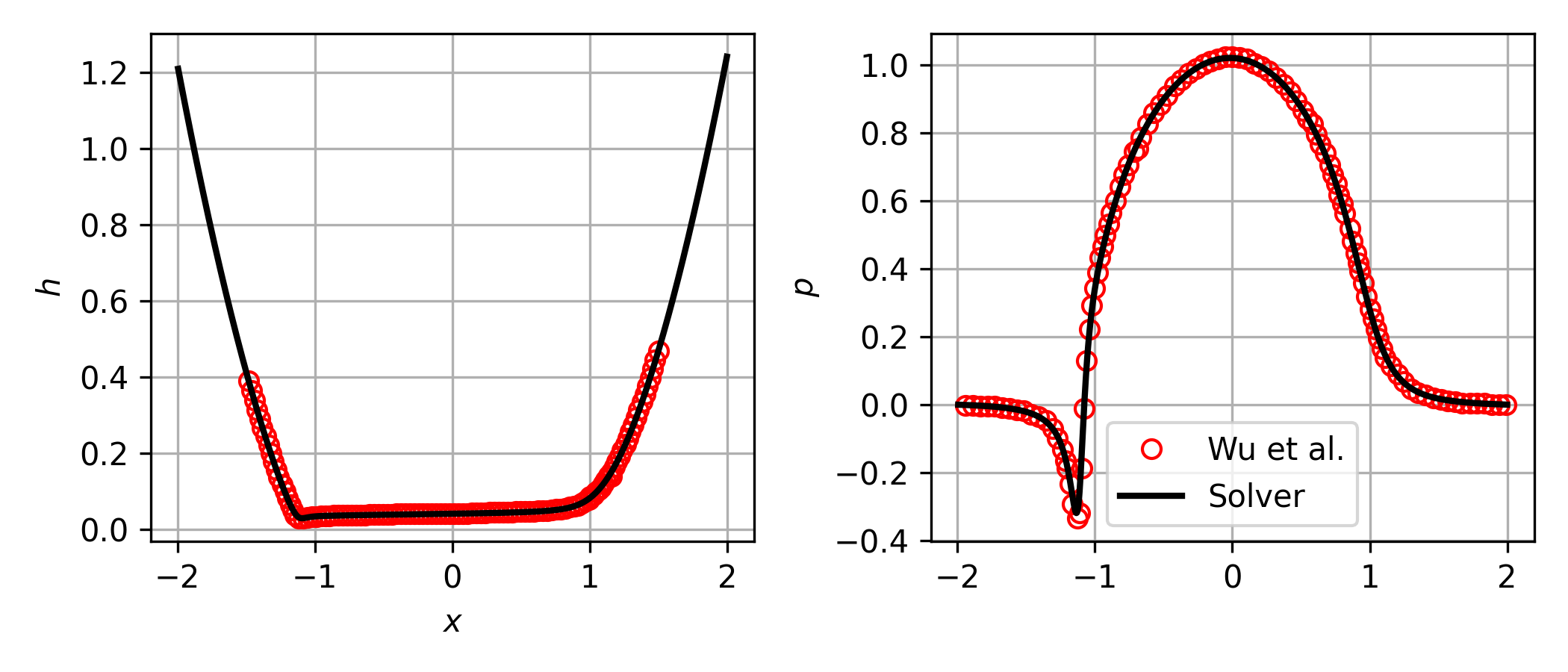}
		\put(25, 42){\textbf{(b)}}
		\put(76, 42){\textbf{(c)}}
	\end{overpic}
	\caption{
		\textbf{(a)}
		Scheme of a sphere sliding along the $x$ direction close to a flat substrate \citep{wu_solving_2023}.
		Validation of steady-state sliding of a sphere against a flat plane with a fixed gap.
		Both the \textbf{(b)} thickness and \textbf{(c)} pressure profiles match the solution from \cite{wu_solving_2023}, which in turn was also validated against the relaxation method \cite{wu_lubricated_2020}.
	}
	\label{fig:validation_sliding}
\end{figure}

We are particularly interested in the steady state solution, even though our
solver is capable of replicating the transient one. For this simulation, we set
the parameters to $\mathrm{St}= 2\beta_{Wu} / \pi^2 $, $\beta = - 1.0$ to match
the data from \citep{wu_solving_2023} ($\beta_{Wu} = 200$, $h_0 = -0.1$). We prescribe the vertical position and
allow the dynamics to reach a steady state, where the pressure and deformation
profiles are fully developed. \Cref{fig:validation_sliding} shows the excellent
agreement between our 3D solver (Cartesian coordinates) and theirs (written in
cylindrical coordinates).

\subsection{Leidenfrost}

Another interesting phenomenon to model is the elastic Leidenfrost effect: when
a solid, usually a hydrogel, is placed close to a heat source, its leading edge
can partially evaporate. The release of vapor then acts as a lubricant that
pushes the solid upwards and enables levitation over the hot substrate.

\begin{figure}
	\centering
	\begin{overpic}[trim={0 1cm 0 3cm},clip, width=0.25\linewidth]{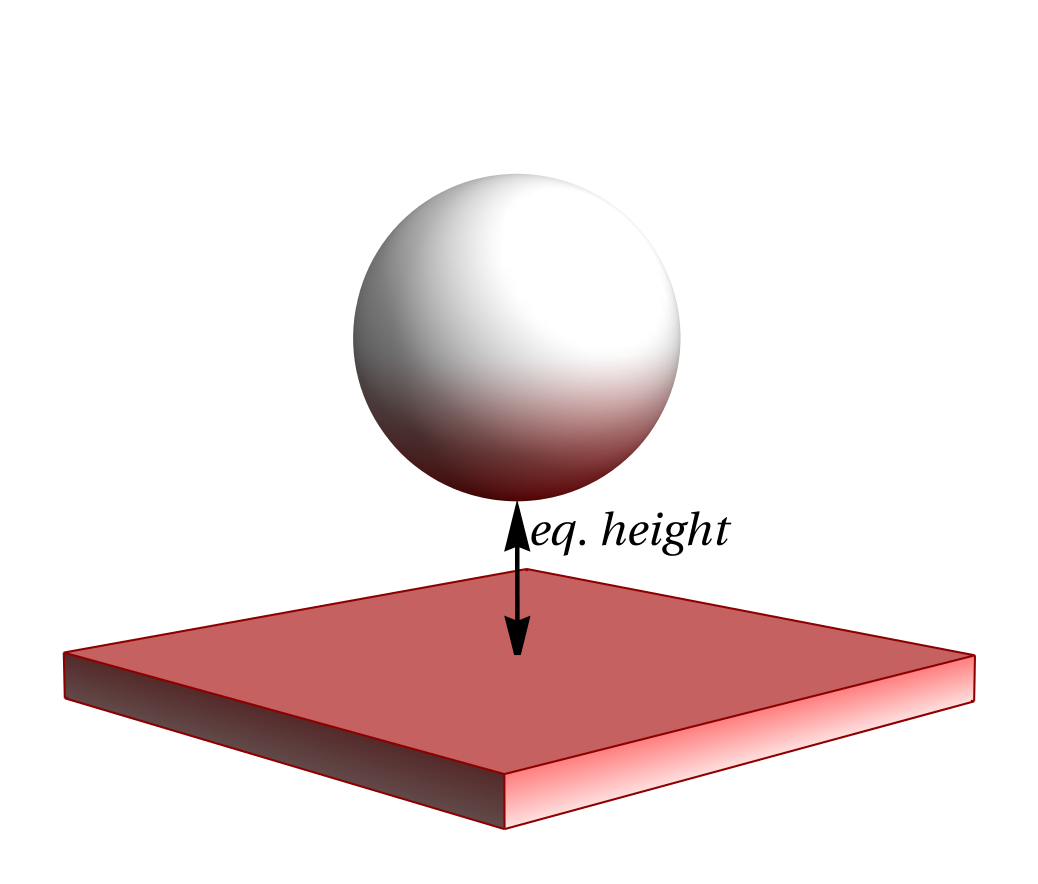}
		\put(0, 90){\textbf{(a)}}
	\end{overpic}
	\begin{overpic}[width=.73\linewidth]{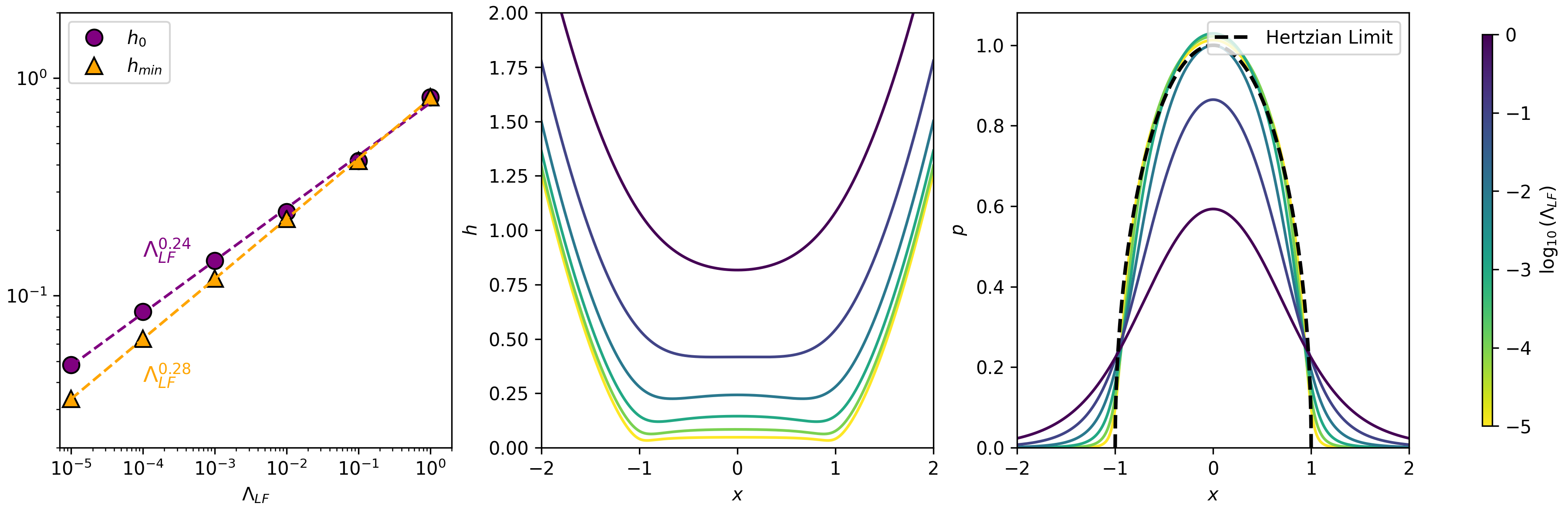}
		\put(15, 33){\textbf{(b)}}
		\put(45, 33){\textbf{(c)}}
		\put(75, 33){\textbf{(d)}}
	\end{overpic}
	\caption{
		Elastic Leidenfrost simulations at steady-state for several values of the elastic Leidenfrost number $\Lambda_{LF}$ from close to the rigid limit $\Lambda_{LF} \to 1$ to deep in the elastic limit $\Lambda_{LF} \to 0$.
		\textbf{(a)} Scheme of sphere (made of vaporizable solid material) hovering over a flat hot substrate at the equilibrium height \cite{coombs_leidenfrost_2026}, $h_0$.
		\textbf{(b)} Elastic Leidenfrost scaling of the central gap (purple) and the minimum gap (yellow) as a function of the elastic Leidenfrost number $\Lambda_{LF}$.
		For values of $\Lambda_{LF}$ approaching 1, towards the rigid limit, the two coincide, whereas as deformation becomes more relevant the two diverge.
		The best-fit power law recovers a scaling close to the one demonstrated by Binysh \textit{et al.}\cite{binysh_modeling_2023}.
		\textbf{(c)} Gap profile showing increased flattening and smaller gaps for softer bodies.
		\textbf{(d)}  Pressure profiles which approach the Hertzian limit, dark dashed line, for low values of $\Lambda_{LF}$.}
	\label{fig:leidenfrost_validation}
\end{figure}

Binysh et al.~\cite{binysh_modeling_2023} showed that there exist two limiting
regimes depending on the value of $\Lambda_{LF}$, recall
\Cref{eq:lubrication_dimensionless_unified} and
\Cref{tab:dimensionless_groups}: a Hertzian regime where the elastic
deformation is relevant, and a rigid regime where it is not. Here we are
chiefly interested in the former.
In \Cref{fig:leidenfrost_validation}b we show that our simulations, $\mathrm{St} = 1.0$, $F_{ext} = 2  \pi / 3$, recover the
scaling exponents proposed by \cite{binysh_modeling_2023}, the height of the
equilibrium film thickness as a function of the elastic modulus, within a few
percent (the authors proposed $h_0 \sim \Lambda_{LF}^{0.25}$, and $h_{min} \sim
	\Lambda_{LF}^{0.281}$, where the minimum occurs away from the axis of symmetry).

In \Cref{fig:leidenfrost_validation}c, d we show that our solver correctly
replicates the physics of the soft lubrication. As previously shown, when
$\Lambda_{LF} \to 0$ the solution approaches the dry Hertzian one, with the
exception of a narrow region near the contact edge, the ``neck'' where the
pressure is regularized.
\section{Computational performance}
\label{sec:computational_performance}

Having validated the solver, we evaluate its performance by conducting two
distinct benchmarks: one isolating the algorithmic efficiency of the
preconditioner, and another isolating raw hardware throughput and memory
requirements.

\subsection{Algorithmic efficiency}

The algorithmic benchmark measures the pressure solver with the two-lane split
\Cref{eq:pressure_split}.
Here the same operator and preconditioner are used for the two systems: one
lane carries the elastic deformation memory initialized as a Hertz-like
pressure bump, while the other lane carries the unit squeeze mode.
Both lanes are cold started and we implement a custom CG solver in JAX to track
the number of iterations before convergence, capped at 1000 for a tolerance of
$10^{-7}$. The physical regime is $\mathrm{St} = 100$, $F_{ext} = 2 \pi / 3$,
$M=\pi/2$ and $\Delta t = 0.005$, and each data point is averaged over 5
independent solves on a single NVIDIA B200 GPU.

Three gap profiles probe the two regimes separated by the crossover $h^{*}$:
(i) a smooth
paraboloid $h = 0.05 + 0.5(x^2 + y^2)$, fluid-dominated at every resolution;
(ii) a parabolic pocket ($h_{\min}=10^{-4}$, edge gap $10^{-3}$, radius $L/5$)
whose central contact lies below $h^{*}$ at every tested resolution; and (iii)
the same pocket carrying fractal roughness (with root mean square amplitude $10^{-4}$).

\begin{figure*}
	\centering
	\begin{overpic}[width=\linewidth]{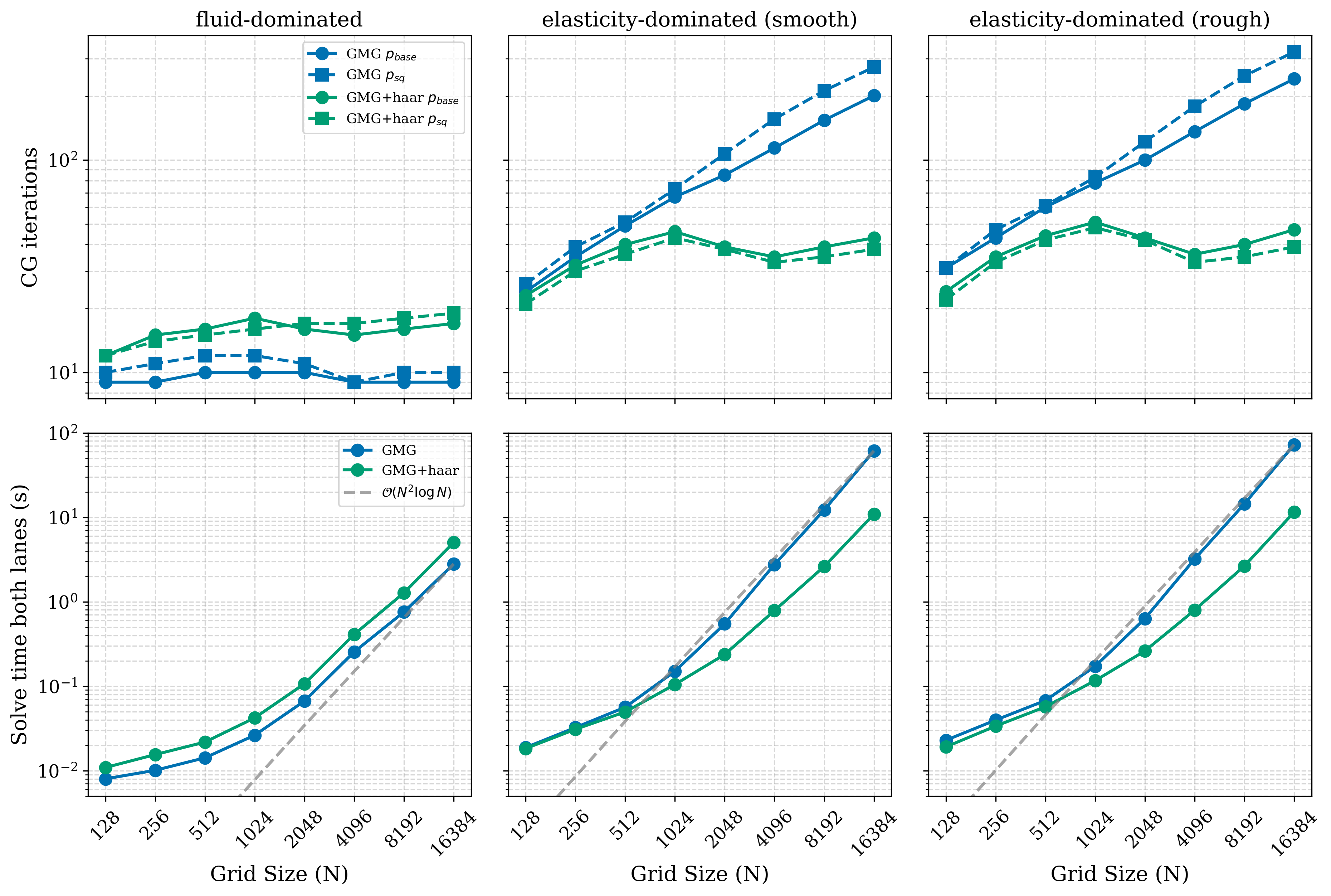}
		\put(10, 60){\textbf{(a.1)}}
		\put(10, 30){\textbf{(a.2)}}
		\put(43, 60){\textbf{(b.1)}}
		\put(43, 30){\textbf{(b.2)}}
		\put(73, 60){\textbf{(c.1)}}
		\put(73, 30){\textbf{(c.2)}}
	\end{overpic}
	\caption{Preconditioner scaling across physical regimes.
		Top: per-lane CG iterations (circles: elastic-memory lane $p_{base}$; squares: squeezing lane $p_{sq}$);
		bottom: wall-clock time of both lanes, for the $K_{00}$-diagonal GMG (blue) and the Haar detail-split GMG (green) on the fluid-dominated (left), elasticity-dominated smooth (center) and rough (right) states.
		Each data point is averaged over 5 independent solves and shown in log-log scale.
		The unpreconditioned baseline fails to converge at every size and is omitted.
		The dashed line is the $\mathcal{O}(N^2\log N)$ reference.}
	\label{fig:gmg_scaling}
\end{figure*}
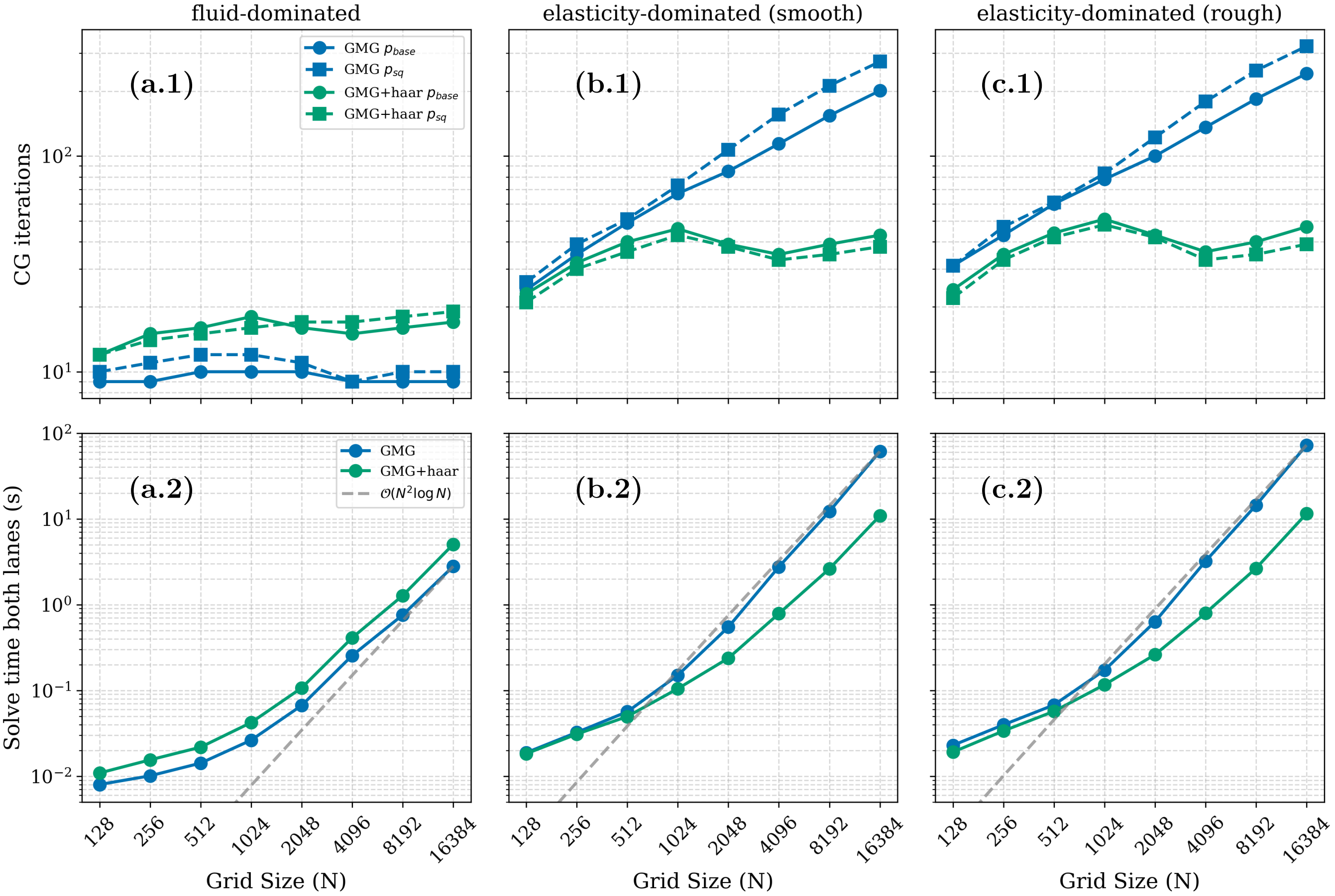

The unpreconditioned solver fails to converge at every resolution even on the
coarsest tested mesh ($N=128$). Conversely, with preconditioning the
performance depends on the regime. The V-cycle preconditioned with $K_{00}$
diagonal keeps the iterations grid independent in the fluid regime (9-11
iterations per lane from N=128 up to N=16384), see \Cref{fig:gmg_scaling}a.1.
However, it inflates by an order of magnitude in the elastic regime, \Cref{fig:gmg_scaling}b.1-c.1
(from 26 to 274 iterations for the smooth case and from 31 to 323 iterations
for the rough one). Here, the Haar detail split V-cycle performs much better
since it can better isolate the local from the far-field contribution. It keeps
iterations per lane below 47 in both the smooth and rough regime, cutting the
two-lane solve time there from 61.0\,s to 10.9\,s and from 72.3\,s to 11.5\,s
respectively. Its iteration count in the fluid regime is flat, but generally
higher than the pure GMG preconditioner.

While the number of levels is not constant for the different resolutions,
recall \Cref{eq:coarse_cap} for how the exact coarse solve changes depending on
the problem size, our solver strikes a good balance between algorithmic purity
and hardware utilization.

\subsection{Hardware efficiency: compute}

The second benchmark evaluates pure hardware execution efficiency, comparing
GPU acceleration (on both NVIDIA H100 and B200) against up to two Intel(R)
Xeon(R) Platinum 8360Y CPUs with 36 cores each (72 in total). To isolate memory
bandwidth and floating-point throughput from the complexities of EHL
convergence, this test employs a simple uniform fluid gap ($h_{0} = 0.1$). We
force the solver to execute exactly 50 iterations without diverging or
triggering early exit criteria. The exact parameters used to ensure a
consistent computational load across all grid sizes are summarized in Table
\ref{tab:hardware_bench}.
\begin{table}[htbp]
	\centering
	\caption{Hardware benchmark configuration.}
	\label{tab:hardware_bench}
	\begin{tabular}{ccccccc}
		\hline
		$L$   & $h_0$ & $\Delta t$        & $\mathrm{St}$ & $\mathrm{max}_{\mathrm{iter}}$ & $\mathrm{tol}$ & Runs \\ \hline
		$4.0$ & $0.1$ & $5\times 10^{-4}$ & $10^{3}$      & $50$                           & $10^{-32}$     & $5$  \\ \hline
	\end{tabular}
\end{table}

\begin{figure}[htbp]
	\centering
	\begin{overpic}[width=.8\linewidth]{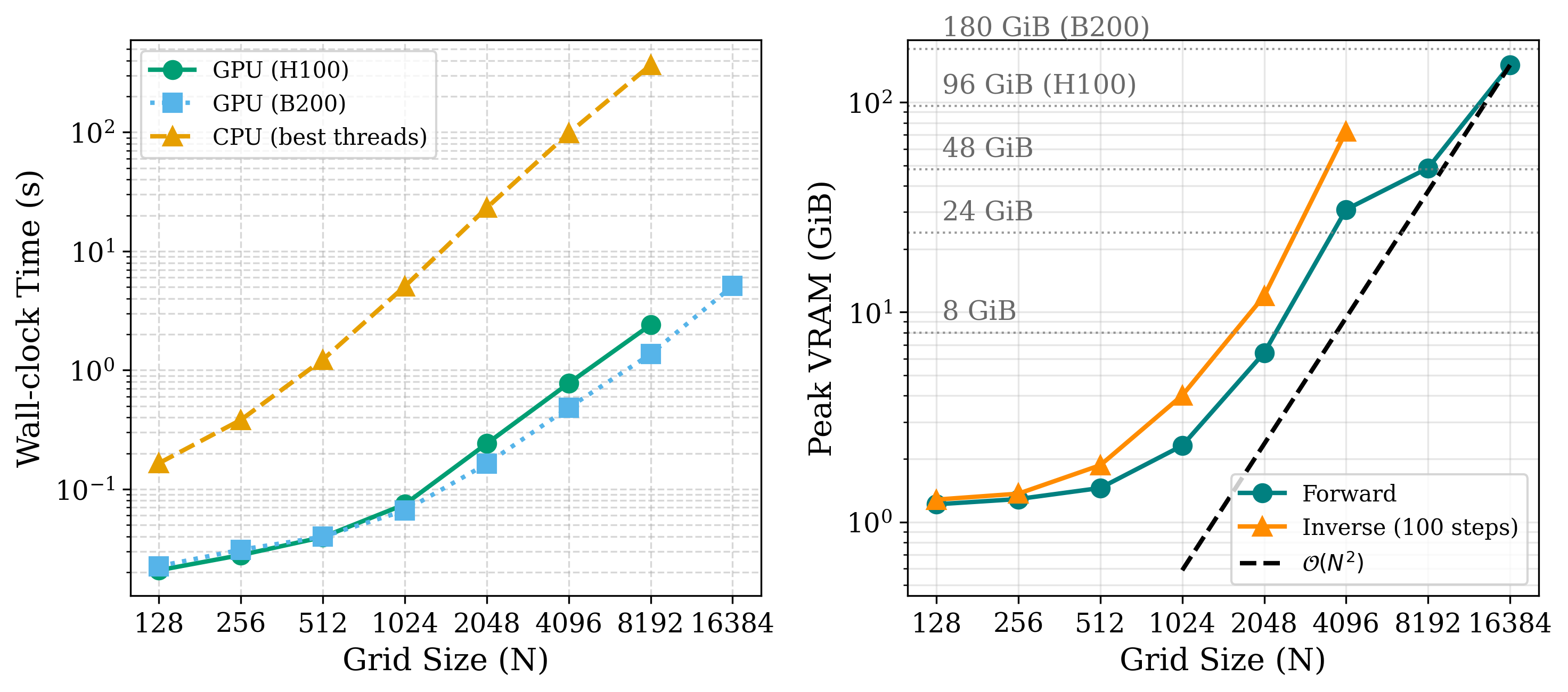}
		\put(0, 40){\textbf{(a)}}
		\put(51, 40){\textbf{(b)}}
	\end{overpic}
	\caption{
		{\textbf{(a)}} Computational comparison of the solver between a high-end CPU 72-core node (Intel(R) Xeon(R) Platinum 8360Y), a single GPU (NVIDIA H100) and a single GPU (NVIDIA B200).
		The same native JAX code is compiled for all three platforms.
		For the CPU case only the best time achieved with a certain number of cores $\leq 72$ is shown.
		The GPU performs significantly better (x100-x400) than the CPU with the same code, although some CPU optimizations could be attempted in the future.
		For large grid sizes ($N>2048$) the B200 is more than 1.5-times as fast as the H100.
			{\textbf{(b)}} Peak GPU memory allocation (GiB) as a function of 1D grid resolution ($N$).
		The scaling transitions from a constant XLA/CUDA overhead regime at low resolutions to $\mathcal{O}(N^2)$ spatial array regime for $N \ge 1024$.
		The coarse direct solve size increases $32 \to 64$ at $N=2048$ and $64 \to 128$ at $N=4096$.
	}
	\label{fig:hardware_scaling}
\end{figure}

\Cref{fig:hardware_scaling}a highlights the hardware disparity.
While the JAX XLA compiler parallelizes operations across CPU cores, its multithreading efficiency scales poorly here.
Both the FFT-based elastic deformation and the parallel Jacobi-GMG iterations are heavily memory-bound, meaning execution speed is bottlenecked by RAM bandwidth rather than raw compute.
Testing CPU allocation up to 72 threads on a single node confirms that adding processing cores yields diminishing returns.
Even in a hypothetical scenario where the CPU workload scaled perfectly across all 72 cores, the maximum throughput would still fall short of the GPU at high resolutions.
Both platforms asymptotically approach $\mathcal{O}(N^2 \log N)$ scaling, but the GPU's superior memory bandwidth allows it to execute the $N=4096$ grid over 200 times faster than the best-performing tested CPU configuration.
Because this solver was architected specifically for GPU parallelism, and JAX's CPU backend is less optimized than dedicated C++/Fortran libraries, a specialized CPU implementation would likely narrow this gap.
Nevertheless, the memory-bound nature of large-scale FFTs inherently favors GPU architectures.

\subsection{Hardware efficiency: memory}

Additionally, we evaluated the peak VRAM allocation across a 100-step execution
of the full solver. In the forward-mode, memory is largely independent of the
number of chunks used. \Cref{fig:hardware_scaling}b compares a forward
simulation against a reverse-mode automatic differentiation one. At low
resolutions, memory is dominated by a fixed baseline overhead from the CUDA
context and XLA graph compilation. For large grid sizes ($N \ge 1024$), the
memory footprint is close to the $\mathcal{O}(N^2)$ scaling dictated by the 2D
spatial arrays. A grid of $N=4096$ ($16.8 \times 10^6$ degrees of freedom)
requires 31.6 GiB of VRAM. The maximum tested resolution on the H100, $N=8192$,
peaks at 49.8 GiB, while on the B200, $N=16384$, reaches 154.3 GiB.

Regarding the backward pass, our double-checkpointing routine, both at the
chunk level and at the timestep one, makes it so that the memory scales roughly
as $\mathcal{O}((N_{\mathrm{chunk}} + N_{\mathrm{tot}}/N_{\mathrm{chunk}})
	\cdot N^2)$, excluding the baseline memory cost of the XLA context.

This gives us the approximate optimal chunk size for the smallest memory
footprint as $\sqrt{N_{\mathrm{tot}}}$, with the memory cost increasing
sublinearly with the total simulation time. In \Cref{fig:hardware_scaling}b we
report data for $N_{\mathrm{tot}} = 100$ with the optimal chunk size
$N_{\mathrm{chunk}} = 10$. Depending on the physical duration of the
simulation, the maximum computable grid size can be estimated. In general, one
could use the backpropagation through time to find a coarse solution and then
verify it on a finer grid with the forward pass only.

\section{Computational Showcases}
\label{sec:novel_shape}

\subsection{Forward modelling of non-axisymmetric and rough contacts}
\label{sec:novel_forward}

The advantage of our numerical model is that it can handle diverse scenarios,
as shown in \Cref{sec:physical_validation}, but more importantly nearly
arbitrary shaped interfaces, with no constraints on symmetry.

In this section we will present three examples: one asymmetric Leidenfrost
levitation and both a normal and an oblique impact of a rough body. The
parameters used are shown in \Cref{tab:forward_params}.

\begin{figure}
    \centering
    \begin{overpic}[
            trim={0.8cm 2.5cm 1.2cm 1.5cm}, clip,
            width=0.22\linewidth
        ]{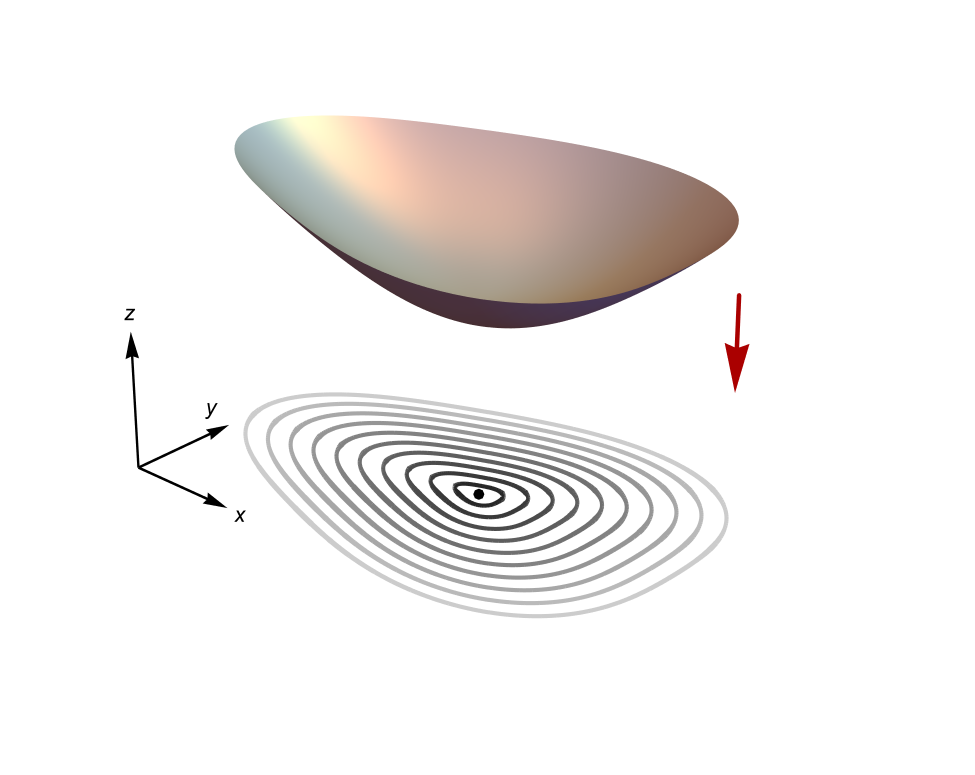}
        \put(2, 92){\textbf{(a1)}}
    \end{overpic}%
    \hfill%
    \begin{overpic}[width=0.76\linewidth]{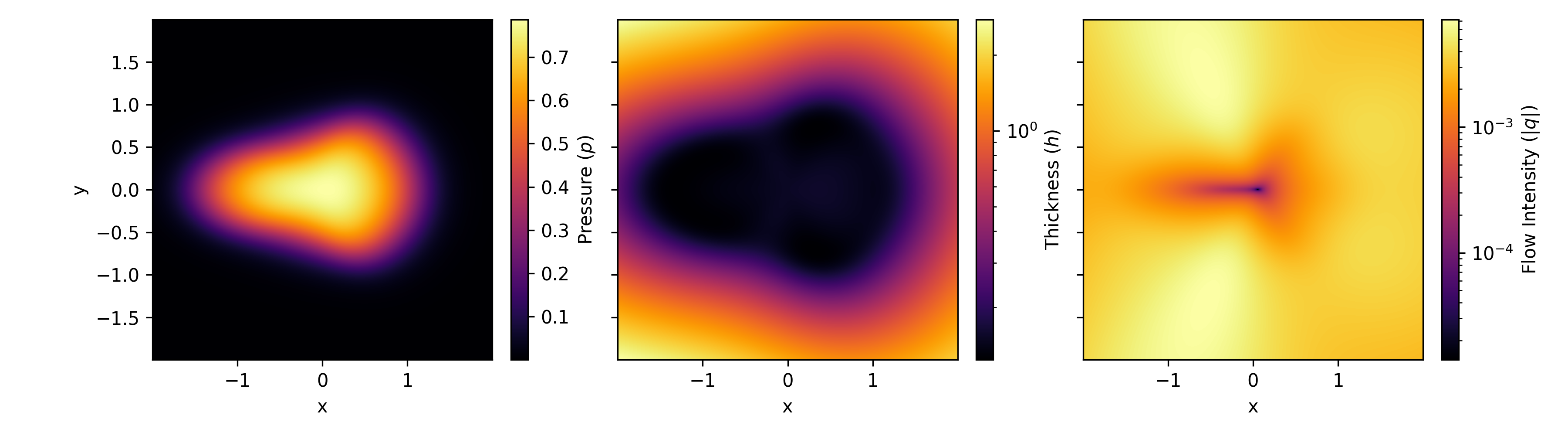}
        \put(4,  28){\textbf{(a2)}}
        \put(37, 28){\textbf{(a3)}}
        \put(70, 28){\textbf{(a4)}}
    \end{overpic}

    \vspace{0.3cm} 

    \begin{overpic}[
            trim={0.8cm 2.5cm 1.2cm 1.5cm}, clip,
            width=0.22\linewidth
        ]{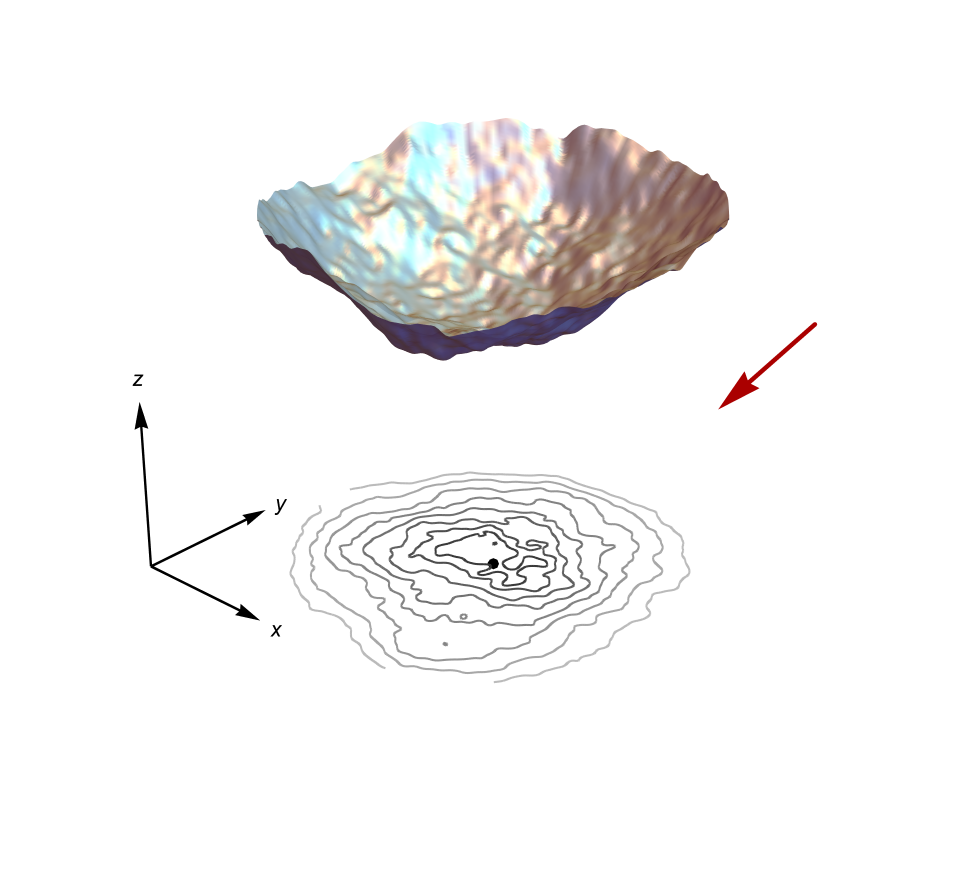}
        \put(2, 92){\textbf{(b1)}}
    \end{overpic}%
    \hfill%
    \begin{overpic}[width=0.76\linewidth]{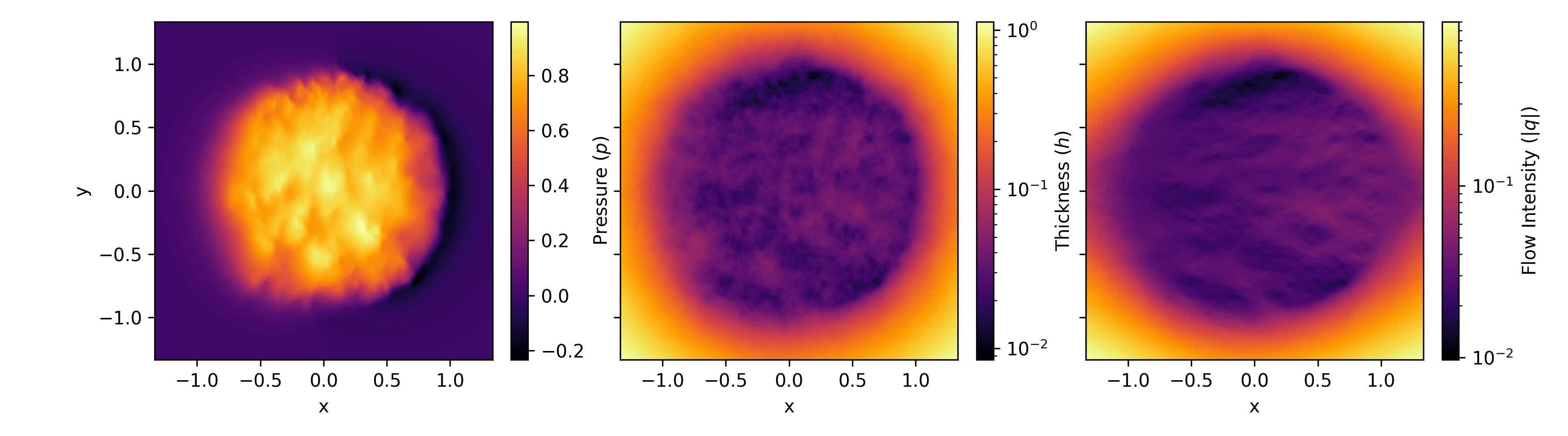}
        \put(4,  28){\textbf{(b2)}}
        \put(37, 28){\textbf{(b3)}}
        \put(70, 28){\textbf{(b4)}}
    \end{overpic}

    \caption{
        \textbf{(a)} Leidenfrost levitation of an asymmetric elastic body (3-lobed ellipsoid).
        \textbf{(a1)} 3D rendering and projected level sets of the surface described by \Cref{eq:lobe}.
        \textbf{(a2--a4)} Pressure, thickness, and flow intensity heatmaps close to the ``contact'' area.
        The shape anisotropy leads to a net force in the positive $x$ direction on the hovering body, with net flow in $-x$.
        \textbf{(b)} Oblique impact of a rough paraboloid.
        \textbf{(b1)} 3D rendering and projected level sets.
        \textbf{(b2--b4)} Pressure, thickness, and flow intensity heatmaps close to the ``contact'' area.
        The roughness significantly alters the pressure profile which presents peaks in correspondence to asperity peaks.
        The velocity in the $-x$ direction causes pressure to drop in the outlet of the contact zone.
        The flow is constricted through the troughs of the rough surface.
    }
    \label{fig:novel_forwards}
\end{figure}
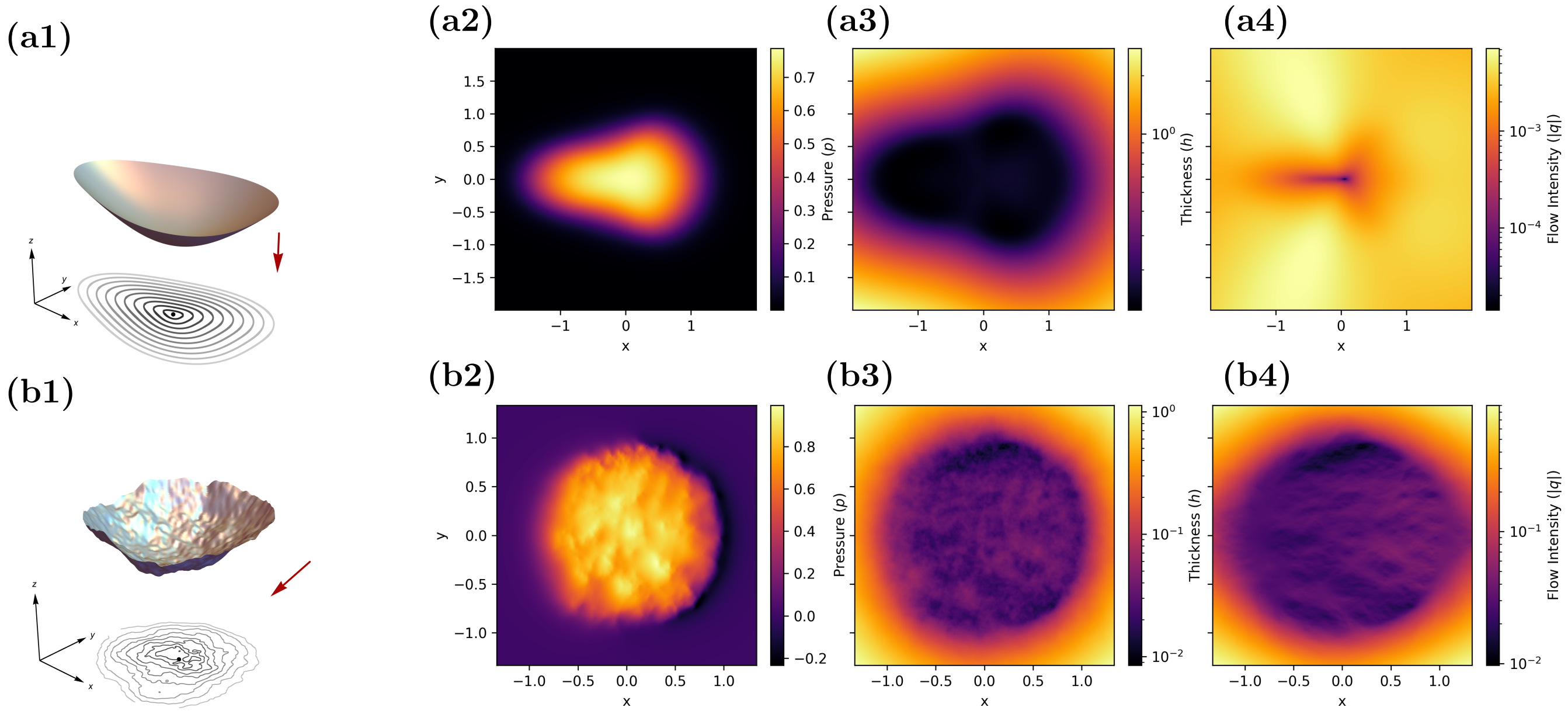

For the Leidenfrost simulation we are in the elastic regime $\Lambda_{LF}=
    10^{-3}$ and a lobed shape surface is used, mathematically defined as:
\begin{equation}
    f_{lobe}(r, \theta) = 0.5  \{r [1.0 + 0.1\cos(3\theta)]\}^2  \, ,
    \label{eq:lobe}
\end{equation}
where $r= \sqrt{(x/\alpha)^2 + y^2}$, is a scaled radial coordinate with stretch factor $\alpha=1.5$, and $\theta = \operatorname{atan2}(y, x/\alpha)$ is the standard polar angle, see \Cref{fig:novel_forwards}a1.

The steady state results are shown in \Cref{fig:novel_forwards}a2-a4. In this
simulation the motion of the interface along the $x$ and $y$ direction is
forbidden. The asymmetry of the body leads to a steady state tangential force
(measured $F_x \approx 0.007$) in the $x$ direction ($F_y = 0$ due to symmetry
across the $xz$ plane). This proves the potential to study self sustained
locomotion of heated soft hydrogel, much like the locomotion of liquid drops
due to the Leidenfrost effect \cite{zhang_capillary_2026}.

For the other two examples we model roughness as self-affine over a certain
range of lengthscales, with standard white noise in Fourier space, and
root-mean-square amplitude, $A_{rms}$, normalized by $\delta$, see
\Cref{app:roughness} for more details.

For the oblique impact, the snapshot at maximum indentation depth is shown in
\Cref{fig:novel_forwards}b. Compared to the smooth case (not shown), the
pressure has irregular peaks. There is a significant portion of the ``contact''
area, where the gap thickness is small and, consequently, the flow intensity
too. Both the deformed surface and the flow are highly asymmetric, resulting in
a 1\% reduction of the coefficient of normal restitution (COR), compared to the
smooth case.

\begin{table*}[htpb]
    \centering
    \caption{Simulation parameters for the forward computational showcases: the load-controlled 3-lobed elastic Leidenfrost levitation and the inertial rough oblique and normal impact.}
    \label{tab:forward_params}
    \begin{tabular}{llccc}
        \toprule
        \textbf{Parameter}              & \textbf{Symbol} & \textbf{Leidenfrost} & \textbf{Oblique Impact} & \textbf{Normal Impact} \\
        \midrule
        \textit{Physics \& Integration} &                 &                      &                                                  \\
        Stokes Number                   & $St$            & $1.0$                & $100.0$                 & $1000.0$               \\
        Time Step                       & $\Delta t$      & $0.02$               & $0.001$                 & $0.001$                \\
        Dimensionless Mass              & $M$             & --                   & $\pi/2$                 & $\pi/2$                \\
        Target Load                     & $F_{ext}$       & $2.094$              & --                      & --                     \\
        Kinematic Sliding Ratio         & $\beta$         & --                   & $1.0$                   & --                     \\
        Elastic Leidenfrost Num.        & $\Lambda_{LF}$  & $0.001$              & --                      & --                     \\
        \midrule
        \textit{Domain \& Solver}       &                 &                      &                                                  \\
        Domain Size                     & $L$             & $6.0$                & $4.0$                   & $4.0$                  \\
        Grid Resolution                 & $N$             & $1024$               & $2048$                  & $16384$                \\
        Krylov Tolerance                & $tol$           & $10^{-7}$            & $10^{-7}$               & $10^{-7}$              \\
        \midrule
        \textit{Geometry}               &                 &                      &                                                  \\
        Aspect Ratio                    & $\alpha$        & $1.5$                & $1.0$                   & $1.0$                  \\
        RMS Roughness Amplitude         & $A_{rms}$       & --                   & $0.02$                  & $0.01$                 \\
        Shape exponent                  & $n$             & $2.0$                & $2.0$                   & $4.0$                  \\
        \bottomrule
    \end{tabular}
\end{table*}

\begin{figure}
    \centering
    \begin{overpic}[
            trim={1.0cm 2.5cm 2.3cm 1.5cm}, clip,
            width=0.24\linewidth
        ]{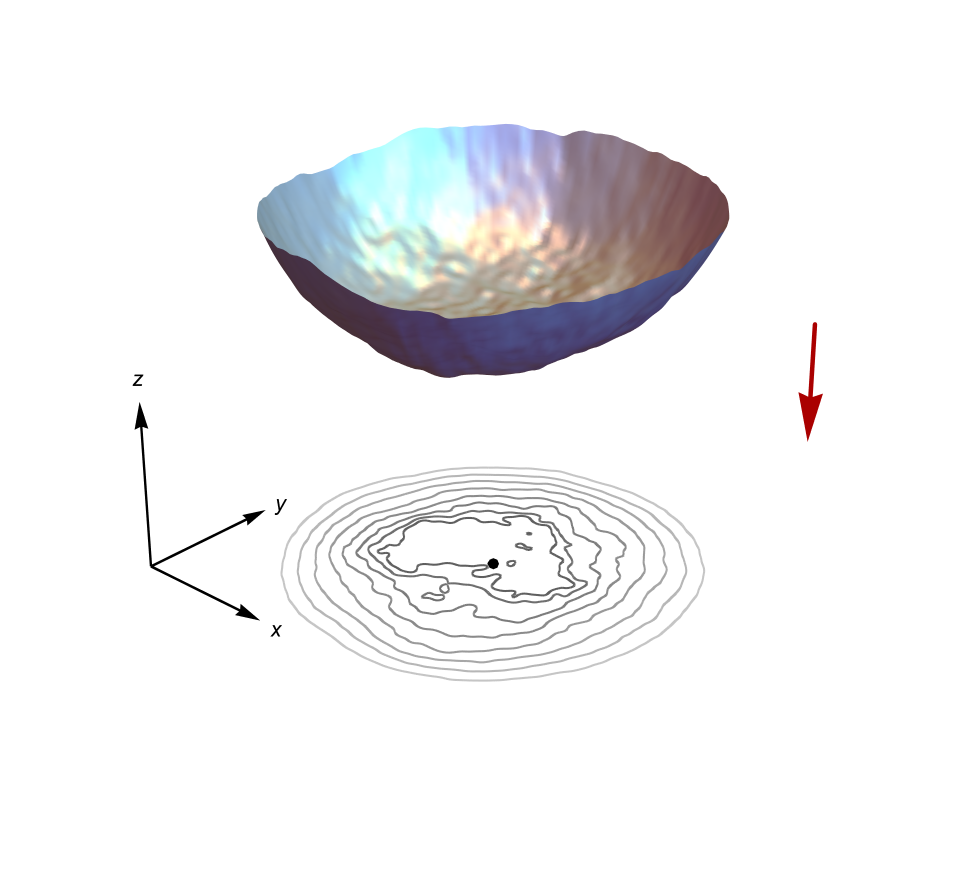}
        \put(2, 70){\textbf{(a)}}
    \end{overpic}%
    \hfill%
    \begin{overpic}[width=0.75\linewidth]{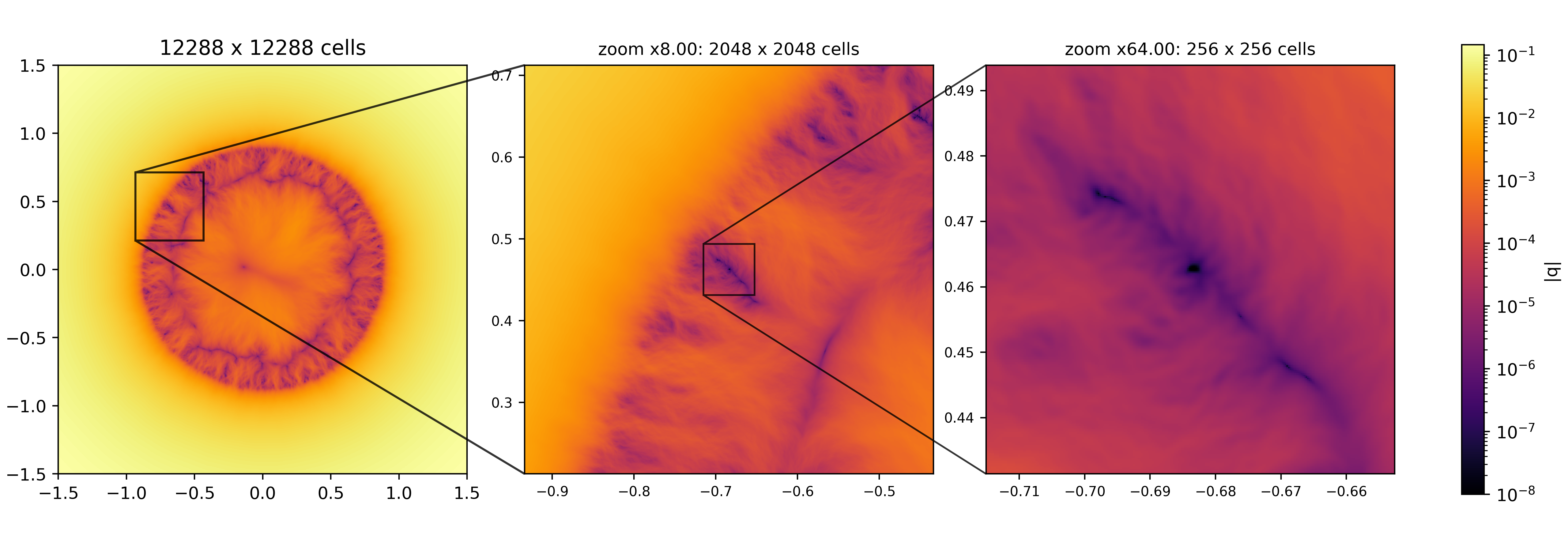}
        \put(3,  33){\textbf{(b1)}}
        \put(33, 33){\textbf{(b2)}}
        \put(64, 33){\textbf{(b3)}}
    \end{overpic}
    \caption{High resolution ($N=16384$) normal impact of a blunt ($n=4$) rough body ($A_{rms}=0.01$) at $\mathrm{St}=10^3$.
        \textbf{(a)} 3D rendering and projected level sets.
        \textbf{(b1--b3)} Flow intensity heatmap at maximum indentation before rebound, progressively zoomed in close to the ``contact'' edge.
        In \textbf{(b1)} only the central $[-1.5, 1.5]^2$ crop of the $L=4$ domain is shown.}
    \label{fig:high_resolution_rough}
\end{figure}

For the normal impact, we push our solver to its resolution limit, $N=16384$
($2.68 \times 10^{8}$ degrees of freedom). The $4,800$-step simulation ran in
$10\text{h }3\text{min}$ ($\approx 7.5\text{ s/step}$) on a single NVIDIA B200
GPU, averaging $\approx 25$ CG iterations per lane and peaking at $66$ during
rebound. The blunt shape is expected to trap a large pocket of fluid in the
middle \cite{garcia-suarez_matter_2026}, with the pressure maximum expected to
be slightly inside $a$. \Cref{fig:high_resolution_rough} shows
how roughness completely breaks the symmetry and gives rise to a complex flow
pattern, with narrow channels and troughs.

\subsection{Gradient-based inverse design}
\label{sec:novel_inverse}

Leveraging the differentiable programming framework outlined in \Cref{sec:ad},
we can extract gradients for any simulation output with respect to the input
parameters.
For the gradient-based inverse design we start from a generic shape
parametrization and impose that every design variable remains within admissible
bounds. This is achieved by optimizing in the unbounded latent variables
$\varphi_i$ then mapped to the admissible range through a sigmoid $\vartheta_i
    = \vartheta_{i, \mathrm{min}} + (\vartheta_{i, \mathrm{max}} - \vartheta_{i,
        \mathrm{min}}) \cdot \operatorname{sig}(\varphi_i)$. We employ NAdam as the
optimization algorithm, starting with a learning rate of $0.1$, which is held
constant for the first 30 steps and then exponentially decaying down to 1\% of
its initial value after 50 additional steps.

To showcase this capability, we provide two examples, where we set $L=4$,
$N=512$.

\subsubsection{Leading edge for maximum restitution}

We optimized the leading edge geometry of a spherical solid impacting a surface
at $\mathrm{St}=100$, so that its restitution coefficient ($|V(T) / V(0)|$) is
maximized.
We parametrize the surface with three parameters, as
\begin{equation}
    f(x, y) = \frac{x^2 + y^2}{2} + A \exp{\left( - \frac{(\sqrt{x^2  + y^2} - r_d)^2}{\ell^2} \right)}  \,   ,
\end{equation}
where $A$ dictates the amplitude or peak of the Gaussian perturbation, $r_d$ its radial location, and $\ell$ its spreading extent.
\begin{figure}[tbp]
    \centering
    \begin{overpic}[trim={0 0.5cm 0 3cm},clip, width=0.36\linewidth]{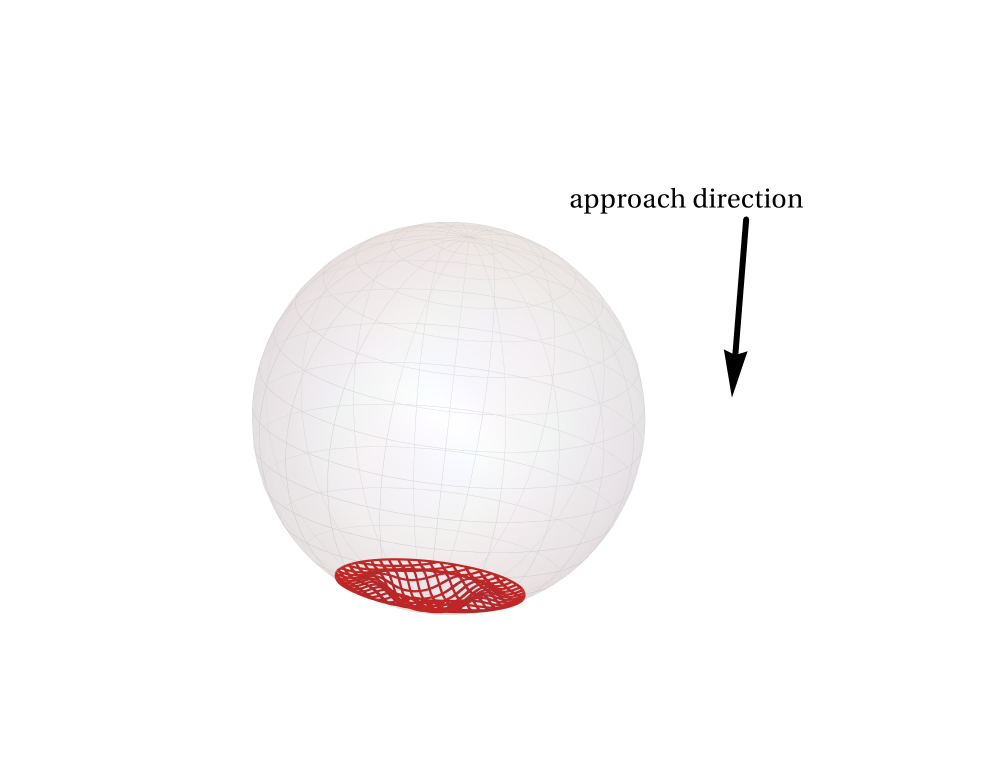}
        \put(20, 55){\textbf{(a)}}
    \end{overpic}
    \begin{overpic}[width=.62\linewidth]{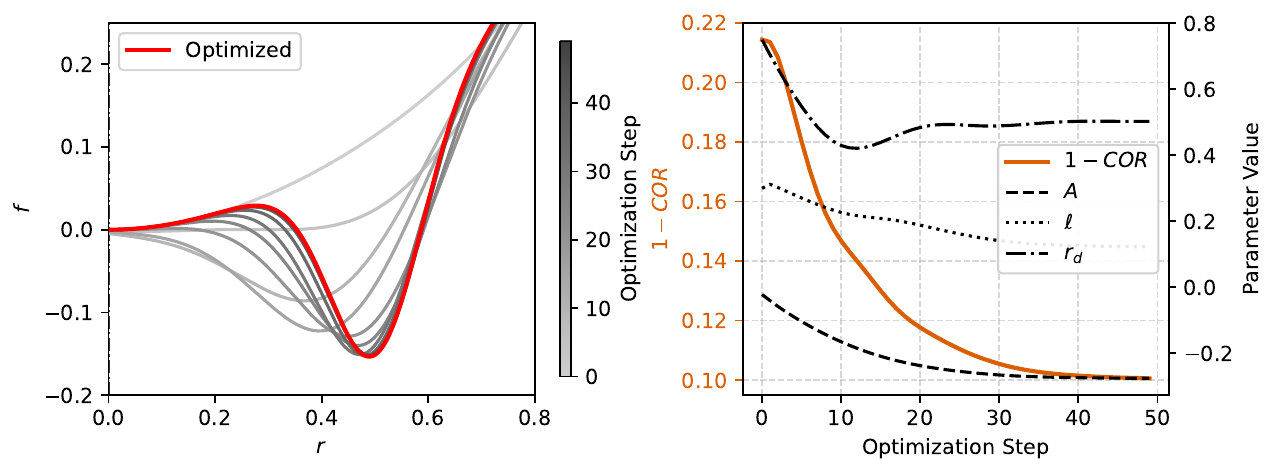}
        \put(23, 38){\textbf{(b)}}
        \put(73, 38){\textbf{(c)}}
    \end{overpic}
    \caption{
        \textbf{(a)} Optimization of sphere leading edge to maximize restitution coefficient.
        \textbf{(b)} Visualization of shape change during the optimization steps, as guided by their gradients.
        \textbf{(c)} Objective function (orange) and optimization parameters (black) over the optimization steps.
        The objective smoothly decays, while the parameters slowly stabilize.}
    \label{fig:impact_training}
\end{figure}
The optimizer was run for 50 steps, taking $5\text{h }53\text{min}$ on an H100.
Details about the simulation parameters and the optimization process are provided in \Cref{tab:inverse_design}.
As shown in \Cref{fig:impact_training}, the optimization algorithm deepens the cavity ($A$ decreases from $-0.022$ to $-0.28$), narrows its width ($\ell$ drops from $0.300$ to $0.12$), and shifts it radially inward ($r_d$ moves from $0.75$ to $0.50$).
This concentrated, deep inner ring traps a thicker pressurized fluid cushion during the squeeze-film phase, enhancing the elastohydrodynamic rebound effect.
A higher resolution, $N=2048$ forward-only run with half the time step, confirms the restitution coefficient is within $0.5\%$ of the one computed during optimization. 
The optimized shape successfully drives the restitution coefficient up from $0.785$ to $0.899$, reducing the energy dissipation due to fluid viscosity by 50.1\%.
\begin{table}[t]
    \centering
    \setlength{\tabcolsep}{3pt}
    \caption{Inverse-design setups for the impact restitution coefficient maximization
        and steady-sliding friction reduction examples. $n_d$ is
        the number of design variables and $N_{\mathrm{st}}$ the number of
        optimizer iterations.
        The runtime is measured on a single NVIDIA H100 GPU excluding compilation and for all the $N_{\mathrm{st}}$ combined.}
    \label{tab:inverse_design}
    \begin{tabular}{@{}lcccccccccc@{}}
        \toprule
        Case    & $St$  & $\Delta t$ & $M$ & $F_{\mathrm{ext}}$ & $\beta$ & $N_{\mathrm{ini}}$ & $N_{\mathrm{tot}}$ & $n_d$ & $N_{\mathrm{st}}$ & Runtime                \\
        \midrule
        Impact  & $100$ & $10^{-3}$  & $1$ & --                & --     & $100$              & $5000$             & $3$   & $50$              & $5\text{h }53\text{m}$ \\
        Sliding & $1$   & $10^{-2}$  & --   & $2.09$             & $1$     & $10$               & $1500$             & $12$  & $60$              & $1\text{h }34\text{m}$ \\
        \bottomrule
    \end{tabular}
\end{table}

\subsubsection{Slider shape morphing}

While the previous example only optimizes for a few parameters, JEHLS also
allows high-dimensional shape optimization, via discrete adjoint sensitivities
and vector-Jacobian products (\Cref{sec:ad}). Starting from a paraboloid
sliding at a constant normal load, $F_{ext} = 2 \pi / 3$, and tangential
velocity, $\beta = 1.0$, we superimpose a perturbation $\Delta f(x,y)$
parametrized with 12 $y$-symmetric Zernike polynomials
\cite{zernike_beugungstheorie_1934} supported on a disk of dimensionless radius
$R_z=1.25$:
\begin{equation}
    \Delta f(x,y) = A_{\max}\tanh\!\left(\frac{W(\rho)}{A_{\max}} \sum_{k=1}^{12} c_k Z_k(u,v)\right),
    \label{eq:zernike_pattern}
\end{equation}
where $(u,v) = (x,y)/R_z$ are normalized coordinates, $\rho = \sqrt{u^2+v^2}$, $c_k \in [-0.3, 0.3]$ are the 12 tunable mode amplitudes, and $A_{\max} = 0.10$ enforces a smooth amplitude bound, $|\Delta f| < A_{\max}$, in conjunction with the hyperbolic tangent scaling.
The radial window $W(\rho) = (1-\rho^2)^3$ for $\rho < 1$ (and zero otherwise) ensures $C^2$ continuity across $\rho=1$.
Full mode definitions are provided in \Cref{app:zernike}.
\Cref{tab:inverse_design} contains additional simulation details.
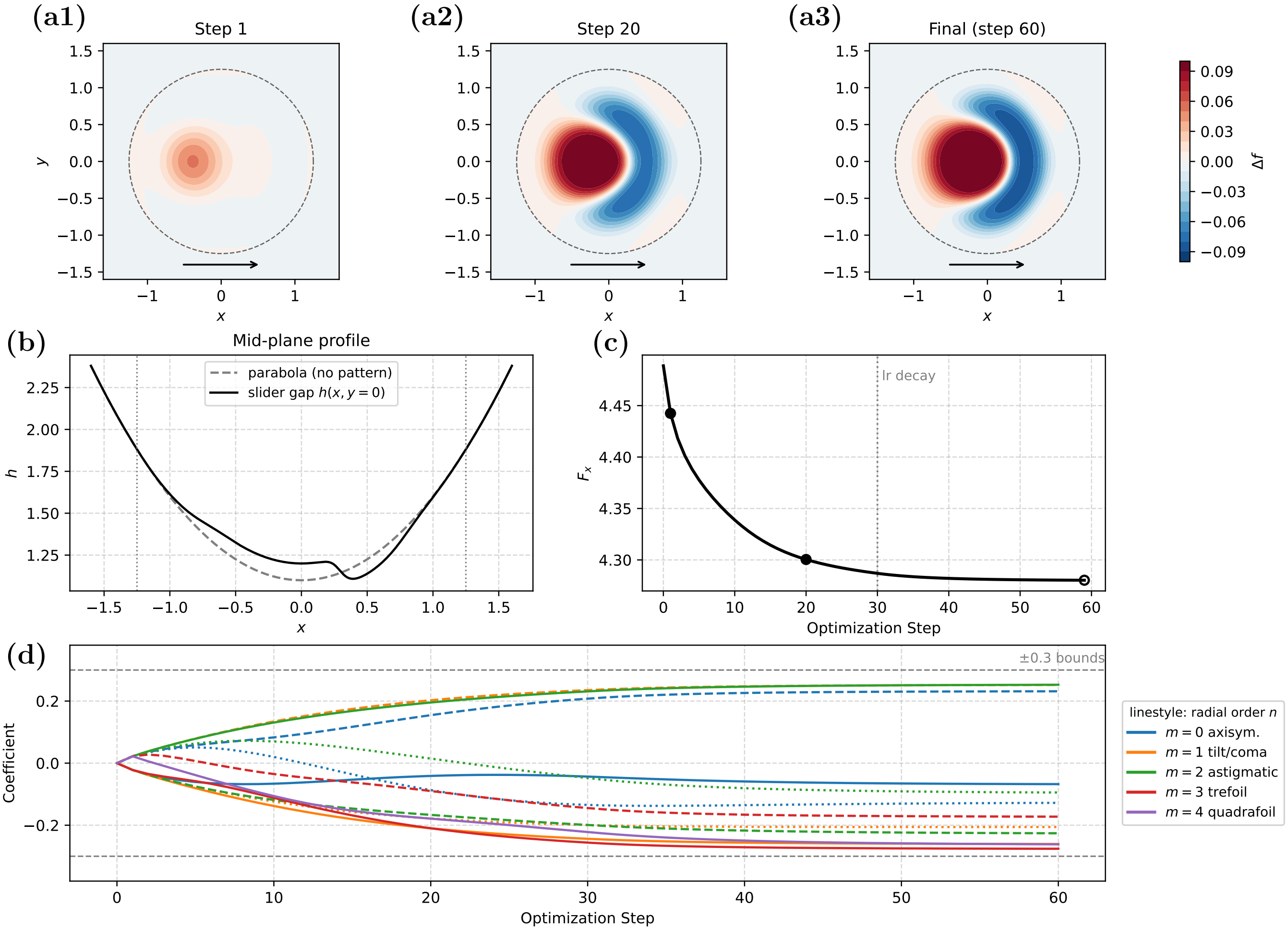
\begin{figure}[tbp]
    \centering
    \begin{overpic}[width=\linewidth]{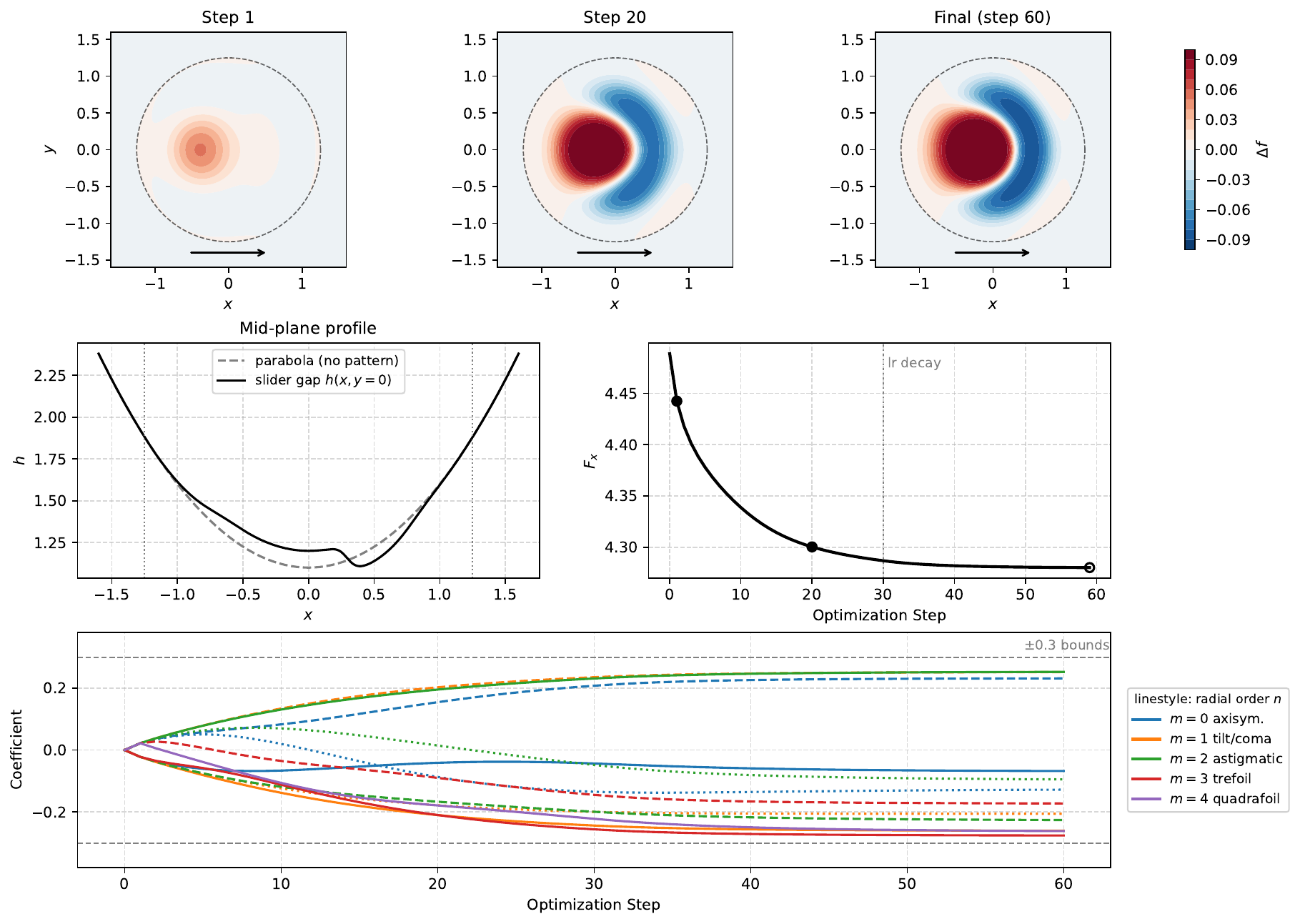}
        \put(3,  70){\textbf{(a1)}}
        \put(32, 70){\textbf{(a2)}}
        \put(61, 70){\textbf{(a3)}}
        \put(1,  45){\textbf{(b)}}
        \put(46, 45){\textbf{(c)}}
        \put(1,  21){\textbf{(d)}}
    \end{overpic}
    \caption{
        Zernike shape optimization of a sliding sphere for steady-state friction reduction.
        \textbf{(a)} Evolution of the 2D topography perturbation $\Delta f(x,y)$ inside the support disk $R_z = 1.25$ (dashed circle) at optimization steps 1, 20, and 60.
        The black arrow indicates the entrainment direction.
        \textbf{(b)} Final mid-plane gap profile $h(x,y=0)$ compared against the unperturbed paraboloid.
        \textbf{(c)} Decay of the steady-state tangential force $F_x$ over 60 gradient-descent steps, with exponential learning-rate decay initiated at step 30.
        \textbf{(d)} Smooth convergence of all 12 Zernike mode coefficients within their $\pm 0.3$ constraint.}
    \label{fig:zernike_opt}
\end{figure}

\Cref{fig:zernike_opt} summarizes the optimization over 60 gradient-descent steps initialized from the unperturbed paraboloid.
Over the course of the optimization, the steady-state tangential force $F_x$ decreases monotonically from $4.49$ to $4.28$, a friction reduction of $\approx 4.7\%$, with all 12 coefficients converging inside their prescribed bounds.
The algorithm carves a recessed cavity ($\Delta f > 0$, thicker gap) on the contact inlet while raising a shaped protrusion ($\Delta f < 0$) that wraps around the outlet and extends laterally along $\pm y$.
This geometry boosts hydrodynamic lift to increase the average fluid film thickness, while the recessed pocket reduces local viscous shear over the central contact zone.
A higher resolution, $N=2048$ forward-only run with half the time step, confirms the steady-state tangential force is within $0.003\%$ of the one computed during optimization. 
\section{Limitations}
\label{sec:limitations}

The current framework enforces an architectural trade-off: to maintain the
execution speed of XLA compilation and the memory stability of reverse-mode
automatic differentiation, the solver relies on fixed grids and static
time-stepping loops. Consequently, it cannot easily accommodate adaptive mesh
refinement or adaptive time-stepping. This restricts its application to
problems with severe finite-time physical singularities, such as Stefan
adhesion in soft interfaces \cite{bertin_sticking_2025, poulain_viscous_2026},
which require dynamic resolution scaling.

In the solid domain, the solver assumes small-strain, quasi-static linear
elasticity via the Boussinesq half-space kernel, neglecting elastic wave
propagation and finite strain effects. While accurate for bulk soft solids,
modeling thin confined layers (e.g., localized hydrogel coatings) requires
replacing the kernel with a finite-thickness Green's function or a Winkler
foundation. Similarly, viscoelasticity\cite{rizzo_viscoelasticity_2026,
	jana_impacting_2026} is omitted, though standard linear solid models could be
integrated into the explicit time-stepping loop with little computational
overhead.
We also neglect in-plane elastic displacements driven by tangential viscous
shear (governed by the Cerruti integral \cite{cerruti_1882}): in the thin-film
limit, shear tractions are $\mathcal{O}(\delta/a)$ smaller than normal
pressures, rendering tangential displacements negligible compared to $w$, while
the normal deflection induced by tangential shear vanishes for incompressible
elastomers ($\nu = 0.5$) and remains negligible for quasi-incompressible soft
solids.

In the fluid domain, the solver assumes an isoviscous, incompressible Newtonian
fluid. While implicit, mass-conserving cavitation (e.g.,
Jakobsson-Floberg-Olsson formulations \cite{jakobsson_finite_1957, olsson_cavitation_1965}) would require Newton iterations at each
time step \cite{elrod_cavitation_1981}, semi-implicit active set or penalty approaches can be incorporated
directly into the SPD linear operator without altering the matrix-free solver
or the two-lane algebraic splitting.
\section{Conclusions}

We have presented a matrix-free differentiable framework for simulating 3D soft EHL, over general two-dimensional topographies.
By combining an FFT-based boundary element method, a finite-volume
conservative lubrication scheme, an unconditionally energy-dissipative kinematic
pressure splitting, and a regime-adaptive multigrid preconditioning with Haar
detail splitting, the framework achieves stable integration and scales up to
$2.68 \times 10^8$ degrees of freedom on a single GPU.

We have implemented this as an open-source code (JEHLS) that leverages JAX for automatic differentiation and GPU acceleration.
The solver provides gradients of physical trajectories with respect to
virtually any input parameter. As demonstrated by the optimization showcases,
this transforms soft EHL from a purely predictive tool into an automated
inverse-design one.

By offering high computational throughput and gradient-based inverse design
capabilities, we provide a practical foundation for advancing theoretical
analysis\cite{rallabandi_hydrodynamic_2026} and functional surface design in bio-lubrication, soft robotics, and
tactile haptics \cite{peng_elastohydrodynamic_2021}.

\section*{Data Availability}

The source code for the open-source JEHLS solver is available on GitHub at \url{https://github.com/JBil8/jehls}. A representative subset of the dataset is archived on Zenodo \cite{bilotto_dataset_}. The remaining raw data are too large to be publicly hosted and are available from the corresponding author upon reasonable request.

\section*{Acknowledgements}

The authors thank Antonius Lubrecht for helpful discussion.
This project has received funding from the European Union’s Horizon 2020
research and innovation programme under the Marie Skłodowska-Curie grant
agreement No 945363.
J.G.S. gratefully acknowledges support from the Swiss National Science
Foundation via Ambizione Grant 216341 ``Data-Driven Computational Friction''.

\section*{Declaration of generative AI and AI-assisted technologies in the manuscript preparation process}

During the preparation of this work, the author(s) used Google Gemini 3.1,
Flash and Argon in order to check mathematical equations and results, edit the
text, suggest code design and improve the understanding of results. GLM
3.5-flash was used to help edit the code, test and debug it. After using these
tools, the author(s) reviewed and edited the content as needed and take(s) full
responsibility for the content of the published article.

\bibliographystyle{unsrt}
\bibliography{references}

\appendix
\crefalias{section}{appendix}
\crefalias{subsection}{appendix}
\crefalias{subsubsection}{appendix}
\section{Roughness Generation}
\label{app:roughness}

We generate isotropic self-affine rough topographies on the uniform grid by
using a Gaussian random field in Fourier space, with limited band.

Let $\mathbf{k} = (k_x, k_y)$ denote the discrete two-dimensional wavevector
with magnitude $k = |\mathbf{k}| = \sqrt{k_x^2 + k_y^2}$.
Following standard self-affine surface descriptions \cite{wu_simulation_2000,
	jacobs_quantitative_2017}, we prescribe an isotropic power-law power spectral
density characterized by the Hurst exponent $H$:
\begin{equation}
	C(k) =
	\begin{cases}
		k^{-2(1+H)}, & k_{\min} \le k \le k_{\max}, \\
		0,           & \text{otherwise},
	\end{cases}
\end{equation}
where the low- and high-wavenumber cutoffs are defined as
\begin{align}
	 &  & k_{\min} = \frac{4\pi}{L} \quad (\lambda_{\max} = L/2),
	 &  & k_{\max} = \frac{\pi}{4\Delta x} \quad (\lambda_{\min} = 8\Delta x).
\end{align}
We always set $H=0.8$ in our simulations.
The long-wavelength cutoff $k_{\min}$ suppresses both the singular DC mode ($k=0$, ensuring zero spatial mean) and domain-scale modes, preventing long-wavelength undulations from tilting the substrate or distorting the macroscopic contact geometry.
The short-wavelength cutoff $k_{\max}$ ensures that the finest surface features
are resolved by at least eight grid cells, to maintain the accuracy of the
finite-volume Reynolds discretization.

To realize a single rough topography, we first sample an uncorrelated standard
normal white-noise field $\xi(\mathbf{x}) \sim \mathcal{N}(0,1)$ on the $N
	\times N$ physical grid and compute its two-dimensional RFFT,
$\hat{\xi}(\mathbf{k})$.
Filtering in the frequency domain yields the colored spectrum
$\hat{\zeta}(\mathbf{k}) = \sqrt{C(k)}\,\hat{\xi}(\mathbf{k})$.
Applying the inverse RFFT automatically returns a real-valued spatial roughness
field $\zeta(\mathbf{x}) = \mathcal{F}^{-1}\{\hat{\zeta}(\mathbf{k})\}$.
Finally, the field is rescaled to match the prescribed dimensionless
root-mean-square amplitude $A_{\text{rms}}$,
\begin{equation}
	\zeta(\mathbf{x}) \leftarrow A_{\text{rms}}\,\frac{\zeta(\mathbf{x})}{\sqrt{\frac{1}{N^2}\sum_{i,j} \zeta_{i,j}^2}},
\end{equation}
and superimposed directly onto the smooth base surface profile.

Concerning the validity of the dimensional Reynolds equation (\Cref{eq:lubrication_dimensional}) in the presence of surface roughness, one generally requires both long wavelengths compared to the local film thickness ($k_{\max} h \ll 1$) and a small local slope ($h'_{\mathrm{rms}} \ll 1$) \cite{elrod_general_1979}. To express these geometric limits explicitly in terms of the aspect ratio $\delta/a \ll 1$,
we temporarily restore tildes to denote dimensionless quantities ($\tilde{h} = h/\delta$, $\tilde{A}_{\mathrm{rms}} = A_{\mathrm{rms}}/\delta$, $\tilde{L} = L/a$, and $\tilde{k} = ka$).

For the first condition, using $\tilde{\lambda}_{\min} = 8\tilde{L}/N$, the wavelength-to-gap ratio reads
\begin{equation}
	\frac{h}{\lambda_{\min}} = \left(\frac{\delta}{a}\right) \frac{N}{8\tilde{L}}\,\tilde{h} \, ,
\end{equation}
which for $N = 16384$ and $\tilde{L} = 4$ yields $h / \lambda_{\min} = 512 (\delta / a) \tilde{h}$.

For the second condition, in the wide-bandwidth limit ($\tilde{k}_{\max} \gg \tilde{k}_{\min}$), the physical root-mean-square slope is
\begin{equation}
	h'_{\mathrm{rms}} \approx \left(\frac{\delta}{a}\right) \tilde{A}_{\mathrm{rms}} \sqrt{\frac{H}{1-H}}\, \tilde{k}_{\min} \left(\frac{\tilde{k}_{\max}}{\tilde{k}_{\min}}\right)^{1-H}
	= \left(\frac{\delta}{a}\right) \tilde{A}_{\mathrm{rms}} \sqrt{\frac{H}{1-H}}\, \frac{4\pi}{\tilde{L}} \left(\frac{N}{16}\right)^{1-H} \, .
\end{equation}
For $H = 0.8$, $N = 16384$, and $\tilde{L} = 4$, this gives $h'_{\mathrm{rms}} \approx 25 (\delta/a)\tilde{A}_{\mathrm{rms}}$, so the small-slope criterion is generally verified for $\tilde{A}_{\mathrm{rms}} < 0.1$ provided $\delta/a \ll 1$.

The first condition ($k_{\max} h \ll 1$), however, is not necessarily met at the finest scales in the examples shown in \Cref{sec:novel_shape}, placing the short-wavelength tail in the Stokes roughness regime where in-plane viscous dissipation becomes non-negligible \cite{elrod_general_1979, vanodyck_stokes_2002}. Nevertheless, because long wavelengths dominate the macroscopic flow resistance of self-affine rough gaps \cite{persson_fluid_2010}, and the neglected Stokes correction to the mean viscous shear is bounded by $\mathcal{O}((h'_{\mathrm{rms}})^2) \ll 1$ \cite{kamrin_effective_2010}, the Reynolds approximation remains accurate for the macroscopic observables.
\section{Analysis of the Geometric Multigrid Preconditioner}
\label{app:multigrid_details}

\subsection{Grid transfers, conductivity restriction, and fluid-regime smoother}
\label{app:mg_operators}

Between successive levels of the V-cycle hierarchy, fine-grid cells $(i,j)$ map
to coarse-grid cells $(I,J) = (\lfloor i/2 \rfloor, \lfloor j/2 \rfloor)$,
requiring $N$ to be divisible by $2^{L_{\mathrm{mg}}}$. Residuals are
restricted by a $4$-to-$1$ arithmetic block average, while corrections are
prolongated by its geometric adjoint, piecewise-constant injection:
\begin{equation}
    (R_l \varrho_l)_{I,J} = \frac{1}{4}\sum_{i=2I}^{2I+1}\sum_{j=2J}^{2J+1} (\varrho_l)_{i,j} \, ,
    \qquad
    (P_l e_{l+1})_{i,j} = (e_{l+1})_{\lfloor i/2 \rfloor, \lfloor j/2 \rfloor} \, .
    \label{eq:transfer_operators}
\end{equation}
To preserve viscous resistance across thin asperities and contact necks, the nonlinear fluid
conductivity $(h_l^n)^3$ is restricted with the harmonic mean:
\begin{equation}
    (h^3)^{(l+1)}_{I,J} = 4 \left( \sum_{i=2I}^{2I+1}\sum_{j=2J}^{2J+1} \frac{1}{{h^3_{i,j}}^{(l)}} \right)^{-1} \, .
    \label{eq:harmonic_restriction}
\end{equation}

At each intermediate level $l$ with spacing $\Delta x_l = 2^l \Delta x$, the
scaled finite-volume Reynolds operator $\mathcal{L}_{f,l}$ is constructed from
$h_l^n$ using the same harmonic face conductivities $m_{F,i,j}^{(l)}$ as on the
fine grid (\Cref{sec:spatial_discretization}). Its exact diagonal fluid
stiffness is
\begin{equation}
    D_{i,j}^{\mathrm{f}, (l)} = \frac{\Delta t\,\mathrm{St}}{\Delta x_l^2} \sum_F \kappa_{F, i, j} m_{F,i,j}^{(l)} \, ,
    \label{eq:diagonal_fluid}
\end{equation}
where $\kappa_{F,i,j} = 2$ at domain boundaries (enforcing the antisymmetric condition
$p_{\mathrm{ghost}} = -p_{\mathrm{interior}}$) and $\kappa_{F,i,j} = 1$ at interior faces.

In the fluid-dominated regime ($A_l \le \pi r_c^2$), the intermediate operator
from \Cref{eq:intermediate_op_fluid} is paired with the diagonal smoother
\begin{equation}
    S_l = \left( K_{00,\mathrm{eff}}^{(l)} I + D_l^{\mathrm{f}} \right)^{-1} \, ,
    \label{eq:fluid_smoother}
\end{equation}
where $D_l^{\mathrm{f}} = \operatorname{diag}(D_{i,j}^{\mathrm{f},(l)})$, and relaxed using the
three-step SRJ schedule weights given in \Cref{app:smoother_error}.

\subsection{Oscillatory decomposition and \texorpdfstring{$D$}{D}-orthogonal smoother}
\label{app:oscillatory_smoother}

Using the grid transfer operators $R_l$ and $P_l$ defined in
\Cref{eq:transfer_operators}, the fine-grid space $V_l = \mathbb{R}^{N_l \times
        N_l}$ at level $l$ decomposes into an orthogonal direct sum of a block-mean
(smooth) subspace and a $2 \times 2$ zero-mean detail subspace:
\begin{equation}
    v_l = \Pi_l v_l + Q_l v_l \, , \qquad \Pi_l = P_l R_l \, , \qquad Q_l = I - P_l R_l \, ,
\end{equation}
where $\Pi_l$ and $Q_l$ are symmetric orthogonal projectors satisfying $\Pi_l^2 = \Pi_l$,
$Q_l^2 = Q_l$, $R_l Q_l = 0$, and $Q_l P_l = 0$. This decomposition corresponds to the
two-dimensional Haar multiresolution splitting \cite{mallat_theory_1989}.

To quantify the far-field decay of each subspace, consider the elastic
deformation $w_{I,J}(\mathbf{x})$ induced by a piecewise-constant pressure mode
$e_l$ supported on a single $2\times 2$ coarse block $\Omega_{I,J}$ centered at
$\mathbf{x}_{I,J}$ (area $4\Delta x_l^2$). Writing $\mathbf{r} = \mathbf{x} -
    \mathbf{x}_{I,J}$ with $r = |\mathbf{r}| \gg \Delta x_l$, a second-order
multipole expansion of the Boussinesq kernel yields
\begin{equation}
    w_{I,J}(\mathbf{x})
    = \frac{2}{\pi^2}
    \int_{\Omega_{I,J}}
    \frac{e_l(\mathbf{x}')}{|\mathbf{x} - \mathbf{x}'|}\,\mathrm{d}\mathbf{x}'
    = \frac{2}{\pi^2}\left[
        \frac{F_{I,J}}{r}
        + \frac{\mathbf{r} \cdot \mathbf{m}_{I,J}}{r^3}
        + \mathcal{O}(r^{-3})
        \right],
    \label{eq:multipole}
\end{equation}
where the monopole (net block force) and dipole (first moment) are given exactly for
piecewise-constant cell pressures by
\begin{align}
    F_{I,J}
     & = \int_{\Omega_{I,J}} \!e_l(\mathbf{x}')\,\mathrm{d}\mathbf{x}'
    = \Delta x_l^2 \sum_{i=2I}^{2I+1}\sum_{j=2J}^{2J+1} (e_l)_{i,j} = 4\Delta x_l^2\,(R_l e_l)_{I,J} \, , \\
    \mathbf{m}_{I,J}
     & = \int_{\Omega_{I,J}} \!(\mathbf{x}' - \mathbf{x}_{I,J})\,e_l(\mathbf{x}')\,\mathrm{d}\mathbf{x}'
    = \Delta x_l^2 \sum_{i=2I}^{2I+1}\sum_{j=2J}^{2J+1} (\mathbf{x}_{i,j} - \mathbf{x}_{I,J})(e_l)_{i,j} \, .
\end{align}
Thus, the net force $F_{I,J}$ is directly proportional to the block-mean average
$(R_l e_l)_{I,J}$. A block-constant mode $\Pi_l e_l$ carries a non-zero monopole $F_{I,J}$
whose long-range $\mathcal{O}(1/r)$ potential couples across the domain and must be resolved on
coarser grids. Conversely, any oscillatory detail mode $Q_l e_l$ satisfies
$(R_l Q_l e_l)_{I,J} = 0$, so its monopole vanishes identically ($F_{I,J} = 0$); its far-field
deflection is governed by the dipole moment $\mathbf{m}_{I,J}$ and decays as $\mathcal{O}(1/r^2)$,
making its elastic response nearly local.

Accordingly, in the elasticity-dominated regime ($A_l > \pi r_c^2$), we replace
the pointwise elastic surrogate with the Haar detail-space operator
\begin{equation}
    \widetilde{\mathcal{L}}_l^{\mathrm{Haar}} = K_{\mathrm{detail}}^{(l)} Q_l + \mathcal{L}_{f,l} \, ,
    \qquad
    K_{\mathrm{detail}}^{(l)} = \frac{2}{\pi^2}\left(K_{0,0}^{(l)} - K_{1,0}^{(l)}\right) \, ,
    \label{eq:intermediate_op_haar}
\end{equation}
where $K_{1,0}^{(l)} = K(\Delta x_l, 0)$ is the nearest-neighbor cell influence coefficient from
Love's solution (\Cref{sec:spatial_discretization}), yielding
$K_{\mathrm{detail}}^{(l)} \approx 0.5041\,\Delta x_l$.

When the diagonal majorant $D_l = K_{\mathrm{detail}}^{(l)} I +
    D_l^{\mathrm{f}}$ varies strongly within a $2\times 2$ block (\emph{e.g.},
across rough asperities or the contact neck), a naive projected Jacobi smoother
$Q_l D_l^{-1} Q_l$ couples thick- and thin-film cells and can exceed the
spectral stability bound. Instead, acting on an intermediate residual $g_l \in
    V_l$, we scale the update by the per-block $D_l$-orthogonal detail inverse
\begin{equation}
    W_l g_l = D_l^{-1} g_l - D_l^{-1} P_l \left( \frac{R_l(D_l^{-1} g_l)}{R_l(D_l^{-1})} \right) \, ,
    \label{eq:d_ortho_inverse}
\end{equation}
where division is performed element-wise on the coarse grid. This expression
is obtained by solving the $D_l$-weighted local update $D_l \delta e_l = g_l - P_l \mu$
with a per-block Lagrange multiplier $\mu = R_l(D_l^{-1}g_l)/R_l(D_l^{-1})$
enforcing the zero-mean constraint $R_l \delta e_l = 0$.
This avoids instability while
enforcing $R_l(W_l g_l) \equiv 0$. Consequently, the initial block mean
$e_{l,\mathrm{block}} = P_l R_l e_l^{(0)}$ is preserved across all $\nu$ sweeps
($e_{l,\mathrm{block}} = 0$ during pre-smoothing from a zero initial guess, and
$e_{l,\mathrm{block}} = P_l e_{l+1}$ during post-smoothing), and each relaxation sweep
$m = 1, \dots, \nu$ takes the form
\begin{align}
    g_l^{(m-1)} & = \varrho_l - \Big[ K_{\mathrm{detail}}^{(l)}\big(e_l^{(m-1)} - e_{l,\mathrm{block}}\big)
    + \mathcal{L}_{f,l} e_l^{(m-1)} \Big] \, ,
                &
    e_l^{(m)}   & = e_l^{(m-1)} + \omega_m W_l g_l^{(m-1)} \, .
\end{align}
Furthermore, after pre-smoothing produces $e_l^{\mathrm{pre}}$ with $R_l e_l^{\mathrm{pre}} = 0$
($Q_l e_l^{\mathrm{pre}} = e_l^{\mathrm{pre}}$), the elastic surrogate vanishes identically
under restriction ($R_l K_{\mathrm{detail}}^{(l)} Q_l e_l^{\mathrm{pre}} = 0$), simplifying the
coarse restricted residual to
\begin{equation}
    \varrho_{l+1} = R_l\big(\varrho_l - \widetilde{\mathcal{L}}_l^{\mathrm{Haar}} e_l^{\mathrm{pre}}\big)
    = R_l\big(\varrho_l - \mathcal{L}_{f,l} e_l^{\mathrm{pre}}\big) \, .
\end{equation}
This construction prevents the intermediate-level local elastic stiffness from suppressing
low-frequency elastic physics that must be resolved on coarser grids.

\subsection{Smoother error propagation and relaxation schedules}
\label{app:smoother_error}

In both regimes, the smoother solves the intermediate-level surrogate system
$\widetilde{\mathcal{L}}_l e_l = \varrho_l$, where the pair
$(\widetilde{\mathcal{L}}_l, S_l)$ denotes either
$(\widetilde{\mathcal{L}}_l^{\mathrm{fluid}}, (K_{00,\mathrm{eff}}^{(l)} I +
    D_l^{\mathrm{f}})^{-1})$ in the fluid-dominated regime or
$(\widetilde{\mathcal{L}}_l^{\mathrm{Haar}}, W_l)$ in the elasticity-dominated
regime. Defining the smoother iteration error $\epsilon_l^{(m)} = e_l^\ast -
    e_l^{(m)}$ relative to the exact surrogate solution $e_l^\ast =
    \widetilde{\mathcal{L}}_l^{-1}\varrho_l$, one relaxation sweep yields
\begin{equation}
    \epsilon_l^{(m+1)} = \left(I - \omega_m S_l \widetilde{\mathcal{L}}_l\right)\epsilon_l^{(m)} \, .
\end{equation}
Although $S_l \widetilde{\mathcal{L}}_l$ is generally nonsymmetric in the Euclidean inner
product, its spectrum is real and nonnegative under the SPD FV discretization, since it shares its nonzero eigenvalues with the symmetric
positive-definite operator $S_l^{1/2}\widetilde{\mathcal{L}}_l S_l^{1/2}$. Together with the
bound $0 \preceq S_l \preceq D_l^{-1}$ and the operator majorization
$\widetilde{\mathcal{L}}_l \preceq 2 D_l$ (with $D_l$ the corresponding diagonal majorant in each regime), this gives
\begin{equation}
    \sigma\big(S_l \widetilde{\mathcal{L}}_l\big) \subset [0, 2] \, ,
\end{equation}
where $\sigma$ denotes the spectrum of the operator.

For a sequence of $\nu$ relaxation parameters, the corresponding error
amplification polynomial is
\begin{equation}
    p_\nu(\lambda) = \prod_{m=1}^{\nu}(1 - \omega_m \lambda) \, .
\end{equation}
The spectral bound ensures stability of the preconditioned detail operator, whereas the
polynomial $p_\nu$ determines the damping achieved over the targeted spectral interval while
leaving the block-mean component invariant.

Because the targeted spectral interval depends on the physical regime, we
employ two distinct $\nu = 3$ schedules. In the fluid-dominated regime, the
local operator behaves as a standard 2D discrete Laplacian: high-frequency
errors lie in $\lambda \in [0.5, 2]$, while the polynomial must remain bounded
($|p_\nu(\lambda)| \le 1$) over the low-frequency band $\lambda \in (0, 0.5)$
to prevent divergence. Solving this constrained optimization yields the SRJ
weights derived in \cite{yang_efficient_2017}, $\omega_{\mathrm{fl}} =
    \{1.6653,\, 0.8000,\, 0.5264\}$.

In the elasticity-dominated regime, the Haar-projected detail smoother removes the block mode $\lambda = 0$. For a uniform film, the nonzero detail eigenvalues of $W_l \tilde{\mathcal{L}}_l^{\text{Haar}}$ lie in $[0.5, 2]$ in the fluid limit and collapse toward $\lambda = 1$ in the pure elastic limit ($h \to 0$), with only localized high-contrast asperities or contact-neck cells extending the lower tail toward $0.25$. Starting from the three-step Chebyshev weights on $[0.25, 2]$ ($\{2.7231, 0.8889, 0.5311\}$), the largest weight aggressively over-relaxes the elastic cluster around $\lambda = 1$ (yielding $\vert{}p_3(1)\vert{} \approx 0.090$ and $\vert{}p_3(\lambda)\vert{} \le 0.215$ over $[0.5, 2]$). Clamping the leading weight to $\omega_1 = 1.1950$ produces the modified schedule $\omega_{\text{el}} = \{1.1950, 0.889, 0.5310\}$ (roots at $\lambda \approx \{0.837, 1.125, 1.883\}$), which brackets $\lambda = 1$ ($\vert{}p_3(1)\vert{} \approx 0.010$) and maintains $\vert{}p_3(\lambda)\vert{} \le 0.067$ across $[0.65, 2]$ while remaining contractive on $(0, 2]$.
\section{Uniqueness and stability}
\label{app:convergence_proof}

{\color{black}
	In this appendix we establish some uniqueness and stability
	results for the semi-implicit scheme of \Cref{sec:numerical_method},
	providing a formal analysis of a class of EHL discretizations previously
	supported by numerical evidence.
	The energy balance with its discrete formulation, and uniqueness are derived
	from the general system,
	stated including external load, sliding topography and evaporation.
	For the unconditional energy decay (stability) (\Cref{sec:discrete_energy}), 
	we restrict our analysis to the normal impact regime ($M>0$, no sliding, no
	evaporation):
	in this setting, the discrete energy decays monotonically, whereas sliding and
	evaporation might supply work with a priori indefinite sign.
}

\subsection{Preliminaries}

We work throughout with the dimensionless equations:
the unified Reynolds equation, \Cref{eq:lubrication_dimensionless_unified},
the elastic convolution, \Cref{eq:dimensionless_deformation},
Newton's law \Cref{eq:newton_law_dimensionless},
and the vertical force $F_z = \int_\Omega p \, dx dy$,
with the characteristic scales of \Cref{sec:dimensionless}
\cite{bertin_similarity_2024, popov_handbook_2019}.

The external load enters through its potential,
$\Phi(D) = F_{ext} (D- D_{\mathrm{min}})$, with $\frac{d \Phi}{d t} = F_{ext} V$ exactly,
so that $\Phi$ joins the total energy.
%
%
The scheme pairs the implicit velocity $V^{n+1}$ with both the right-hand side
of the pressure solve and the position update,
and is resolved without modifying the linear solver by the superposition
$p^{n+1} = p_{base} + V^{n+1} p_{sq}$,
\Cref{sec:kinematics_presure_split},
the $M \to 0$ limit of the velocity closure reproduces the load-control formula
exactly, recall \Cref{eq:pressure_split_update,eq:pressure_split_update_M=0}.
All constants below are dimensionless;
$\Delta t$ is measured in units of characteristic time $t_c$.

Notation-wise, $\langle \cdot , \cdot \rangle$ represents the $L^2$ inner
product over the domain $\Omega$.
When referring to its discrete version associated to the grid, we will add the
subscript $\mathrm{h}$.
The final time index is $N_{tot} = T / \Delta t$,
to be distinguished from the grid resolution $N$.

\subsection{Sobolev Spaces}
\label{sec:sobolev_spaces}

The equations are solved on the square domain $(x,y) \in \Omega = [- L/2, +
	L/2] \times [- L/2, + L/2]$,
lengths being measured in units of the contact length $a$,
recall \Cref{sec:dimensionless}.
The pressure $p$ is a surface traction density, naturally measured in the
fractional Sobolev space $H^{-1/2}(\Omega)$,
while the displacement it produces has higher regularity by one derivative, $w
	\in H^{1/2}(\Omega)$.
Introducing the elastic compliance operator converting pressures into
displacements,
$\mathcal{C}: H^{-1/2}(\Omega) \to H^{1/2}(\Omega)$,
\Cref{eq:dimensionless_deformation} can be written as
\begin{align}
	w
	=
	(\mathcal{C}p)(\mathbf{x})
	=
	\frac{2}{\pi^2}
	\int_{\Omega}
	\frac{p(\mathbf{x}')}{|\mathbf{x} - \mathbf{x}'|}
	d^2\mathbf{x}' \, ,
	\label{eq:single_layer_operator}
\end{align}
which in the BEM literature is called ``single-layer operator'' (by analogy to
electrostatics) \cite{sauter_boundary_2011}.
Pressures are understood as supported on $\Omega$, i.e., extended by zero
outside,
so plane integrals are unchanged whether taken over $\Omega$ or over
$\mathbb{R}^2$ (the whole plane).

The fractional orders of the convenient Sobolev spaces are a consequence of the
Green's function, \Cref{eq:single_layer_operator}.
Decomposing the pressure in plane waves,
a Fourier component of wavenumber $k = |\mathbf{k}|$
induces displacement amplitude proportional to $\hat{p}(\mathbf{k})/k$:
the half-space responds stiffly to short wavelengths and softly to long ones.
Formally,
Plancherel's theorem \cite{evans_partial_2010} turns the elastic energy into
\begin{align}
	\langle p, \mathcal{C}p \rangle
	=
	\frac{2}{\pi^2}
	\int_{\Omega}
	\int_{\Omega}
	\frac{p(\mathbf{x}) \, p(\mathbf{x}')}{|\mathbf{x} - \mathbf{x}'|}
	d^2\mathbf{x} \, d^2\mathbf{x}'
	=
	\frac{4}{\pi}
	\int_{\mathbb{R}^2}
	\frac{|\hat{p}(\mathbf{k})|^2}{|\mathbf{k}|}
	\,
	\frac{d^2\mathbf{k}}{(2\pi)^2}
	\sim
	||p||^2_{H^{-1/2}(\Omega)} \, ,
	\label{eq:energy_fourier}
\end{align}
with
\begin{align}
	||p||^2_{H^{-1/2}(\Omega)}
	=
	\int_{\mathbb{R}^2}
	(1+|\mathbf{k}|^2)^{-1/2}
	|\hat{p}(\mathbf{k})|^2
	\,
	\frac{d^2\mathbf{k}}{(2\pi)^2}
	\, .
	\label{eq:sobolev_norm_definition}
\end{align}
The two sides of \Cref{eq:energy_fourier} are equivalent for the smooth,
square-integrable pressures of interest here.
Equivalently, $\mathcal{C}$ multiplies each plane wave by $4/(\pi
	|\mathbf{k}|)$.
	{\color{black}
		The kernel is singular at $\mathbf{k} = 0$.
		However the two-dimensional polar measure $k \, {\rm d} k \, {\rm d}\theta$
		tames the singularity
		for the square-integrable pressures supported on $\Omega$.
		In particular, the response to a spatially uniform pressure, representing the
		zero wavenumber limit on the bounded domain,
		is finite and set by the domain size.
		Thus, the operator norm of the compliance is bounded independently of the
		resolution,
		a fact used when transferring bounds between pressure and displacement.}

\subsection{The elastic compliance operator}

We use three properties of the elastic compliance operator, $\mathcal{C}$,
arising from the Green function \Cref{eq:single_layer_operator}
and playing a precise role
(these three properties must be inherited by the discrete operator):
\begin{subequations}
	\label{eq:properties_C}
	\begin{align}
		\text{Continuity:}
		\quad
		 & ||\mathcal{C} p ||_{H^{1/2}(\Omega)}
		\le
		M_\mathcal{C}
		||p ||_{H^{-1/2}(\Omega)} \, ,
		\label{eq:continuity_C}
		\\
		\text{Symmetry:}
		\quad
		 & \langle
		q, \mathcal{C} p
		\rangle
		=
		\langle
		\mathcal{C}q, p
		\rangle \, ,
		\label{eq:symmetry_C}
		\\
		\text{Coercivity:}
		\quad
		 & \langle
		p, \mathcal{C} p
		\rangle
		\ge
		c_\mathcal{C}
		||p ||^2_{H^{-1/2}(\Omega)} \, ,
		\label{eq:coercivity_C}
	\end{align}
\end{subequations}
with constants $M_\mathcal{C}$ depending on $\Omega$ and $c_\mathcal{C}$ being
domain independent,
the elastic modulus having been absorbed by the dimensionless scaling.

Continuity is what allows us to bound displacements and film thickness using
the pressure.
It is a mapping property of the single-layer potential on the bounded domain
\cite{sauter_boundary_2011}
not a consequence of a point-wise comparison of Fourier symbols:
the latter fails at $\mathbf{k} = 0$.
The boundedness of the domain of observation is essential to this mapping.

Symmetry is Maxwell--Betti reciprocity in action \cite{timosenko_theory_2004},
the kernel of \Cref{eq:single_layer_operator} being symmetric under argument
swap.

Coercivity follows from \Cref{eq:energy_fourier}:
since $(1+|\mathbf{k}|^2)^{-1/2} \le |\mathbf{k}|^{-1}$ for all $\mathbf{k}$,
\Cref{eq:energy_fourier} gives \Cref{eq:coercivity_C}
with the explicit, dimensionless and domain-independent constant $c_\mathcal{C}
	= 4/\pi$.

Symmetry together with coercivity render the linear systems of this paper
symmetric positive definite,
amenable to the CG solver of \Cref{sec:solver}.

Conversely, the duality pairing and \Cref{eq:continuity_C} give
$\langle p, \mathcal{C}p \rangle \le M_\mathcal{C} ||p||^2_{H^{-1/2}(\Omega)}$:
the elastic energy defines a norm equivalent to $||\cdot||_{H^{-1/2}(\Omega)}$.
Together with continuity, coercivity also makes $\mathcal{C}$ an invertible
operator\cite{evans_partial_2010}:
the deformation determines the pressure uniquely and vice versa.

\subsection{Dissipation and total energy}

The elastic energy is defined as $\mathcal{E}_{\rm el} = \langle p,
	\mathcal{C} p \rangle /2$;
by symmetry of $\mathcal{C}$, \Cref{eq:symmetry_C},
\begin{align}
	\frac{d}{d t}
	\mathcal{E}_{\rm el}
	=
	\frac{1}{2}
	\langle \dot p, \mathcal{C} p \rangle
	+
	\frac{1}{2}
	\langle  p, \mathcal{C} \dot p \rangle
	=
	\frac{1}{2}
	\langle \mathcal{C} \dot p,  p \rangle
	+
	\frac{1}{2}
	\langle  p, \mathcal{C} \dot p \rangle
	=
	\langle \dot w, p \rangle
	\, .
\end{align}
Next,
from the dimensionless counterpart of \Cref{eq:profile_dimensional},
recall \Cref{sec:dimensionless},
the gap reads $h = D + f + s(\mathbf{x} - 2 \beta \mathbf{v}_{rel} t) + w$,
so that $\dot w = \dot h - V - \dot s$,
with $\dot s = - 2 \beta \mathbf{v}_{rel} \cdot \nabla s$ representing the
topography advection.

The unified Reynolds equation, \Cref{eq:lubrication_dimensionless_unified},
provides the rate of the gap,
$\dot h = \mathrm{St} \, \nabla \cdot (h^3 \nabla p) + \mathrm{St} \, s_{\rm src}$,
where
$s_{\rm src} = - \lambda_{lub} \, \mathbf{\hat{v}}_{rel} \cdot \nabla h + \Lambda_{LF}/h$
collects the explicit fluid source terms (Couette entrainment and evaporation).

The prior inner product can thus be decomposed into three terms,
using the product rule and the divergence theorem
with enforcement of $p|_{\partial \Omega} = 0$ to manage the dissipation term,
together with $\langle V, p \rangle = V F_z$
for the dimensionless vertical resultant:
\begin{align}
	\frac{d \mathcal{E}_{\rm el}}{d t}
	=
	\langle
	\dot w, p
	\rangle
	=
	\langle
	\dot h - V - \dot s, p
	\rangle
	=
	-
	\underbrace{
		\int_{\Omega}
		\mathrm{St} \, h^3
		|\nabla p|^2
		d^2 \mathbf{x}}_{\mathcal{D}[h](p) \ge 0}
	-
	F_z V
	+
	\mathcal{W}[h](p)
	\, ,
	\label{eq:energy_variation}
\end{align}
where the source work (adds energy into the simulation) is
\begin{align}
	\mathcal{W}[h](p)
	=
	\mathrm{St} \, \langle s_{\rm src}, p \rangle
	-
	\langle \dot s, p \rangle
	=
	- \mathrm{St} \, \lambda_{lub} \langle \mathbf{\hat{v}}_{rel} \cdot \nabla h, p \rangle
	+
	2 \beta \langle \mathbf{v}_{rel} \cdot \nabla s, p \rangle
	+
	\mathrm{St} \, \Lambda_{LF} \langle \frac{1}{h}, p \rangle
	\, ,
	\label{eq:source_work}
\end{align}
a work supply of no fixed sign a priori,
whose three contributions are the Couette entrainment and the sliding
topography, plus the evaporation (Leidenfrost).
In \Cref{eq:energy_variation} $\mathcal{D}[h](p)$ denotes the viscous
dissipation, which always removes energy from the system.

The work of the vertical force can be absorbed in the left-hand side by
noticing that
$F_z V = \frac{d}{dt} \left[ \frac{M V^2}{2} + \Phi(D) \right]$
thanks to Newton's second law, $M \, \frac{d V}{d t} = F_z - F_{ext}$,
and to the potential of the (constant) external load,
$\Phi(D) = F_{ext} (D-D_{\min})$, with $D_{\min} = \min_{t \le T} D(t)$,
thus $\frac{d \Phi}{d t} = F_{ext} V$ exactly:
\begin{align}
	\frac{d}{d t}
	\left[
		\mathcal{E}_{\rm el}
		+
		\frac{M V^2}{2}
		+
		\Phi(D)
		\right]
	=
	\frac{d \tilde{E}_{tot}}{d t}
	=
	-
	\mathcal{D}[h](p)
	+
	\mathcal{W}[h](p)
	\, .
	\label{eq:total_energy_rate_continuous}
\end{align}
If $\mathcal{W}$ vanishes, the total energy,
elastic plus kinetic plus the load potential,
can only decrease;
in the general case the system is open,
and \Cref{eq:total_energy_rate_continuous} is the exact balance between viscous
dissipation and source supply.

There are two features of \Cref{eq:total_energy_rate_continuous} that the
numerical scheme in \Cref{sec:numerical_method} is built to preserve:
\begin{itemize}[leftmargin=*]
	\item First, the cancellation of the work terms is exact:
	      the term $- V F_z$ in the elastic balance is returned by the kinetic energy,
	      $\frac{d}{d t} \frac{M V^2}{2} = + V (F_z - F_{ext})$,
	      plus the potential, $\frac{d \Phi}{d t} = + V F_{ext}$.
	\item Second, the dissipation is a quadratic form of the pressure alone,
	      weighted by the positive gap.
\end{itemize}

The semi-implicit scheme inherits both:
the discrete gap rate, \Cref{eq:discrete_h_rate},
reproduces the kinematic split $\dot h = \dot w + V + \dot s$ exactly,
and the update pairs the implicit velocity $V^{n+1}$ with the implicit force
$F_z^{n+1}$,
while the position advances with the same $V^{n+1}$,
so that all discrete work terms cancel exactly, the load potential included.

From this expression we can also show that the dissipation ``coerces'' (bounds)
the pressure gradient.
Start by assuming that we can define a minimal positive gap height all over the
domain, $h_{min} > 0$,
then
integrate \Cref{eq:total_energy_rate_continuous} over $[0, T]$,
in the conservative case $\mathcal{W} = 0$:
\begin{subequations}
	\begin{align}
		\tilde{E}_{tot}(0)
		 & \ge
		\tilde{E}_{tot}(0)
		-
		\tilde{E}_{tot}(T)
		=
		\int_{0}^{T}
		\mathcal{D}[h](p)
		dt
		=
		\int_{0}^{T}
		\int_{\Omega}
		\mathrm{St} \, h^3
		|\nabla p|^2
		d^2\mathbf{x} \, dt
		\ge
		\mathrm{St} \, h_{min}^3
		\int_{0}^{T}
		\int_{\Omega}
		|\nabla p|^2
		d^2\mathbf{x} \, dt \, , \\
		 & \text{thus}
		\int_{0}^{T}
		\int_{\Omega}
		|\nabla p|^2
		d^2\mathbf{x} \, dt
		\le
		\frac{\tilde{E}_{tot}(0)}{\mathrm{St} \, h_{min}^3} \, .
		\label{eq:pressure_dissipation}
	\end{align}
\end{subequations}
With sources, the integrated identity replaces the inequality by a balance,
a gradient bound can still be obtained under the reasonable assumption that the
explicit source field remains bounded.

For the pressure gradient to be well-behaved,
$h_{min}$ must be positive:
the bound degenerates as the film drains towards contact.
This is consistent with our observation: the larger the Stokes number, the
thinner the fluid film and the more refinement the simulations require to
control potentially catastrophic rounding errors.

\subsection{Properties of the discretization}

In the following, boldface symbols denote arrays over the grid,
and the subscript ${\rm h}$ marks quantities of the discretized system:
operators (e.g., $\Ch$, $\bRh$),
the discrete inner product $\langle \cdot, \cdot \rangle_{\rm h}$ (see below),
and the unknowns of the discrete scheme,
e.g., $\bph^n \in \mathbb{R}^{N^2}$, the vector of discrete pressures at time
$t_n = n \Delta t$
(the superscript is omitted when no particular $t_n$ is meant).
The mesh partitions $\Omega$ into $N \times N$ square cells $\Omega_{ij}$ of
uniform side $\Delta x = \Delta y$,
with centers $\mathbf{x}_k$, $k = 1, \dots, N^2$.

We will use extensively the ``mass'' matrix $\bMh = \Delta x^2 \mathbf{I}$,
which enters into the discretized $L^2$ inner product mentioned above,
$\langle \boldsymbol{\psi} , \boldsymbol{\varrho} \rangle_{\rm h} = \boldsymbol{\psi}^\top \bMh \boldsymbol{\varrho}$.
For grid functions the discrete $L^2$ norm coincides with the $\bMh$-weighted
one,
$|| \boldsymbol{v} ||_{L^2}^2 = \boldsymbol{v}^\top \bMh \boldsymbol{v}$.

\subsubsection{Pressure field}

We compute pressures at the center of each cell,
and effectively assume the pressure to be constant over it.

Let us introduce the space of piecewise constant pressure approximations $Q_0
	\subset L^2(\Omega)$:
the pressure interpolant $P(\mathbf{x},t) \in Q_0$ is defined as
\begin{align}
	P(\mathbf{x},t)
	=
	\sum_{1 \le i,j \le N}
	p(x_i,y_j,t) \chi_{ij}
	\, ,
	\label{eq:piecewise_constant_pressure_interpolant}
\end{align}
where $\chi_{ij}$ is the indicator function of the cell $\Omega_{ij}$ (equals 1
inside and 0 outside),
centered at $(x_i, y_j)$,
and $p(x_i,y_j)$ is the pressure evaluated at the cell center.

\subsubsection{Elasticity}

We now define the discrete elastic operator $\Ch$ by
\begin{align}
	(\Ch \bph)_k
	=
	\frac{2}{\pi^2}
	\sum_{l=1}^{N^2}
	K_\Delta(\mathbf{x}_k - \mathbf{x}_l)
	(\bph)_l \, ,
	\label{eq:discretized_operator_component}
\end{align}
in which the influence factors $K_\Delta$ appear from evaluating
\Cref{eq:dimensionless_deformation}
with \Cref{eq:piecewise_constant_pressure_interpolant}:
the deformation at $\mathbf{x}_k$ is the superposition of the potentials of the
constant cells,
\begin{align}
	K_\Delta (\mathbf{x})
	=
	\int_{
	|\mathbf{z}|_{\infty}\le \Delta x / 2
	}
	\frac{d^2 \mathbf{z}}{|\mathbf{x} - \mathbf{z}|} \, ,
\end{align}
the integral running over a single reference cell centered at the origin.
Note that since
$K_\Delta (\mathbf{x}) = K_\Delta (-\mathbf{x})$,
it follows that $\Ch^\top = \Ch$.
By construction, $\Ch$ evaluates the exact potential of the piecewise constant
pressure at the cell centers,
$(\Ch\bph)_k = (\mathcal{C}P)(\mathbf{x}_k)$:
the consistency of the elastic discretization thus reduces to the approximation
quality of the interpolant,
\Cref{eq:piecewise_constant_pressure_interpolant}.

Computationally, \Cref{eq:discretized_operator_component} is a discrete
convolution,
applied with the zero-padded RFFT pipeline of \Cref{sec:spatial_discretization}
in $\mathcal{O}(N^2 \log N)$ operations,
without ever assembling the dense $N^2 \times N^2$ matrix.
Padding to $2N \times 2N$ makes the circular convolution coincide with the
linear one on the physical domain,
so the evaluation is exact, free of wrap-around artifacts:
the pressure support ($N \times N$)
and the kernel diameter ($N - 1$ cells in each direction)
fit within the padded period, recall \Cref{sec:spatial_discretization}.

Finally, the elastic energy and the induced energy norm are
\begin{align}
	\label{eq:discrete_elastic_energy}
	\elEh(\bph)
	=
	\frac{1}{2}
	\langle
	\bph ,  \Ch \bph
	\rangle_{\rm h}
	=
	\frac{1}{2}
	\bph^\top \bMh \Ch \bph
	=
	\frac{1}{2}
	|| \bph ||^2_{\Ch} \, .
\end{align}
Symmetry is exact,
$\Ch^\top = \Ch$ above.
For the uniform Cartesian collocation discretizations considered in this work,
we assume that $\Ch$ is SPD, consistently with the
properties of the influence matrices reported in \cite{zhao_full_2014}.
Consequently, the associated discrete elastic energy induces a norm.

$\elEh(\bph)$ is a consistent quadrature approximation of the continuous elastic energy of the interpolant,
$\frac{1}{2}\langle P, \mathcal{C}P \rangle$,
for every grid function $\bph$ \cite{sauter_boundary_2011}:

\begin{align}
	\frac{c_\mathcal{C}^{\rm h}}{2}
	||P||^2_{H^{-1/2}(\Omega)}
	\le
	\elEh(\bph)
	\le
	\frac{1}{2} M_\mathcal{C}^{\rm h}
	||P||^2_{H^{-1/2}(\Omega)} \, ,
	\label{eq:discrete_energy_bounds}
\end{align}
with constants uniform in the mesh size.
Note that the constants that appear above for the discrete case,
$c_\mathcal{C}^{\rm h}$ and $M_\mathcal{C}^{\rm h}$,
need not be the same as in the equivalent continuum inequalities from
\Cref{sec:sobolev_spaces}.
These equivalences, \Cref{eq:discrete_energy_bounds}, are proved for Galerkin
discretizations \cite{sauter_boundary_2011};
for collocation on uniform meshes the corresponding bounds are likewise
established, and are adopted here as part of the standing assumptions on $\Ch$,
alongside its symmetry and positive definiteness above.
The discrete energy thus controls the pressure from below and from above,
inheriting \Cref{eq:continuity_C,eq:coercivity_C},
and $||\cdot||_{\Ch}$ is equivalent to $||\cdot||_{H^{-1/2}(\Omega)}$
{\color{black}on arbitrary grid functions}, recall
\Cref{eq:sobolev_norm_definition}.

\subsubsection{Dissipation}

Let us (re-)introduce the discrete Reynolds operator ($\bRh$) next, recall
\Cref{eq:discrete_Reynolds_1}:
\begin{align}
	\label{eq:discrete_mobilities}
	\bRh[ \bhh](\cdot)
	=
	-
	\mathrm{div}_{\rm h}
	(\bhh^3 \nabla_{\rm h}(\cdot))
	\to
	\bRh[\bhh^n](\bph^{n+1})
	=
	\frac{F_w - F_e}{\Delta x} + \frac{F_s - F_n}{\Delta y} \, ,
\end{align}
where the fluxes across each face are computed with \Cref{eq:discrete_fluxes},
featuring discrete mobilities $m^n_{e,i,j}$, recall \Cref{eq:face_mobility}
See that,
using this prior case to illustrate,
$m^n_{e,i,j} \ge (\min (h^n_{i,j},h^n_{i+1,j}))^3 \ge h_{min}^3 > 0$.

To obtain the discrete total dissipation, we take the
dot product of \Cref{eq:discrete_mobilities} with the corresponding discrete
pressure $\bph$ and sum over the grid:
\begin{align}
	\mathcal{D}_{\rm h}[\bhh](\bph)
	=
	\mathrm{St} \, \bph^\top
	\bMh \bRh[\bhh](\bph)
	=
	\mathrm{St} \,
	\Big(
	\sum_{\rm int.\ faces} \!
	m_f (p_i - p_j)^2
	+
	\sum_{\rm bdry.\ faces} \!
	2 m_f p_i^2
	\Big)
	\ge
	\mathrm{St} \, h_{min}^3
	|| \nabla_{\rm h} \bph ||^2_{L^2}
	\!\ge 0,
	\label{eq:bounding_dissipation_pressure}
\end{align}
(the $\Delta x^2$ of the mass matrix cancels the $\Delta x^{-2}$ of the discretized gradient norm squared,
so the face sum carries no mesh factor;
boundary faces fold in the ghost-cell Dirichlet-BC fluxes)
{\color{black}
		with the discrete gradient norm carrying half the ghost jump on boundary faces, see that
		\begin{align}
			\label{eq:discrete_gradient_norm}
			|| \nabla_{\rm h} \boldsymbol{\psi} ||^2_{L^2}
			=
			\sum_{\rm int.\ faces} (\psi_i - \psi_j)^2
			+
			\frac{1}{2}
			\sum_{\rm bdry.\ faces} (\psi_i - \psi_{\rm ghost})^2
			\, ,
		\end{align}
		so that the inequality above is exact, term by term.}

For completeness, let us show what happens at a boundary face:
the antisymmetric ghost convention ($\psi_{\rm ghost} = - \psi_{\rm interior}$)
makes the pressure jump across the face twice the interior value,
$\psi_i - \psi_{\rm ghost} = 2 \psi_i$.
The ghost cell, however, is not a control volume,
and the boundary flux is seen by one cell only:
the face contributes
$\Delta x^2 \, \psi_i \, (2 m_f \psi_i / \Delta x^2) = 2 m_f \psi_i^2$,
half of the ghost-jump form $m_f (\psi_i - \psi_{\rm ghost})^2$,
consistently with the half control volume it bounds;
the lower bound of \Cref{eq:bounding_dissipation_pressure} holds there too,
once boundary faces are weighted by one half in the gradient norm.

	{\color{black}
		Notice that summation by parts of \Cref{eq:bounding_dissipation_pressure}
		extends to any pair of grid functions:
		\begin{align}
			\label{eq:face_pairing}
			\langle \boldsymbol{\psi}, \bRh[\bhh](\boldsymbol{\varrho}) \rangle_{\rm h}
			=
			\sum_{\rm int.\ faces}
			m_f(\bhh)
			(\psi_i - \psi_j)(\varrho_i - \varrho_j)
			+
			\sum_{\rm bdry.\ faces}
			2 m_f(\bhh) \, \psi_i \varrho_i
			\, ,
		\end{align}
		boundary faces entering with half the weight of the ghost-jump form,
		$2 m_f \psi_i \varrho_i = \frac{1}{2} m_f (\psi_i - \psi_{\rm ghost})(\varrho_i - \varrho_{\rm ghost})$,
		with the ghost-cell approach handling the Dirichlet BCs.

		Finally, notice also the mobilities are Lipschitz-continuous in the gap, i.e.,
		$m_f$, viewed as the harmonic mean \Cref{eq:face_mobility}
		of the two adjacent cell values,
		is smooth on the compact range $[h_{min}, h_{max}]^2$,
		with a gradient of order $h_{max}^2$;
		hence, for two gap fields $\bhh$, $\bhh'$ in that range,
		\begin{align}
			| m_f(\bhh) - m_f(\bhh') |
			\le
			L_m \left( |h_k - h'_k| + |h_{k'} - h'_{k'}| \right)
			\, ,
			\label{eq:mobility_lipschitz}
		\end{align}
		($L_m = \mathcal{O}(h_{max}^2) $ is the Lipschitz bound constant)
		for the two cells $k$, $k'$ sharing face $f$.
		Because the gap is linearly extrapolated into the ghost cells with
		the positive floor $h_{\mathrm{ghost}} \ge \frac{1}{2} h_{\mathrm{int},1}$
		(\Cref{sec:spatial_discretization}), the boundary-face mobilities remain strictly
		positive and obey the lower bound $m_f \ge \frac{2}{9} h_{\min}^3$ (with $m_f \ge h_{\min}^3$
		whenever the gap increases outward toward the domain edge).

\subsubsection{Time marching}

As mentioned in \Cref{sec:temporal_discretization},
we employ a semi-implicit backward Euler discretization scheme,
in which the viscous mobility ($\sim h^3$) and the source terms of the Reynolds
equation are kept explicit to avoid non-linear equations.

Let us introduce at time $t^n$
the discretized displacements in the grid $\bwh^n = \Ch \bph^n$,
recall \Cref{eq:discretized_operator_component},
the discrete gap equation,
$\bhh^n = D^n \mathbf{1} + \boldsymbol{f} + \boldsymbol{s}^{n} + \bwh^n$,
with $\boldsymbol{s}^{n}$ the topography $s(\mathbf{x} - 2 \beta \hat{\mathbf{v}}_{rel} t)$
sampled on the grid at time $t_n$,
and the explicit fluid source field
\begin{align}
	\boldsymbol{s}_{\rm src}^{n}
	=
	- \lambda_{lub} \, \mathbf{\hat{v}}_{rel} \cdot \nabla_{\rm h} \bhh^n
	+
	\frac{\Lambda_{LF}}{\bhh^n}
	\, ,
	\label{eq:explicit_source_field}
\end{align}
with the Couette gradient discretized as in \Cref{sec:spatial_discretization}.

%
Consider $\bph^n$, $\Dh^n$ and $\Vh^n$ to be the initial conditions of the
following discrete equations:
\begin{subequations}
	\label{eq:scheme}
	\begin{align}
		\Big( \Ch
		+
		          & \Delta t \, \mathrm{St} \, \bRh[\bhh^n]
		\Big) \bph^{n+1}
		=
		\Ch \bph^{n}
		-
		\Vh^{n+1} \Delta t \, \mathbf{1}
		+
		\Delta t \, \mathrm{St} \,
		\boldsymbol{s}_{\rm src}^{n}
		-
		\left(
		\boldsymbol{s}^{n+1} - \boldsymbol{s}^{n}
		\right)
		\, ,
		\label{eq:scheme_Reynolds}
		\\
		F_z^{n+1} & = \langle \bph^{n+1} , \mathbf{1} \rangle_{\rm h} \, ,
		\label{eq:scheme_force}                                            \\ \Vh^{n+1} & = \Vh^n + \frac{\Delta t}{M} \left(
		F_z^{n+1} - F_{ext} \right) \, , \label{eq:scheme_velocity}        \\ \Dh^{n+1} & =
		   \Dh^n + \textcolor{black}{\Vh^{n+1}} \Delta t \, , \label{eq:scheme_position}
		\\ {\bhh}^{n+1} & = \Dh^{n+1} \mathbf{1} + \boldsymbol{f} +
		   \boldsymbol{s}^{n+1} + {\bwh}^{n+1} \, , \label{eq:scheme_gap}
	\end{align}
\end{subequations}
where \Cref{eq:scheme_Reynolds} is the matrix-free system of
\Cref{eq:linear_operator,eq:linear_sys} from \Cref{sec:matrix_free_operator}.

The right-hand side of the solve contains the unknown $\Vh^{n+1}$:
the update is coupled, but linear in the pair $(\bph^{n+1}, \Vh^{n+1})$.
Note that the position update, \Cref{eq:scheme_position},
advances with the same velocity $\Vh^{n+1}$ that enters the right-hand side of
the solve, \Cref{eq:scheme_Reynolds};
this pairing yields important simplifying identities (see below).

The implicit velocity is resolved
by superposition, using the load-control splitting of
\Cref{eq:pressure_split}.
With the shorthand $\mathcal{L}_{\rm h} = \Ch + \Delta t \, \mathrm{St} \,
	\bRh[\bhh^n]$ for the symmetric positive definite (SPD) operator,
the decomposition $ \bph^{n+1} = {\bph}_{base} + V^{n+1} \, {\bph}_{sq}$ yields
\begin{subequations}
	\label{eq:scheme_split}
	\begin{align}
		\mathcal{L}_{\rm h} ({\bph}_{base})
		 & =
		\Ch \bph^{n}
		+
		\Delta t \, \mathrm{St} \, \boldsymbol{s}_{\rm src}^{n}
		-
		\left( \boldsymbol{s}^{n+1} - \boldsymbol{s}^{n} \right)
		\, , \\
		\mathcal{L}_{\rm h} ({\bph}_{sq})
		 & =
		- \Delta t
		\mathbf{1}
		\, ,
	\end{align}
\end{subequations}
which splits the update into two independent solves using the same operator
(and preconditioner):
${\bph}_{base}$ collects all explicit terms,
${\bph}_{sq}$ the unit squeeze.
Writing $F_z(\boldsymbol{\psi}) = \langle \boldsymbol{\psi}, \mathbf{1} \rangle_{\rm h}$ for the discrete resultant of a grid function, inserting \Cref{eq:scheme_split} into \Cref{eq:scheme_velocity} recovers the implicit velocity closure of \Cref{eq:pressure_split_update} in discrete form.
Its denominator takes the form $1 + c_{\mathrm{damp}}$, where the numerical ``damping'' term $c_{\mathrm{damp}} = -\Delta t\, F_z({\bph}_{sq}) / M$ associated with vertical squeezing is strictly positive: dotting $\mathcal{L}_{\rm h}({\bph}_{sq}) = -\Delta t\,\mathbf{1}$ with ${\bph}_{sq}$ in $\langle \cdot, \cdot \rangle_{\rm h}$ yields
\begin{align}
	c_{\mathrm{damp}}
	=
	\frac{|| {\bph}_{sq} ||^2_{\Ch}
	+
	\Delta t \, \mathcal{D}_{\rm h}[\bhh^n]({\bph}_{sq})}{M}
	> 0
	\, ,
	\label{eq:c_damp}
\end{align}
confirming that the denominator of \Cref{eq:pressure_split_update} always exceeds one and damps the velocity at every step.

In the limit $M \to 0$,
the closure degenerates into the load-control velocity,
$V^{n+1} = - [F_z({\bph}_{base}) - F_{ext}]/F_z({\bph}_{sq})$,
recall \Cref{eq:pressure_split_update_M=0}:
the same discretization/solve approach can handle these two regimes.

Thanks to the implicit pairing, the discrete gap satisfies exactly
\begin{align}
	\frac{\bhh^{n+1} - \bhh^n}{\Delta t}
	=
	- \mathrm{St} \,
	\bRh[\bhh^n](\bph^{n+1})
	+ \mathrm{St} \, \boldsymbol{s}_{\rm src}^{n}
	\, ,
	\label{eq:gap_update}
\end{align}
the backward-Euler version of the dimensionless Reynolds equation:
the squeeze kinematics and the topography advection both cancel against the
elastic update.
This cancellation is the discrete counterpart of the kinematic elimination used
in \Cref{sec:dimensionless}
and is what the energy analysis of the next sections builds upon.

\subsection{Uniqueness}

We acknowledge that $M > 0$ (dimensionless mass) and assume a positive frozen
gap $\bhh^n > \boldsymbol 0$, so that $\mathcal D_{\rm
			h}[\bhh^n](\Delta\boldsymbol p) \ge 0$.
To prove the uniqueness of the solution we proceed by contradiction:
assume that there are two different updates,
$[\bph^{n+1}]_1$ with velocity $V^{n+1}_1$ and $[\bph^{n+1}]_2$ with velocity $V^{n+1}_2$,
that satisfy \Cref{eq:scheme_Reynolds,eq:scheme_velocity}
for the same starting data $\bph^n$, $D^n$, $V^n$,
the same prescribed shape, topography and source fields,
and thus the same frozen gap $\bhh^n$ entering the operator and the mobilities.
Take the differences
$\Delta \boldsymbol{p} = [\bph^{n+1}]_1 - [\bph^{n+1}]_2$
and $\Delta V = V^{n+1}_1 - V^{n+1}_2$,
and subtract \Cref{eq:scheme_Reynolds,eq:scheme_velocity} evaluated with each
update:
all explicit terms cancel,
leaving the homogeneous coupled system
\begin{align}
	\left( \Ch
	+
	\Delta t \, \mathrm{St} \, \bRh[\bhh^n]
	\right)
	\Delta \boldsymbol{p}
	 & =
	- \Delta V \, \Delta t \, \mathbf{1}
	\, ,
	\\
	\Delta V
	 & =
	\frac{\Delta t}{M}
	\langle
	\Delta \boldsymbol{p}, \mathbf{1}
	\rangle_{\rm h}
	\, .
\end{align}
Dot the first identity with
$\Delta \boldsymbol{p}$, multiply by the weight matrix $\bMh$,
and eliminate $\Delta V$ with the second:
\begin{align}
	\Delta \boldsymbol{p}^\top
	\bMh
	\Ch
	\Delta \boldsymbol{p}
	+
	\Delta \boldsymbol{p}^\top
	\Delta t \, \mathrm{St}
	\bMh
	\bRh[\bhh^n]
	\Delta \boldsymbol{p}
	=
	- \Delta V \, \Delta t \,
	\langle
	\Delta \boldsymbol{p}, \mathbf{1}
	\rangle_{\rm h}
	=
	- \frac{\Delta t^2}{M}
	\langle
	\Delta \boldsymbol{p}, \mathbf{1}
	\rangle_{\rm h}^2
	\, ,
\end{align}
that is,
\begin{align}
	\underbrace{
	|| \Delta \boldsymbol{p} ||_{\Ch}^2
	}_{\ge 0}
	+
	\underbrace{
		\Delta t \,
		\mathcal{D}_{\rm h}[\bhh^n](\Delta \boldsymbol{p})
	}_{\ge 0}
	+
	\underbrace{
		\frac{\Delta t^2}{M}
		\langle
		\Delta \boldsymbol{p}, \mathbf{1}
		\rangle_{\rm h}^2
	}_{\ge 0}
	=
	0 \, ,
	\label{eq:uniqueness_quadratic_form}
\end{align}
recall \Cref{eq:discrete_elastic_energy,eq:bounding_dissipation_pressure};
the three addends being nonnegative, they must vanish simultaneously.
The first forces $\Delta \boldsymbol{p} = \boldsymbol{0}$,
$|| \cdot ||_{\Ch}$ being a norm,
recall \Cref{eq:discrete_elastic_energy},
by the positive definiteness of $\Ch$ on all grid functions;
the third then forces $\Delta V = 0$.
The position and gap equations being explicit once the pressure-velocity pair
is fixed,
$\Delta D = \Delta V \, \Delta t = 0$
and
$\Delta \bhh = \Delta D \, \mathbf{1} + \Ch \Delta \boldsymbol{p} = \boldsymbol{0}$:
we reach a contradiction;
there cannot be two different updates,
the coupled system
\Cref{eq:scheme_Reynolds,eq:scheme_velocity,eq:scheme_position} has a unique
solution.
Note that the three nonnegative addends are in correspondence with
the mechanical terms of the energy balance established next.

The massless case $M = 0$ is equally direct:
both updates satisfy the load-control equilibrium
$F_z^{n+1} = F_{ext}$ exactly,
so their difference obeys
$\langle \Delta\boldsymbol p, \mathbf 1\rangle_{\rm h} = 0$;
a nonnegative quadratic form similar to \Cref{eq:uniqueness_quadratic_form}
then forces $\Delta\boldsymbol p = \boldsymbol 0$,
and the difference of the Reynolds equations finally gives $\Delta V = 0$.

\subsection{The discrete energy balance: unconditional stability}
\label{sec:discrete_energy}

As scoped in \Cref{sec:stability_convergence_checks} and mentioned at the top
of the appendix,
we restrict our
stability analysis to normal impact:
no sliding ($\lambda_{lub} = 0$, the topography static, $\boldsymbol{s}^{n+1} =
	\boldsymbol{s}^{n}$),
no evaporation source ($\Lambda_{LF} = 0$),
in the inertial regime $M \neq 0$;
the scheme of the previous sections remains general.

An auxiliary identity that will come in handy:
\begin{align}
	\langle
	\boldsymbol{\psi},
	\Ch (\boldsymbol{\psi}- \boldsymbol{p})
	\rangle_{\rm h}
	=
	\frac{1}{2}
	\left(
	|| \boldsymbol{\psi} ||_{\Ch}^2
	-
	|| \boldsymbol{p} ||_{\Ch}^2
	+
	|| \boldsymbol{\psi} - \boldsymbol{p} ||_{\Ch}^2
	\right)
	\ge
	\frac{1}{2}
	\left(
	|| \boldsymbol{\psi} ||_{\Ch}^2
	-
	|| \boldsymbol{p} ||_{\Ch}^2
	\right) \, ,
	\label{eq:handy_identity}
\end{align}
valid for any $\boldsymbol{\psi}$ and $\boldsymbol{p}$,
by the symmetry of $\bMh \Ch$.

To obtain the discrete {\color{black}normal-impact} counterpart of
\Cref{eq:total_energy_rate_continuous},
first dot \Cref{eq:scheme_Reynolds} with $\bph^{n+1}$
after multiplying by $\bMh$,
thus adding all grid contributions:
\begin{subequations}
	\begin{align}
		 &
		(\bph^{n+1})^\top
		\bMh
		\left(
		\Ch
		+
		\Delta t \, \mathrm{St} \,
		\bRh[\bhh^n]
		\right) \bph^{n+1}
		\\
		 & =
		|| \bph^{n+1} ||_{\Ch}^2
		+
		\Delta t
		\mathcal{D}_{\rm h}[\bhh^n](\bph^{n+1})
		\\
		 & =
		(\bph^{n+1})^\top
		\bMh
		\Big(
		\Ch \bph^{n}
		-
		V^{n+1} \Delta t \, \mathbf{1}
		\Big)
		=
		\label{eq:derivation_p_equation_c}
		\\
		 & =
		\langle
		\bph^{n+1},
		\Ch \bph^{n}
		\rangle_{\rm h}
		-
		V^{n+1} \Delta t
		F_z^{n+1}
		=
		\label{eq:derivation_p_equation_d}
		\\
		 & =
		\frac{1}{2}
		\bigl(
		|| \bph^{n+1} ||_{\Ch}^2
		+
		|| \bph^{n} ||_{\Ch}^2
		-
		|| \bph^{n+1} - \bph^{n} ||_{\Ch}^2
		\bigr)
		-
		V^{n+1} \Delta t
		F_z^{n+1}
		\, ,
		\label{eq:derivation_p_equation_e}
	\end{align}
\end{subequations}
where the second equality (\Cref{eq:derivation_p_equation_c}) uses
\Cref{eq:scheme_Reynolds},
the third (\Cref{eq:derivation_p_equation_d}) uses \Cref{eq:scheme_force},
and the fourth (\Cref{eq:derivation_p_equation_e}) rewrites
$\Ch \bph^{n} = \Ch \bph^{n+1} - \Ch (\bph^{n+1} - \bph^{n})$
and applies \Cref{eq:handy_identity} with $\boldsymbol{\psi} = \bph^{n+1}$ and
$\boldsymbol{p} = \bph^n$.

In \Cref{eq:derivation_p_equation_e} we recognize the discrete elastic energy
$\elEh$,
\Cref{eq:discrete_elastic_energy};
thus equating both sides and rearranging terms:
\begin{align}
	\label{eq:increment_elastic_discrete}
	\elEh(\bph^{n+1})
	-
	\elEh(\bph^{n})
	+
	\frac{1}{2}
	|| \bph^{n+1}
	- \bph^{n}
	||^2_{\Ch}
	+
	\Delta t
	\mathcal{D}_{\rm h}[\bhh^n](\bph^{n+1})
	+
	V^{n+1} \Delta t F_{z}^{n+1}
	=
	{\color{black}0} \, .
\end{align}

Having the increment of the discretized elastic energy between consecutive
timesteps,
let us move to the increment of kinetic energy, using
\Cref{eq:scheme_velocity,eq:scheme_position}:
\begin{align}
	\frac{M}{2}
	\left(
	(V^{n+1})^2
	-
	(V^{n})^2
	\right)
	=
	\Delta t \, V^{n+1}
	(F_z^{n+1} - F_{ext})
	-
	{
	\frac{\Delta t^2}{2M}
	\left( F_z^{n+1} - F_{ext} \right)^2} \, ,
	\label{eq:increment_kinetic_discrete}
\end{align}
obtained by leveraging \Cref{eq:scheme_velocity}
so that the work terms pair with the same implicit velocity as in
\Cref{eq:increment_elastic_discrete}.
Defining the discrete energy
$\tilde{\mathcal{E}}^n = \elEh(\bph^n) + \frac{M}{2}(V^n)^2 + \Phi^n$,
and summing \Cref{eq:increment_elastic_discrete,eq:increment_kinetic_discrete},
the pressure work terms cancel exactly and the external load work is absorbed
by the increment of the potential,
as in the normal-impact counterpart of \Cref{eq:total_energy_rate_continuous},
and we obtain the discrete energy balance
\begin{align}
	\label{eq:discrete_energy_identity}
	\tilde{\mathcal{E}}^{n+1}
	=
	\tilde{\mathcal{E}}^n
	-
	\biggl[
	\Delta t
	\mathcal{D}_{\rm h}[\bhh^n](\bph^{n+1})
	+
	\frac{1}{2}
	||
	\bph^{n+1} - \bph^{n}
	||^2_{\Ch}
	+
	\frac{\Delta t^2}{2M}
	\left( F_z^{n+1} - F_{ext} \right)^2
	\biggr]
	\, ,
\end{align}
holding exactly, at every step, for any timestep $\Delta t$.
The terms in square brackets on the right-hand side are nonnegative:
the viscous dissipation,
the norm of the pressure increment,
and the kinetic energy of the velocity increment.
The total energy $\tilde{\mathcal{E}}^{n+1}$ thus decreases monotonically,
for any timestep,
as long as the film stays positive.
The nonnegativity of the dissipation requires the frozen gap to stay positive,
this point is currently provided by the assumption $\exists h_{\rm min}$ s.t.
$h(t)\ge h_{\rm min} >0$ $\forall t \in [0,T]$.

With sliding or evaporation sources of arbitrary sign,
the balance would acquire an unsigned supply term,
and no decay can be claimed there.
\section{Initialization Strategies}
\label{app:initialization}

Instantaneous application of boundary conditions to an undeformed gap would
cause unphysical pressure singularities and potential divergence of the Krylov solver.
Thus, the system is initialized via scenario-specific schemes over $N_{ini}$
time steps.

For impacts, the body is initialized at a macroscopic gap distance $D_0 = 1.0 +
	\epsilon$, where $\epsilon$ is a geometric safety buffer accounting for surface
roughness or pattern amplitudes. The initial velocity is prescribed as $V_0 =
	-1.0$ as in \cite{bertin_similarity_2024}. Because the initial gap is large,
the hydrodynamic pressure is negligible, and the system naturally and stably
develops the elastohydrodynamic pressure profile as the indenter moves toward the
substrate.

For steady-state and load-controlled scenarios (\emph{i.e.} tribology and
Leidenfrost modes), the solid is placed at a small initial gap ($D_0 = 0.1 +
	\epsilon$) with zero initial velocity ($V_0 = 0$). The initialization is split
into two sequential phases to decouple normal and tangential shocks: Over the
first $N_{ini}/2$ steps, the external load $F_{ext}$ is linearly ramped from
zero to the target load. The sliding velocity $\beta$ is kept at zero. This
allows the fluid pressure to smoothly build and form the static elastic
indentation. Over the remaining $N_{ini}/2$ steps, the normal load is held
constant while the sliding parameter $\beta$ is linearly ramped from zero to
its target value. This establishes the asymmetric pressure wedge
without destabilizing the normal deformation field.

\section{Zernike Slider Parametrization and Optimization Details}
\label{app:zernike}

The slider topography in \Cref{eq:zernike_pattern} is parametrized with each
$y$-symmetric Zernike mode $Z_n^m(\rho,\theta) = R_n^m(\rho)\cos(m\theta)$ in
polynomial form in $(u,v)=(x,y)/R_z$. This avoids coordinate singularities at
the origin which could destabilize automatic differentiation. Defining $\rho^2
    = u^2 + v^2$ and the real angular harmonics $h_m(u,v) =
    \operatorname{Re}\!\left[(u+\mathrm{i}v)^m\right] = \rho^m\cos(m\theta)$,
\begin{align}
     &  & h_1 = u,
     &  & h_2 = u^2 - v^2,
     &  & h_3 = u^3 - 3uv^2,
     &  & h_4 = u^4 - 6u^2v^2 + v^4,
\end{align}
the 12 modes spanning radial orders $1 \le n \le 6$ are listed in \Cref{tab:zernike_modes}.
Mode 0 is excluded since it would only provide a constant shift at the beginning of the simulation.
Every radial polynomial satisfies $|R_n^m(\rho)| \le 1$ on $\rho \in [0,1]$.

\begin{table}[ht]
    \centering
    \caption{Cartesian polynomial basis for the 12 $y$-symmetric Zernike modes used in the free-form slider optimization.}
    \label{tab:zernike_modes}
    \begin{tabular}{ccll}
        \hline
        Index $k$ & $(n, m)$ & Mode                  & Polynomial $Z_k(u,v)$                \\
        \hline
        1         & $(1,1)$  & $x$-tilt              & $h_1$                                \\
        2         & $(2,0)$  & Defocus               & $2\rho^2 - 1$                        \\
        3         & $(2,2)$  & $x$-astigmatism       & $h_2$                                \\
        4         & $(3,1)$  & $x$-coma              & $(3\rho^2 - 2)h_1$                   \\
        5         & $(3,3)$  & $x$-trefoil           & $h_3$                                \\
        6         & $(4,0)$  & Spherical             & $6\rho^4 - 6\rho^2 + 1$              \\
        7         & $(4,2)$  & Secondary astigmatism & $(4\rho^2 - 3)h_2$                   \\
        8         & $(4,4)$  & Quadrafoil            & $h_4$                                \\
        9         & $(5,1)$  & Secondary coma        & $(10\rho^4 - 12\rho^2 + 3)h_1$       \\
        10        & $(5,3)$  & Secondary trefoil     & $(5\rho^2 - 4)h_3$                   \\
        11        & $(6,0)$  & Secondary spherical   & $20\rho^6 - 30\rho^4 + 12\rho^2 - 1$ \\
        12        & $(6,2)$  & Tertiary astigmatism  & $(15\rho^4 - 20\rho^2 + 6)h_2$       \\
        \hline
    \end{tabular}
\end{table}

\end{document}